\pdfoutput=1
\documentclass[
 preprint,
 amsmath,amssymb,
 aps,
 pra,
 superscriptaddress
]{revtex4-1}

\usepackage{graphicx}
\usepackage{xcolor}
\usepackage[T1]{fontenc}
\usepackage{bm,mathtools,amsfonts}
\usepackage{placeins}
\usepackage{hyperref}
\usepackage{orcidlink}
\usepackage{etoolbox}

\makeatletter
\g@addto@macro\@floatboxreset{\selectfont}
\makeatother

\newcommand{\dd}{\mathrm{d}}
\newcommand{\Tr}{\operatorname{tr}}
\newcommand{\Diag}{\operatorname{Diag}}
\newcommand{\R}{\mathbb{R}}
\newcommand{\pan}[1]{\textbf{#1}}
\newcommand{\nlref}[1]{\ref{#1}}
\newcommand{\SIfig}[1]{Supplementary Fig.~\nlref{SI-#1}}
\newcommand{\SItab}[1]{Supplementary Table~\nlref{SI-#1}}
\newcommand{\SIsec}[1]{Supplementary Note~\nlref{SI-#1}}

\newcommand{\plSM}[1]{\textsf{\textbf{#1}}}

\AtBeginDocument{\addtocontents{toc}{\protect\setcounter{tocdepth}{-10}}}

\begin{document}

\title{Closed-form quantification of nonequilibrium in linear Langevin systems}

\author{Juan Manuel Monti\,\orcidlink{0000-0002-8652-4600}}
\email{monti@ifir-conicet.gov.ar}
\affiliation{Instituto de F\'isica Rosario (IFIR), CONICET--UNR, Boulevard 27 de Febrero 210 bis, Rosario S2000EKF, Argentina}
\affiliation{Laboratorio de Colisiones At\'omicas, FCEIA, Universidad Nacional de Rosario, Avenida Pellegrini 250, Rosario S2000BTP, Argentina}
\author{Tomas Berjaga-Buisan\,\orcidlink{0009-0008-4709-6317}}
\thanks{These authors contributed equally to this work.}
\affiliation{Center for Brain and Cognition, Computational Neuroscience Group, Department of Engineering, Universitat Pompeu Fabra, 08005 Barcelona, Spain}
\author{Sebastian M. Geli\,\orcidlink{0000-0002-5594-5533}}
\thanks{These authors contributed equally to this work.}
\affiliation{Center for Brain and Cognition, Computational Neuroscience Group, Department of Engineering, Universitat Pompeu Fabra, 08005 Barcelona, Spain}
\affiliation{Research and Development Unit, Parc Sanitari Sant Joan de D\'eu, Sant Boi de Llobregat, Spain}
\author{Yonatan Sanz Perl\,\orcidlink{0000-0002-1270-5564}}
\affiliation{Center for Brain and Cognition, Universitat Pompeu Fabra, Barcelona, Spain}
\affiliation{Department of Engineering, Universidad de San Andr\'es, Buenos Aires, Argentina}
\affiliation{International Centre for Flourishing, Universities of Oxford (UK), Aarhus (Denmark) and Pompeu Fabra (Spain), Oxford OX3 9BX, UK}
\author{Morten L. Kringelbach\,\orcidlink{0000-0002-3908-6898}}
\affiliation{Center for Music in the Brain, Department of Clinical Medicine, Aarhus University, 8000 Aarhus C, Denmark}
\affiliation{Centre for Eudaimonia and Human Flourishing, Linacre College, University of Oxford, Oxford OX1 3JA, UK}
\affiliation{Department of Psychiatry, University of Oxford, Oxford OX3 7JX, UK}
\author{Gustavo Deco\,\orcidlink{0000-0002-8995-7583}}
\affiliation{Computational and Theoretical Neuroscience Lab, Institut de Recerca Sant Joan de D\'eu (IRSJD), Esplugues de Llobregat, Spain}
\affiliation{Instituci\'o Catalana de la Recerca i Estudis Avan\c{c}ats (ICREA), Barcelona, Spain}
\affiliation{Center for Brain and Cognition, Computational Neuroscience Group, Universitat Pompeu Fabra, Barcelona, Spain}
\affiliation{International Centre for Flourishing, Universities of Oxford (UK), Aarhus (Denmark) and Pompeu Fabra (Spain), Oxford OX3 9BX, UK}

\begin{abstract}
Systems held away from thermodynamic equilibrium violate the fluctuation--dissipation theorem (FDT), but measuring that violation from data has required perturbing the system or simulating its response.
Here we show that for any multivariate linear Langevin system the time-integrated FDT violation has a closed form, $\mathbf{I}_\infty=\bm{\mathcal V}_\infty-\tfrac12\bm{\Gamma}^{-1}\mathbf{Q} =\bm{\Gamma}^{-1}\mathbf{J}_{ss}$, expressed in terms of the stationary covariance $\bm{\mathcal V}_\infty$, the drift $\bm{\Gamma}$, the noise covariance $\mathbf{Q}$ and the steady-state probability current $\mathbf{J}_{ss}$.
It vanishes exactly at detailed balance and is computed directly from the fitted model parameters.
A family of metrics follows from this single matrix: the total violation; a bounded, dimensionless directional index, $\rho_{\mathrm{brk}}$, the directional share of the violation; the direction of probability flow between variables; and static-susceptibility and FDT-perturbability maps, obtained without applying any perturbation.
In whole-brain fMRI of 968 participants, cognitive tasks increase the total violation while mostly lowering its directional share; in a sleep cohort, deep sleep lowers the total violation; and the directed flux between brain networks reorganises across states.
We also applied the framework retrospectively to an equity panel spanning four decades, where the total violation rises during major market stress episodes.
Spontaneous fluctuations thus become a quantitative probe of nonequilibrium structure wherever a linear Langevin description applies.
\end{abstract}

\maketitle

The fluctuation--dissipation theorem (FDT) is a cornerstone of statistical physics: at equilibrium, the response of a system to an external perturbation is given by the statistics of its spontaneous fluctuations~\cite{Kubo1966_FDT,Onsager1931a_ReciprocalI}.
Away from equilibrium the theorem fails, and the way it fails carries information~\cite{Marconi2008_PhysRep_FDTResponse}.
In glassy and ageing systems the ratio between response and the rate of change of correlation, the fluctuation--dissipation ratio, defines an effective temperature~\cite{CugliandoloKurchanPeliti1997_PRE_EffTemp,Cugliandolo1997_PRL_FDT,Crisanti2003_JPhysA_GlassyFDT}.
In nonequilibrium steady states, generalised FDTs express the violation through additional correlations involving the steady-state probability current or the dynamical activity~\cite{SpeckSeifert2006_EPL_RestoringFDT,Baiesi2009_PRL_FluctResponse,Prost2009_PRL_GeneralizedFDT,Seifert2012_RepProgPhys_StochThermo}, and the violation, integrated over its full frequency spectrum, gives the rate of energy dissipation~\cite{Harada2005_PRL_FDTViolation}.

Because it compares two independently measurable quantities, the spontaneous fluctuations of a system and its response to a small applied perturbation, the FDT violation has become an experimental probe of nonequilibrium activity.
Comparing spontaneous motion with the response to a known force revealed the active process in hair bundles of the inner ear~\cite{Martin2001_PNAS_HairBundle}, motor-generated stresses in cytoskeletal networks~\cite{Mizuno2007_Science_ActiveCytoskeleton} and the active origin of red-blood-cell membrane flickering~\cite{Turlier2016_NatPhys_RBCFlickering}; see Gnesotto \emph{et al.} \cite{Gnesotto2018_RepProgPhys_BrokenDB} for a review.
In neuroscience, FDT deviations have been computed for whole-brain models fitted to spontaneous neuroimaging data, by perturbing every node of the simulated network in turn and recording its response~\cite{Deco2023_PRE_FDT}, or from its unperturbed simulated trajectories~\cite{Monti2025_PRR_FDT,BerjagaBuisan2026_CellRep_ThermoConsciousness}.
Deviations computed in this way distinguish brain states~\cite{Monti2025_PRR_FDT} and track conscious states across species and conditions, in parallel with the complexity of the brain's response to empirical perturbations~\cite{BerjagaBuisan2026_CellRep_ThermoConsciousness}.
In all these cases, measuring the violation requires a response: either the system is driven and its response recorded, or the response is estimated by simulating a fitted model~\cite{Deco2023_PRE_FDT,Monti2025_PRR_FDT,BerjagaBuisan2026_CellRep_ThermoConsciousness}.
Both routes are costly, and the first is impossible in systems that can be observed but not manipulated.

A separate line of work measures the distance from equilibrium without any response, from the time-reversal asymmetry of the fluctuations themselves.
Broken detailed balance appears as probability currents in the space of observed variables~\cite{Battle2016_Science_BrokenDB,Gnesotto2018_RepProgPhys_BrokenDB}, and entropy production estimated from time-reversal asymmetry has been used to compare states of brain activity~\cite{Lynn2021_PNAS_EPR,NartalloKaluarachchi2026_PhysRep_NoneqBrain}.
Such measures can say how far a system is from equilibrium, but do not show how this departure relates to the way the system responds to driving, which is what the FDT violation measures.
For Ornstein--Uhlenbeck (OU) processes, that is, linear Langevin dynamics, these quantities are known analytically: the steady-state probability current, the entropy production rate and a lag-independent fluctuation--dissipation ratio follow from the drift, the noise and the stationary covariance~\cite{KwonAoThouless2005_PNAS_FixedPoints,GodrecheLuck2019_JPhysA_OUNESS,Gilson2023_PRE_OUEPR,NartalloKaluarachchi2024_PRE_DirectedNetworks}.
Nonetheless, none of these results is written as the integral violation of the FDT~\cite{Cugliandolo1997_PRL_FDT}---fluctuation minus response---that the studies above estimate by simulation, or connects it to the response of the system to driving.

In this work we show that for any multivariate OU process the time-integrated FDT violation is
\begin{equation*}
\mathbf{I}_\infty=\bm{\mathcal V}_\infty-\tfrac12\bm{\Gamma}^{-1}\mathbf{Q}
=\bm{\Gamma}^{-1}\mathbf{J}_{ss},
\end{equation*}
where $\bm{\mathcal V}_\infty$ is the stationary covariance, $\bm{\Gamma}$ the drift, $\mathbf{Q}$ the noise covariance, $\mathbf{J}_{ss}$ the steady-state probability current and $\bm{\Gamma}^{-1}$ the static susceptibility.
The violation vanishes exactly at detailed balance, is resolved for every pair of variables, and is evaluated from a single model fitted to spontaneous fluctuations, without perturbing the system or simulating its response.
Unlike the fluctuation--dissipation ratio~\cite{GodrecheLuck2019_JPhysA_OUNESS}, the integral violation is linear in covariances and vanishes at equilibrium: each entry is the time-integrated violation for one pair of variables, sums over groups of variables keep that meaning, and its factorisation through $\bm{\Gamma}^{-1}$ ties it directly to the response to localised driving.
From this single matrix one can compute the total violation; a bounded directional index $\rho_{\mathrm{brk}}$, the share of the violation carried by the current; the direction of probability flow between variables; and perturbability maps that reproduce the perturbative construction~\cite{Deco2023_PRE_FDT} in closed form.

The result applies wherever a linear Langevin description does: linear factor models of financial returns~\cite{Ross1976_JEconTheory_APT,FamaFrench1993_JFinEcon_RiskFactors}, multivariate autoregressive models of ecological and gene-regulatory networks~\cite{Ives2003_EcolMonogr_MAR,Paulsson2005_PhysLifeRev_GeneExpression}, linear inverse models of climate variability~\cite{PenlandSardeshmukh1995_JClim_LIM}, and, after linearisation about a noise-driven fixed point, the whole-brain models used to describe neuroimaging data~\cite{Deco2017_SciRep_Hopf,PonceAlvarez2024_SciRep_LinearHopf,Gilson2016_PLoSCB_MOU}.
We illustrate it in two systems that can be observed but not driven.
In whole-brain fMRI at rest, during seven cognitive tasks and across sleep stages, it shows that tasks and deep sleep change the overall distance from equilibrium and its directional share in different ways, and localises directed flux between brain networks.
In an equity panel spanning four decades, the total violation rises during major market stress episodes.
Across both domains, the closed form separates how far a state lies from equilibrium from how the probability current generating that departure is organised, turning spontaneous fluctuations into a quantitative probe of nonequilibrium structure.

\section{One closed form, a family of nonequilibrium metrics}
\label{sec:res_theory}

\begin{figure*}[tbp]
\centering
\includegraphics[width=\textwidth]{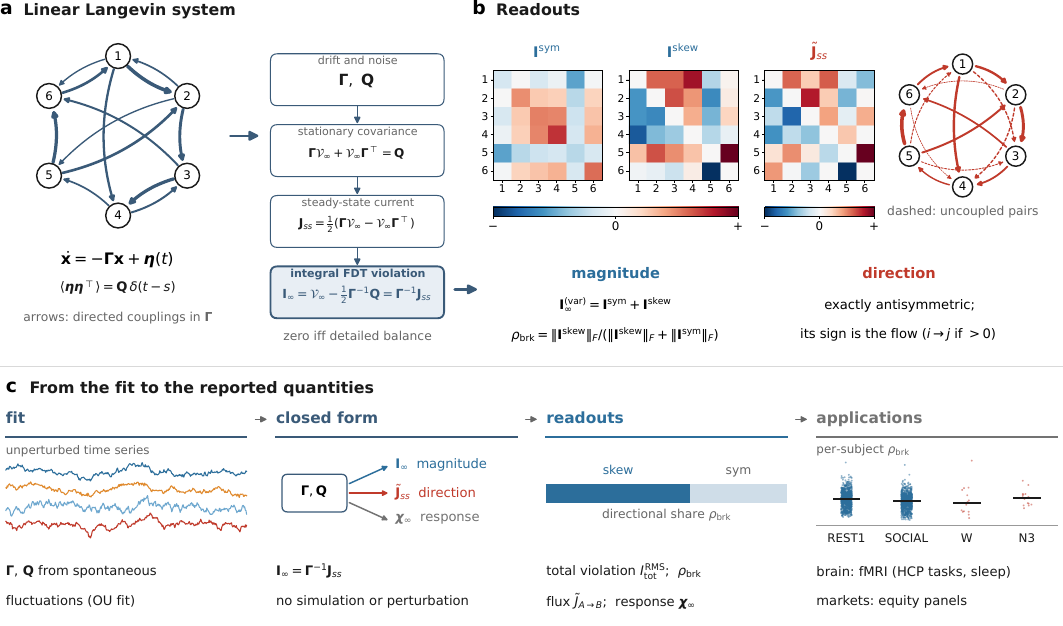}
\caption{\textbf{Closed-form integral FDT violation of a linear Langevin system and the quantities derived from it.}
\pan{a}, Demonstrative Ornstein--Uhlenbeck network ($d=6$ nodes, isotropic noise covariance $\mathbf Q$). Arrows: directed couplings (off-diagonal part of the drift $\bm\Gamma$; width, strength); six pairs of nodes are uncoupled. Boxes: $\bm\Gamma$ and $\mathbf Q$ determine the stationary covariance $\bm{\mathcal V}_\infty$, the steady-state probability current $\mathbf J_{ss}$ and the integral violation $\mathbf I_\infty=\bm\Gamma^{-1}\mathbf J_{ss}=\bm{\mathcal V}_\infty-\tfrac12\bm\Gamma^{-1}\mathbf Q$, which vanishes exactly at detailed balance.
\pan{b}, Readouts of the same network. Magnitude: the symmetric and antisymmetric parts of $\mathbf I^{(\mathrm{var})}_\infty$ (shared colour scale), whose norms give the directional index $\rho_{\mathrm{brk}}$. Direction: $\tilde{\mathbf J}_{ss}$ is exactly antisymmetric, and its sign gives the flow ($i\to j$ if positive). Graph: the same $\tilde{\mathbf J}_{ss}$, arrow width $|\tilde J_{ss,ij}|$; dashed: uncoupled pairs, which also carry flow.
\pan{c}, From fluctuations to the reported quantities. Traces are the fluctuations of four nodes of the network (no perturbation). The bar is the $\rho_{\mathrm{brk}}$ of the network, illustrative and much larger than in the brain data. Applications: each dot is one subject's $\rho_{\mathrm{brk}}$ from the saved fits (REST1 and SOCIAL, $N=968$; wakefulness W and deep sleep N3, $N=15$); black bars are medians. No error bars; the spread is shown by the individual subjects.
}
\label{fig:schem}
\end{figure*}

We consider a $d$-dimensional linear Langevin process, $\dot{\bm{x}}=-\bm{\Gamma}\bm{x}+\bm{\eta}$, with drift $\bm{\Gamma}$ such that $-\bm{\Gamma}$ is Hurwitz and Gaussian white noise of covariance $\mathbf{Q}$ (Fig.~\ref{fig:schem}a).
Its stationary covariance $\bm{\mathcal V}_\infty$ solves the Lyapunov equation $\bm{\Gamma}\bm{\mathcal V}_\infty+\bm{\mathcal V}_\infty\bm{\Gamma}^\top=\mathbf{Q}$, and the two-time covariance and the linear response have closed forms.
The differential FDT violation (Eq.~\nlref{SI-eq:SM_V_def}) is the difference between the decay of correlations and the response~\cite{Kubo1966_FDT,Cugliandolo1997_PRL_FDT}; integrating it over lag gives
\begin{equation}
\label{eq:res_Iinf}
\mathbf{I}_\infty=\bm{\mathcal V}_\infty-\tfrac12\bm{\Gamma}^{-1}\mathbf{Q}
=\bm{\Gamma}^{-1}\mathbf{J}_{ss},\qquad
\mathbf{J}_{ss}=\tfrac12\bigl(\bm{\Gamma}\bm{\mathcal V}_\infty-\bm{\mathcal V}_\infty\bm{\Gamma}^\top\bigr),
\end{equation}
valid for any symmetric positive-definite $\mathbf{Q}$ (\SIsec{sec:SM_equivalence}).
The same construction gives the differential and integral violations in closed form at any pair of times $(t,s)$, including the transient regime before stationarity, and at any finite lag, $\mathbf{I}(\tau)=\bm{\Gamma}^{-1}(\mathbb{I}-e^{-\bm{\Gamma}\tau})\mathbf{J}_{ss}$ (Methods, \SIsec{sec:SM_transient}); the applications below use the long-lag stationary limit.
$\mathbf{J}_{ss}$ is the steady-state probability current, and $\mathbf{I}_\infty$ vanishes if and only if $\bm{\Gamma}\bm{\mathcal V}_\infty$ is symmetric, the detailed-balance condition of an OU process~\cite{Gilson2023_PRE_OUEPR}.
Away from it, $\mathbf{I}_\infty$ measures how far the covariance of the fluctuations is from the one the couplings would impose at equilibrium.
Everything follows from the fitted $\bm{\Gamma}$ and $\mathbf{Q}$: no simulation of the response and no perturbation of the system are needed.

To compare systems with different units we use the variance-normalised violation, the object obtained after $z$-scoring the time series,
\begin{equation}
\label{eq:res_Ivar}
\mathbf{I}^{(\mathrm{var})}_\infty=\mathbf{S}^{-1}\mathbf{I}_\infty\mathbf{S}^{-1},
\qquad \mathbf{S}=\Diag(\bm{\mathcal V}_\infty)^{1/2}.
\end{equation}
It supports two distinct readouts (Fig.~\ref{fig:schem}b).
Its magnitude splits into a symmetric and an antisymmetric part, and the share of the latter defines the bounded, dimensionless directional index
\begin{equation}
\label{eq:res_rho}
\rho_{\mathrm{brk}}=\frac{\lVert\mathbf{I}^{\mathrm{skew}}\rVert_F}
{\lVert\mathbf{I}^{\mathrm{skew}}\rVert_F+\lVert\mathbf{I}^{\mathrm{sym}}\rVert_F}
\in[0,1],
\end{equation}
evaluated on $\mathbf{I}^{(\mathrm{var})}_\infty$.
It is positive if and only if detailed balance is broken, since a non-zero $\mathbf{I}_\infty$ is never purely symmetric, but it is a share, not an amount: it does not grow monotonically with the breaking of detailed balance (for a damped rotation with damping $\gamma$ and angular frequency $\omega$, $\rho_{\mathrm{brk}}=\gamma/(\gamma+\omega)$, which decreases as the current grows; \SIsec{sec:SM_rho_db}).
It therefore needs a separate magnitude, such as the total violation $I^{\mathrm{RMS}}_{\mathrm{tot}}$ (the root mean square of all entries of $\mathbf{I}^{(\mathrm{var})}_\infty$), to say how large the violation is.
Direction, by contrast, cannot be read from $\mathbf{I}^{\mathrm{skew}}$: it is the antisymmetric part of a $\bm{\Gamma}^{-1}$-transformed object, and $\bm{\Gamma}^{-1}$ can change the signs of the current.
We therefore use the current of the $z$-scored process,
\begin{equation}
\label{eq:res_Jtilde}
\tilde{\mathbf{J}}_{ss}=\mathbf{S}^{-1}\mathbf{J}_{ss}\mathbf{S}^{-1},
\end{equation}
which is antisymmetric by construction and whose sign states which way probability flows.

The drift matrix also directly yields the static susceptibility $\bm{\chi}_\infty=\bm{\Gamma}^{-1}$: a small constant drive $\bm{h}_0$ shifts the stationary mean by $\bm{\Gamma}^{-1}\bm{h}_0$, so each column of $\bm{\Gamma}^{-1}$ maps the response of the whole system to a unit perturbation at one node, obtained from spontaneous fluctuations alone.
Combined with $\mathbf{I}_\infty$ it gives, in closed form, the perturbative FDT-deviation maps of Deco \emph{et al.}~\cite{Deco2023_PRE_FDT} (\SIsec{sec:SM_deco}): the influence of node $j$ and the susceptibility of node $i$,
\begin{equation}
\label{eq:res_DP}
P^{(\mathrm{gen})}_{j}=\frac{\sum_i I_{\infty,ij}}{\sum_i \chi_{\infty,ij}},
\qquad
S^{(\mathrm{gen})}_{i}=\frac{\sum_j I_{\infty,ij}}{\sum_j \chi_{\infty,ij}} .
\end{equation}
The sums keep the sign of each entry, as in the perturbative definition that they reproduce exactly, so contributions of opposite sign can cancel; we use the absolute values as magnitudes (Fig.~\ref{fig:neuro_J_flux}e), and source and sink identity again requires $\tilde{\mathbf{J}}_{ss}$.

Fig.~\ref{fig:schem}c shows how the quantities used below follow from the fit.

Comparisons between systems are meaningful only when construction and normalisation are matched; no invariance to dimensionality, coarse-graining, estimator or window is claimed.

\section{Tasks and sleep separate magnitude from direction}
\label{sec:res_brain_global}

We then applied the formalism to neuroimaging data. We analysed cortical fMRI in the DK62 parcellation~\cite{Desikan2006_NeuroImage_DKAtlas}: 968 Human Connectome Project (HCP) participants~\cite{VanEssen2013_NeuroImage_HCP,Barch2013_NeuroImage_HCPTasks} at rest (REST1) and in seven tasks, and 15 participants in wakefulness (W) and deep sleep (N3) from a simultaneous EEG--fMRI study~\cite{TagliazucchiLaufs2014_Neuron_SleepDrifts} (\SItab{tab:SM_neuro_data}, \SItab{tab:SM_neuro_volumes}).
We fitted to each subject the Hopf whole-brain model, a network model of human whole-brain dynamics~\cite{Deco2017_SciRep_Hopf,PonceAlvarez2024_SciRep_LinearHopf}. We used its linearised form, a linear Langevin (Ornstein--Uhlenbeck) process in the $2N$-dimensional phase space of real (BOLD) and imaginary components.
The fitted series pass unit-root and covariance-convergence checks, and the fits reproduce the empirical zero-lag and lagged covariances in every condition, including a lag not used in the fit (\SIsec{sec:SM_neuro_results}, \SIfig{fig:SM_neuro_stationarity}, \SIfig{fig:SM_neuro_gof}, \SItab{tab:SM_neuro_gof}); the fitting lag was chosen as the largest that does not degrade the fit (\SIfig{fig:SM_neuro_tau}). Antisymmetric quantities are computed per subject or per window and aggregated only afterwards, since their sign varies between subjects and element-wise averaging cancels them.

\begin{figure*}[tbp]
\centering
\includegraphics[width=\textwidth]{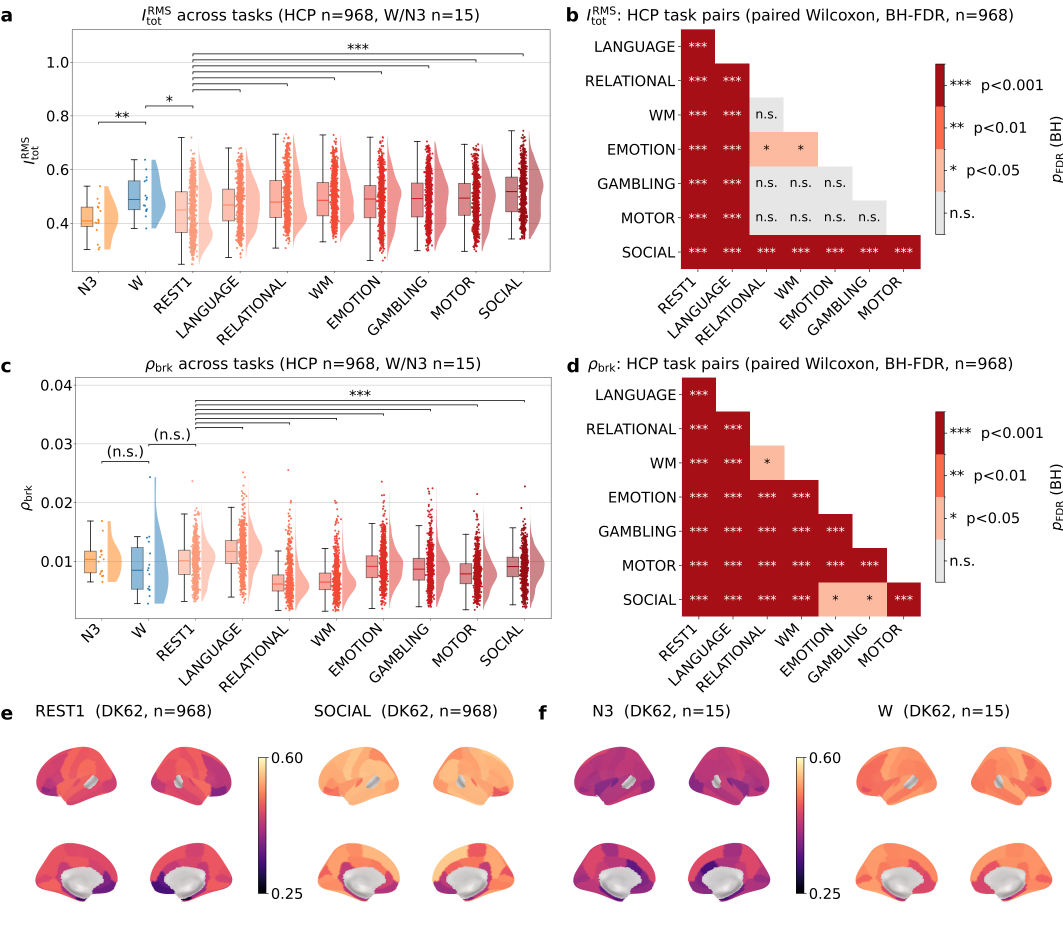}
\caption{\textbf{Total violation and directional asymmetry across sleep and cognitive conditions.}
Per-subject values from the variance-normalised IV--FDT $\mathbf I^{(\mathrm{var})}_\infty$ of subject-level linearised Hopf fits~\cite{Deco2017_SciRep_Hopf,PonceAlvarez2024_SciRep_LinearHopf} in the DK62 parcellation~\cite{Desikan2006_NeuroImage_DKAtlas}, for N3 sleep and wakefulness (W)~\cite{TagliazucchiLaufs2014_Neuron_SleepDrifts} from a simultaneous EEG--fMRI sleep study ($N=15$ each, $\tau=1$~TR) and for the Human Connectome Project~\cite{VanEssen2013_NeuroImage_HCP,Barch2013_NeuroImage_HCPTasks} resting state (REST1) and seven tasks ($N=968$, $\tau=3$~TR; choice of lag in \SIfig{fig:SM_neuro_tau}; fit lags matched at $\approx$2.1~s).
\pan{a}, Total violation $I^{\mathrm{RMS}}_{\mathrm{tot}}$.
\pan{c}, Directional index $\rho_{\mathrm{brk}}$ of $\mathbf I^{(\mathrm{var})}_\infty$.
Half-violins, boxplots and individual subjects; HCP tasks ordered by median $I^{\mathrm{RMS}}_{\mathrm{tot}}$.
Brackets: N3 vs W and W vs REST1, Mann--Whitney (unpaired: the sleep samples share only 12 of 18 subjects and W and REST1 come from different datasets); REST1 vs each task, paired Wilcoxon signed-rank; Benjamini--Hochberg correction~\cite{BenjaminiHochberg1995_JRSSB_FDR} across the brackets; $^{*}p<0.05$, $^{**}p<0.01$, $^{***}p<0.001$.
\pan{b},\pan{d}, Paired Wilcoxon tests between all 28 pairs of HCP conditions, Benjamini--Hochberg-corrected ($p_{\mathrm{FDR}}$), for $I^{\mathrm{RMS}}_{\mathrm{tot}}$ (\pan{b}) and $\rho_{\mathrm{brk}}$ (\pan{d}).
\pan{e},\pan{f}, Cortical maps of the subject-mean node total violation $I_{\mathrm{tot}}(i)$ for REST1 and SOCIAL (\pan{e}) and for N3 and W (\pan{f}), lateral and medial views, on a common colour scale. Grey: medial wall and regions not in the DK62 parcellation (banks of the superior temporal sulcus, frontal and temporal poles).}
\label{fig:neuro_order_parameter}
\end{figure*}

Every HCP task raises the total violation $I^{\mathrm{RMS}}_{\mathrm{tot}}$ above rest (REST1 median $0.449$; tasks $0.468$--$0.518$; paired Wilcoxon, $p_{\mathrm{FDR}}<10^{-10}$ in all seven comparisons), with rank-biserial effect sizes from $r=0.24$ (LANGUAGE) to $r=0.57$ (SOCIAL) (Fig.~\ref{fig:neuro_order_parameter}a,b).
$\rho_{\mathrm{brk}}$ behaves differently (Fig.~\ref{fig:neuro_order_parameter}c,d).
It is small in every condition (cohort medians $0.0062$--$0.0117$): the violation is almost entirely symmetric.
Because a fit to a finite recording returns a slightly asymmetric coupling even when the true coupling is symmetric, we checked that this small directional share is not produced by the estimation alone.
Synthetic data generated with each subject's coupling made symmetric, and refitted with the same pipeline, give a clearly smaller $\rho_{\mathrm{brk}}$ in all HCP conditions and in N3; in W the real value is larger in 12 of the 15 subjects, but the most conservative comparison is not significant (\SIfig{fig:SM_null_model}a--e, \SItab{tab:SM_null}).
What carries information is the shift between conditions: six of the seven tasks lower $\rho_{\mathrm{brk}}$ relative to REST1, most for RELATIONAL and WM ($r=-0.76$ and $-0.75$), whereas LANGUAGE raises it ($r=+0.45$).
Engaging in a task therefore increases the total distance from equilibrium, consistent with task engagement driving the cortex through externally paced, directed exchanges that rest does not require~\cite{Lynn2021_PNAS_EPR}.
Part of the decrease of $\rho_{\mathrm{brk}}$ comes from a stronger global co-movement during tasks, which adds a symmetric component to the violation: at equal co-movement RELATIONAL and WM remain less directional than REST1 and LANGUAGE more, whereas the smaller decreases of the other tasks are accounted for by co-movement (\SIfig{fig:SM_null_model}f--h).
The increase of the total violation agrees with the stronger breaking of detailed balance reported during demanding tasks~\cite{Lynn2021_PNAS_EPR} and with the perturbative FDT violations~\cite{Deco2023_PRE_FDT}.

In the sleep dataset, N3 lowers $I^{\mathrm{RMS}}_{\mathrm{tot}}$ relative to W ($0.408$ vs $0.488$; Mann--Whitney $p_{\mathrm{FDR}}=0.005$, $r=-0.62$) and leaves $\rho_{\mathrm{brk}}$ unchanged ($p_{\mathrm{FDR}}=0.26$).
Deep sleep thus brings the dynamics closer to equilibrium and, unlike cognitive activity, does not change the directional share of the violation, in line with perturbative FDT violations~\cite{Deco2023_PRE_FDT} and entropy-production analyses~\cite{SanzPerl2021_PRE_NoneqConsciousness}.
This is the expected signature of slow-wave sleep, in which cortical bistability breaks down effective causal interactions and the response to direct cortical perturbation stays local and stereotyped~\cite{Massimini2005_Science_SleepEffConn}.
The same direction of change in FDT violations tracks the loss of consciousness under anaesthesia and in unresponsive patients, in parallel with the perturbational complexity index~\cite{BerjagaBuisan2026_CellRep_ThermoConsciousness}.
That N3 lowers the violation almost uniformly across regions (see below) points to a global change of state rather than a local one.
W and REST1 come from different acquisitions, which also differ in the resting condition itself: W was recorded with eyes closed~\cite{TagliazucchiLaufs2014_Neuron_SleepDrifts}, REST1 with eyes open and fixation on a cross~\cite{Smith2013_NeuroImage_HCPRest}, so their comparison is between datasets and acquisition conditions rather than brain states and is not interpreted.
Because the violation is variance-normalised (Eq.~\ref{eq:res_Ivar}), the two datasets sit on a common, dimensionless scale and can be shown in the same panels of Fig.~\ref{fig:neuro_order_parameter}; this equates scale, not acquisition, so the comparison remains descriptive.

The cortical maps (Fig.~\ref{fig:neuro_order_parameter}e,f) show that these changes act on a largely preserved spatial pattern: REST1 and SOCIAL correlate at $r=0.78$, with the violation higher in SOCIAL in 97\% of the regions; W and N3 at $r=0.81$, with N3 lower in every region, close to a uniform rescaling.
Region by region, the decrease is significant in 52 of the 62 regions (Mann--Whitney, FDR-corrected; rank-biserial $r$ from $-0.89$ to $-0.34$), strongest in somatomotor, salience/ventral-attention and visual cortex and weakest in control and limbic cortex; the network blocks of the violation share it (37 of 49), whereas only 3 of the 21 network fluxes differ (\SIfig{fig:SM_regional}).
In the HCP data the task increase is largest in the control network in every task, and LANGUAGE lowers the violation in auditory cortex.
At the network level the magnitude pattern is largely shared across conditions (\SIfig{fig:SM_neuro_magnitude}), and network-level IV--FDT features identify the condition of held-out subjects (accuracy $0.84$ for the eight HCP conditions, chance $0.125$; $0.87$ for W against N3; \SIfig{fig:SM_neuro_response}b,c).
The directional component of these differences is localised in the network in the next section.

\section{Probability flux between brain networks}
\label{sec:res_brain_flux}

\begin{figure*}[tbp]
\centering
\includegraphics[width=\textwidth]{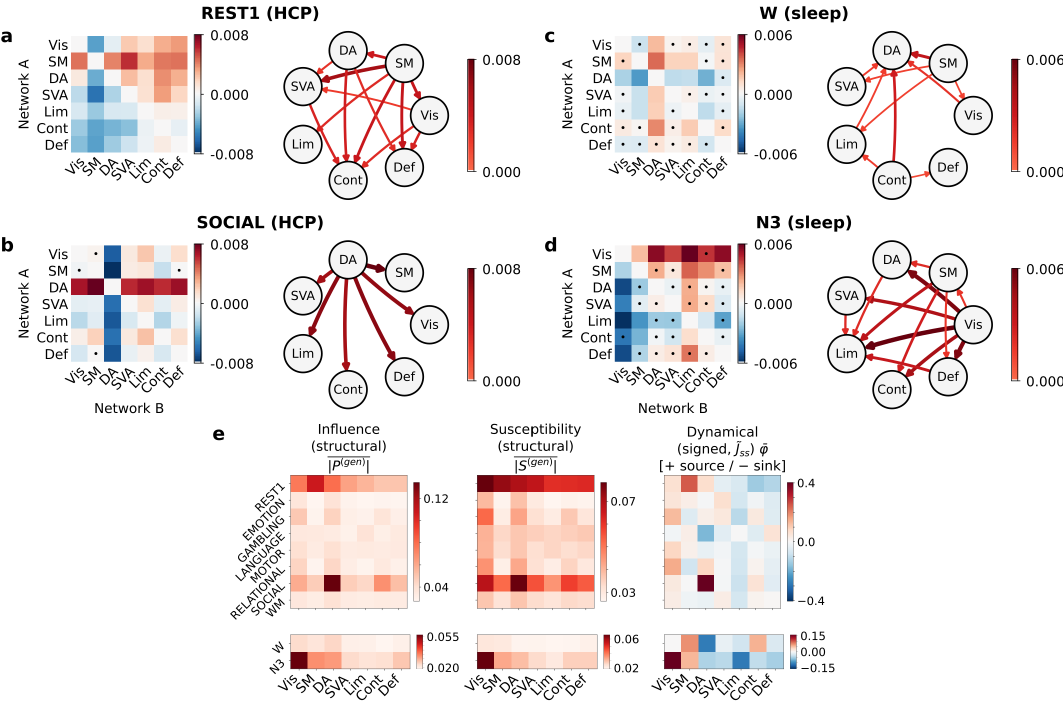}
\caption{\textbf{Directed between-network probability flux and influence--susceptibility profiles.}
\pan{a}--\pan{d}, Net directional block flux $\tilde J_{A\to B}$: the $z$-scored steady-state probability current $\tilde{\mathbf J}_{ss}$~\cite{Gilson2023_PRE_OUEPR}, computed per subject on the 62-parcel matrix, coarse-grained to the seven Yeo networks~\cite{Yeo2011_SevenNetworks} and aggregated as the median over subjects, for HCP~\cite{VanEssen2013_NeuroImage_HCP,Barch2013_NeuroImage_HCPTasks} REST1 (\pan{a}) and SOCIAL (\pan{b}), $N=968$, and for wakefulness W (\pan{c}) and N3 sleep (\pan{d})~\cite{TagliazucchiLaufs2014_Neuron_SleepDrifts}, $N=15$.
Left, heatmaps (row $A$, column $B$; positive: $A$ is the net driver of $B$, unambiguous since $\tilde{\mathbf J}_{ss}$ is antisymmetric); colour bar: signed $\tilde J_{A\to B}$.
Right, the same values as directed graphs: arrowhead gives the drive direction, edge width and colour $|\tilde J_{A\to B}|$; edges below 30\% of the panel maximum are hidden, with no significance mask.
REST1 and SOCIAL (\pan{a},\pan{b}) share one colour scale, as do W and N3 (\pan{c},\pan{d}), in both heatmaps and graphs.
Dots on the heatmaps: pairs not significant in the sign-flip permutation test ($p\ge0.05$, $10^4$ permutations).
Network labels (heatmap axes and graph nodes): Vis, visual; SM, somatomotor; DA, dorsal attention; SVA, salience/ventral attention; Lim, limbic; Cont, control; Def, default mode.
\pan{e}, Yeo7 profiles of the structural influence $\overline{|P^{(\mathrm{gen})}|}$ and susceptibility $\overline{|S^{(\mathrm{gen})}|}$ (median over a network's parcels within a subject, then over subjects) and of the signed dynamical net current $\bar\phi$, the row sum of $\tilde{\mathbf J}_{ss}$ (subject mean; $+$ net source, $-$ net sink), for the eight HCP conditions (top) and for W and N3 (bottom).
Colour-bar labels show the extreme values only (and 0 for signed scales).}
\label{fig:neuro_J_flux}
\end{figure*}

The directional part can be localised with the steady-state probability current of the fitted process, $\tilde{\mathbf{J}}_{ss}$ (Eq.~\ref{eq:res_Jtilde}), coarse-grained to the seven Yeo networks~\cite{Yeo2011_SevenNetworks}: visual (Vis), somatomotor (SomMot), dorsal attention (DorsAttn), salience/ventral attention (SalVentAttn), limbic (Limbic), frontoparietal control (Cont) and default mode (Default). These networks are sets of cortical areas that consistently activate together and form functionally interconnected subsystems of the brain; grouping parcels by network asks whether the flow is organised along these known functional systems, rather than parcel by parcel.
In every condition the subject-median block flux has a hub structure, with one network filling a whole row or column (Fig.~\ref{fig:neuro_J_flux}a--d): at rest the somatomotor network (SomMot) drives the others; in the SOCIAL task the dorsal attention network (DorsAttn) drives all of them; in W DorsAttn is instead the main receiver; and in N3 the visual network (Vis) drives the rest.
The flux is small in absolute terms ($|\tilde J|\approx1$--$3\times10^{-3}$) but consistent across subjects: all 21 REST1 network pairs and 19 of 21 SOCIAL pairs reach the floor of the sign-flip permutation test, and 8 of 21 pairs are significant in W and in N3.
The other six tasks show similar hubs (\SIfig{fig:SM_neuro_J_flux_tasks}, \SItab{tab:SM_top_pairs}); at the level of parcel pairs the REST1 flux is a widespread current, whereas in the tasks it is the net effect of more mixed currents (\SIfig{fig:SM_neuro_flux_parcels}).

The intrinsic rotation of each oscillator already breaks detailed balance in its own (real, imaginary) plane, so the full $2N$-dimensional process is never at equilibrium (\SIsec{sec:SM_rho_db}); currents between regions in the observed block require more.
In the fitted models the bifurcation parameter and the noise are uniform across nodes, so $\tilde{\mathbf{J}}_{ss}$ can be non-zero for only two reasons: asymmetric effective connectivity, $C_{ij}\neq C_{ji}$, or differences between the nodes' intrinsic frequencies, which make coupled oscillators exchange rotational currents.
Removing both removes the flux to numerical precision.
Switching them off one at a time, the pattern left by connectivity asymmetry alone correlates with the full map at $r=0.98$ in REST1 and $0.95$ in W, the pattern left by frequency differences alone at $r=0.87$ in N3, and SOCIAL needs both (\SIsec{sec:SM_flux_sources}, \SItab{tab:SM_flux_sources}).
The frequency part runs from faster to slower networks (correlation between out-flux and peak frequency $r=$ $0.80$--$1.00$); in N3 Vis is the fastest network, so it appears to drive the others.
This is a statistical current capturing phase-space circulation, not causal driving by the visual network, although BOLD propagation studies report that the visual network leads the cortex in slow-wave sleep and lags it in wakefulness~\cite{Mitra2015_eLife_SleepPropagation}, and that propagation from sensory and motor towards association cortex predominates at rest~\cite{Gu2021_CerebCortex_Waves}, in line with the REST1 somatomotor drive.
The SOCIAL DorsAttn hub combines both sources; since the model has no input term, stimuli that follow the task blocks are absorbed as faster oscillation and outgoing coupling~\cite{Gilson2018_NeuroImage_MovieEC}, so this hub more likely reflects the task design than a property of the network.
REST1 and W, both awake rest, correlate at only $r=0.18$, while W and N3, recorded in the same study, share their connectivity-asymmetry pattern ($r=0.82$); both patterns are reliable on their own (split-half reliability $0.85$ and $0.89$ in W and N3; \SIsec{sec:SM_flux_sources}), so the difference reflects the state or the acquisition, which these two datasets cannot separate.

Fig.~\ref{fig:neuro_J_flux}e decomposes the perturbability construction.
The influence $P^{(\mathrm{gen})}$ and the susceptibility $S^{(\mathrm{gen})}$ are nearly interchangeable ($r=0.88$ across the 56 network--task cells of the HCP data, $0.98$ across the 14 sleep cells; \SIfig{fig:SM_neuro_response}a), so magnitude alone cannot separate a driver from a follower.
Direction comes from the net current $\phi_i=\sum_j\tilde J_{ss,ij}$: across the eight HCP conditions Vis is the most consistent net source and the limbic network the most consistent net sink (7 of 8 conditions each); in the sleep data Vis is a net source in N3 ($z=3.6$) and DorsAttn the strongest sink in W ($z=-5.1$), matching the flux maps.
A sensory network as net source and the limbic network as net sink is consistent with a hierarchical flow from unimodal towards transmodal cortex~\cite{Margulies2016_PNAS_PrincipalGradient,Deco2021_NatHumBehav_GlobalWorkspace,Gu2021_CerebCortex_Waves}.

\section{Market stress episodes raise the total violation}
\label{sec:res_markets}

\begin{figure*}[tbp]
\centering
\includegraphics[width=\textwidth]{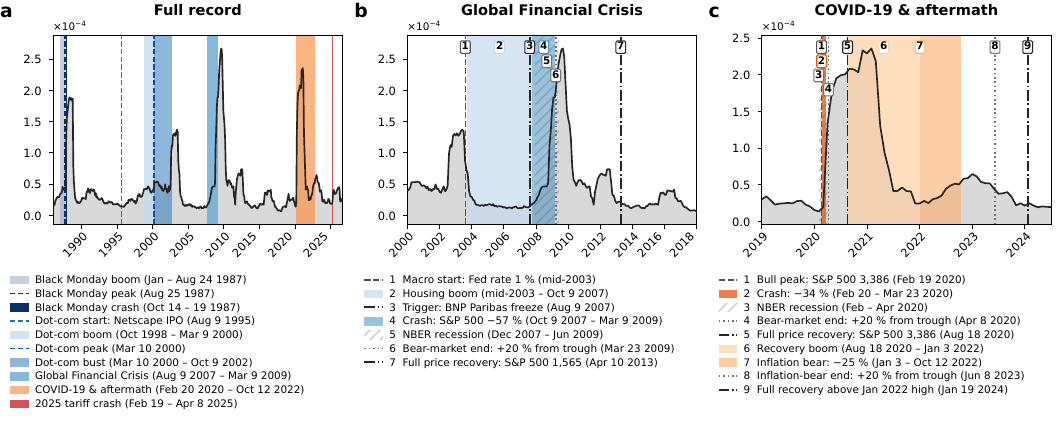}
\caption{\textbf{Total violation of the 1985 market panel across stress episodes.}
Global total violation $I^{\mathrm{RMS}}_{\mathrm{tot}}$ of the 22-equity 1985 panel, from maximum-likelihood OU fits in 12-month windows advanced by one month (489 overlapping windows), plotted at the window end time.
\pan{a}, Full record.
Shaded: episodes that built up within the market or the financial system, in blues (Black Monday, dot-com bubble, global financial crisis), and externally triggered shocks, in orange and red (COVID-19 and aftermath, 2025 tariff crash), as in Fig.~\ref{fig:mark_nodes}; lighter tints mark booms and dashed lines single-day events.
\pan{b},\pan{c}, Zooms on the global financial crisis (\pan{b}, blue tints) and on COVID-19 and its aftermath (\pan{c}, orange tints), with numbered phases (boxes along the top of each panel) listed in the legend below it.
Pale tints: booms; stronger tints: crash and inflation bear; grey hatching: NBER recession~\cite{NBER_BusinessCycleDates}; lines: start/anchor (dashed), trigger or price recovery (dash-dot), bear-market end, the first close $20\%$ above the trough~\cite{LundeTimmermann2004_JBES_BullBear} (dotted).
Because each value summarises the preceding 12 months, a crash remains inside the windows for about one year after it occurs.
The alignment with the episodes is a retrospective, episode-specific coincidence, not a prediction or an early-warning signal.}
\label{fig:mark_crises_1985}
\end{figure*}

To test portability we fitted OU processes to daily log returns of 22 NYSE equities, two per GICS sector~\cite{MSCI_GICS}, in 12-month windows advanced by one month from 1986 to 2026.
Stress episodes are the bear-market phases (onset to recovery, Methods) of five well-documented systemic events: three that built up within the market (Black Monday, the dot-com bust and the global financial crisis) and two externally triggered (the COVID-19 crash and, as the most recent case, the 2025 tariff crash). The five episodes are a selection of well-documented events, chosen without a quantitative criterion, not a census of all stress periods in the sample.
The windowed returns are stationary and the window fits reproduce the lagged covariances, including at a held-out lag (\SIsec{sec:SM_mark_results}, \SIfig{fig:SM_mark_stationarity}, \SIfig{fig:SM_mark_validity}).
Outside stress episodes $I^{\mathrm{RMS}}_{\mathrm{tot}}$ stays close to its record median, $2.9\times10^{-5}$ (Fig.~\ref{fig:mark_crises_1985}).
Each of the four major episodes coincides with a rise of roughly an order of magnitude, peaking at $6.6$, $4.8$, $9.3$ and $8.2$ times the median after Black Monday, at the end of the dot-com bust, during the global financial crisis and during the COVID-19 crash and its aftermath, in parallel with the rise of the average correlation among stocks under stress~\cite{Preis2012_SciRep_CorrelationsStress}.
The 2025 tariff crash, shorter and shallower, gives a much smaller rise ($1.6$ times the median).
Because each value summarises the preceding 12 months, the rises start at or shortly after the crash onset, never before it, and the elevated values last $1.1$--$1.3$~yr at half maximum, close to the window length: the plateaus reflect how long the episode stays in the fits, not how long the market stayed out of equilibrium.
The zooms (Fig.~\ref{fig:mark_crises_1985}b,c) show the same pattern at the level of the episode phases; all IV--FDT components of the five episodes are shown in \SIfig{fig:SM_mark_crises} (\SItab{tab:SM_mark_crises}), and a second panel of 22 equities from 2015 reproduces the timing of the two recent episodes but not their amplitude (\SIfig{fig:SM_mark_crises_2015}).
Across windows the global $\rho_{\mathrm{brk}}$ of the market mainly mirrors co-movement: a linear fit on the variance share of the first principal component of the equity correlations explains 84\% of its variance in the 1985 panel and 80\% in the 2015 panel (\SIfig{fig:SM_mark_crises}f).
These coincidences are retrospective and episode specific: they describe time-local associations in fitted series, not prediction, early warning or causal identification.

\section{Node-level profiles around crisis onsets}
\label{sec:res_markets_nodes}

\begin{figure*}[tbp]
\centering
\includegraphics[width=\textwidth]{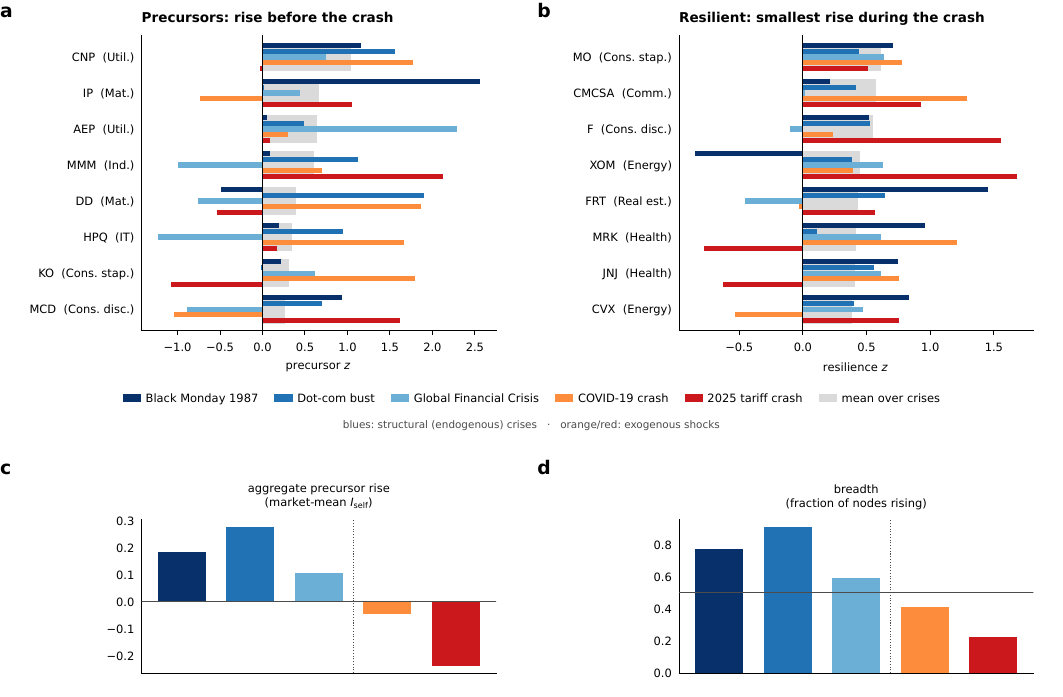}
\caption{\textbf{Node-level pre-onset and crisis-period profiles in the 1985 panel.}
Self term $I_{\mathrm{self}}$ of each of the 22 tickers (12-month windows advanced by one month), compared between a 24-month baseline, a 3-month pre-onset period made of windows ending before the crash onset (no crash data in the fits) and the crisis period (onset to bear-market end).
For each episode the relative change of $I_{\mathrm{self}}$ is $z$-scored across tickers, so a negative value indicates a smaller rise of $I_{\mathrm{self}}$ than the market average (or a decrease), not necessarily a decrease in absolute terms.
\pan{a}, The eight tickers with the largest mean pre-onset $z$.
\pan{b}, The eight tickers with the largest mean resilience $z$ (smallest, or negative, rise during the crisis).
Bars: per-episode $z$; grey bar: mean over the five episodes; GICS~\cite{MSCI_GICS} sector in parentheses.
\pan{c}, Relative change of the market-mean $I_{\mathrm{self}}$ between baseline and pre-onset period.
\pan{d}, Fraction of tickers with a positive pre-onset change (line: one half).
Episodes that built up within the market in blues, externally triggered shocks in orange and red, as in Fig.~\ref{fig:mark_crises_1985}.
With five episodes, all panels are descriptive; rankings are not corrected for the top-8 selection.}
\label{fig:mark_nodes}
\end{figure*}

Because the IV--FDT decomposes into node terms, the same fits can be read at the level of individual equities.
For each of the five episodes we compared, for every ticker, the self term $I_{\mathrm{self}}(i)$ (the diagonal of $\mathbf{I}_\infty$, which for the market panels is not variance-normalised; Methods) over a 24-month baseline, a 3-month pre-onset period made only of windows that end before the crash onset, and the crisis period; relative changes were $z$-scored across the 22 tickers within each episode and averaged over episodes (Fig.~\ref{fig:mark_nodes}).
The per-episode scores are heterogeneous (Fig.~\ref{fig:mark_nodes}a,b): the largest mean pre-onset score (CNP, utilities) has the same sign in four of five episodes, whereas the next two are each dominated by a single episode, and the tickers with the smallest rise during the crises are mostly consumer-staples, health-care and energy stocks.
With five episodes and a top-8 selection out of 22 tickers, these rankings identify candidate nodes, not established precursors or resilient assets.

At the market level (Fig.~\ref{fig:mark_nodes}c,d), the mean $I_{\mathrm{self}}$ rose between baseline and pre-onset period before the three episodes that built up within the market (Black Monday $+0.19$, dot-com $+0.28$, global financial crisis $+0.10$), a rise shared by most tickers (77\%, 91\% and 59\%), and fell before the two triggered by external events, a pandemic and a policy announcement ($-0.05$ and $-0.24$; 41\% and 23\% of tickers rising).
This split follows an a priori classification of the episodes and is consistent with the expectation that only endogenous build-up can leave a trace in pre-onset fits~\cite{SornetteHelmstetter2003_PhysicaA_EndoExo}.
It is exploratory: the pre-onset length was chosen within the range of 1 to 4 months over which the split holds, it fails for longer periods, which move the baseline away from the onset and average out a short build-up, and the cross-sectional dispersion of $I_{\mathrm{self}}$ does not separate the two groups (\SIfig{fig:SM_mark_nodes}).
With two episodes in one group and three in the other it is a descriptive observation for this panel and window length, not a tested difference or an early-warning rule.

\section{Scope and limits of the closed form}

The time-integrated violation of the FDT has a closed form for any multivariate linear Langevin system, and a single fitted drift and noise covariance yield a family of nonequilibrium metrics: a total violation, the bounded share of it that is directional, the direction of probability flow and the response to localised driving.
For OU processes, nonequilibrium is already characterised in closed form by several functionals of $(\bm{\Gamma},\bm{\mathcal V}_\infty,\mathbf{Q})$: the entropy production rate and time-reversal asymmetry~\cite{Gilson2023_PRE_OUEPR,Lynn2021_PNAS_EPR,GodrecheLuck2019_JPhysA_OUNESS}, a scalar that sums the departure from equilibrium over the whole system; the steady-state current $\mathbf{J}_{ss}$, which gives direction~\cite{NartalloKaluarachchi2024_PRE_DirectedNetworks}; the decomposition of the drift into dissipative and rotational parts~\cite{KwonAoThouless2005_PNAS_FixedPoints}; and the fluctuation--dissipation ratio matrix~\cite{GodrecheLuck2019_JPhysA_OUNESS}, which carries the same information as $\mathbf{I}_\infty$.
Unlike the entropy production, a single number, and the ratio matrix, whose entries do not refer to individual pairs of variables, $\mathbf{I}_\infty$ is a difference of covariances: $\bm{\mathcal V}_\infty$ minus $\tfrac12\bm{\Gamma}^{-1}\mathbf{Q}$, its form at detailed balance. Each entry is thus the violation of one pair and can be normalised and aggregated by node and network; $\mathbf{I}_\infty$ also separates magnitude from directional share and gives the perturbative maps~\cite{Deco2023_PRE_FDT} from the same fit, for any cohort size.
Unlike the stationary ratio matrix, the closed forms also cover finite lags and non-stationary, transient regimes, such as the relaxation after a perturbation or a change of state.

The applications show what separating magnitude from directional share buys.
In the brain, tasks move the dynamics further from equilibrium while lowering the directional share, and deep sleep brings them closer without changing it; a model-free irreversibility index agrees with the total violation, not with $\rho_{\mathrm{brk}}$, because it is unnormalised, and the two agree once magnitude is held fixed (\SIsec{sec:SM_insideout}, \SIfig{fig:SM_insideout}).
The same separation sets the main caveat on $\rho_{\mathrm{brk}}$: a global common mode adds a symmetric component to the violation and lowers the directional share.
Within brain conditions co-movement accounts for part of $\rho_{\mathrm{brk}}$, and the task effects of RELATIONAL, WM and LANGUAGE survive it (\SIfig{fig:SM_null_model}f--h); for a market panel it accounts for most of the global value, so directional information there must come from the structure of $\tilde{\mathbf{J}}_{ss}$, not from its overall share.
The diagonal of $\mathbf{I}_\infty$ also admits an effective-temperature reading~\cite{Cugliandolo1997_PRL_FDT} (\SIsec{sec:SM_teff}).

Several limitations bound these results.
The construction presumes an adequate linear Langevin description: for the brain, a linearised Hopf model; for markets, an Ornstein--Uhlenbeck process, which is most strained for heavy-tailed, volatility-clustered returns.
The antisymmetric part is small in the brain data and does not clearly exceed the estimation noise in the wakefulness dataset (\SIfig{fig:SM_null_model}).
The comparison between the two awake datasets is confounded by acquisition.
The task hubs are likely shaped by the stimulus design, which the model absorbs in the absence of an input term.
The market results are retrospective, use strongly overlapping windows and lag the events by construction, and the node-level split between endogenous and exogenous episodes rests on five episodes and an exploratory choice of pre-onset length.
None of the applications establishes a mechanism beyond the fitted linear Langevin description.

The most immediate extension is to systems with memory, where a Markovian embedding would bring generalised Langevin dynamics back within the scope of Eq.~\eqref{eq:res_Iinf}.
Whether a system lies within the Markovian class can itself be tested from its fluctuations.
For Markovian dynamics, generalised FDTs hold even away from equilibrium, with the response fixed by fluctuations weighted by the stationary distribution~\cite{Agarwal1972_ZPhys_NonthermalFDT}; their violation therefore signals hidden degrees of freedom rather than broken detailed balance, and has been proposed as a test of Markovianity~\cite{Willareth2017_EPL_GFDTMarkov,Engbring2023_PRX_NonlinearFDTMarkov}, recently applied to brain dynamics~\cite{Geli2026_PLoSCB_FDTest}.
The equilibrium FDT and its Markovian generalisation thus probe two different properties, memory and irreversibility; within the Markovian class, $\mathbf{I}_\infty$ measures the second alone.
More broadly, gene-regulatory networks~\cite{Paulsson2005_PhysLifeRev_GeneExpression} and ecological communities~\cite{Ives2003_EcolMonogr_MAR} are routinely described by linear Langevin or multivariate autoregressive approximations and are immediately accessible to the same analysis.
Climate is a particularly direct case: stochastic climate models~\cite{Hasselmann1976_Tellus_StochasticClimate} and the linear inverse models used for sea-surface temperature and atmospheric variability~\cite{PenlandSardeshmukh1995_JClim_LIM,DelSole2004_SurvGeophys_QGTurbulence} are multivariate OU processes, and fluctuation--dissipation relations have long been used there to estimate the response to forcing~\cite{Leith1975_JAS_ClimateFDT}.
For any such fitted model, the closed form adds the departure from equilibrium and the direction of the underlying probability currents, also when the OU process is a latent state observed with noise.
Where a system can be observed but not driven, which is the common case outside the laboratory, recovering both its distance from equilibrium and its response to hypothetical perturbations from spontaneous fluctuations alone is, in our view, the most useful consequence of the result.

\clearpage
\section{Methods}
\label{sec:methods}

\subsection{Ornstein--Uhlenbeck dynamics and linear response}

We consider the $d$-dimensional linear Langevin (OU) process
\begin{equation}
\label{eq:OU_dynamics}
\dot{\bm{x}}(t)=-\bm{\Gamma}\,\bm{x}(t)+\bm{\eta}(t),
\end{equation}
with $\bm{\Gamma}\in\R^{d\times d}$ such that $-\bm{\Gamma}$ is Hurwitz (all eigenvalues of $\bm{\Gamma}$ in the open right half-plane, which guarantees a stationary state) and zero-mean Gaussian white noise
\begin{equation}
\label{eq:noise_cov}
\langle\bm{\eta}(t)\,\bm{\eta}(s)^\top\rangle=\mathbf{Q}\,\delta(t-s),\qquad
\mathbf{Q}=\mathbf{Q}^\top\succ0 .
\end{equation}
The stationary covariance $\bm{\mathcal V}_\infty=\lim_{t\to\infty}\langle\bm{x}\bm{x}^\top\rangle$ solves the Lyapunov equation
\begin{equation}
\label{eq:Lyapunov}
\bm{\Gamma}\,\bm{\mathcal V}_\infty+\bm{\mathcal V}_\infty\bm{\Gamma}^\top=\mathbf{Q}.
\end{equation}
In the stationary regime the two-time covariance and the response to a small additive perturbation $\bm{h}(t)$ are, for $\tau=t-s>0$,
\begin{equation}
\label{eq:Ctau}
\mathbf{C}(\tau)=\langle\bm{x}(t+\tau)\bm{x}(t)^\top\rangle=e^{-\bm{\Gamma}\tau}\bm{\mathcal V}_\infty,
\qquad
\mathbf{R}(\tau)=\frac{\delta\langle\bm{x}(t+\tau)\rangle}{\delta\bm{h}(t)}=e^{-\bm{\Gamma}\tau},
\end{equation}
and the integrated response tends to the static susceptibility
\begin{equation}
\label{eq:chi_inf}
\bm{\chi}_\infty=\int_0^\infty\mathbf{R}(\tau)\,\dd\tau=\bm{\Gamma}^{-1}.
\end{equation}
A constant drive $\bm{h}_0$ therefore shifts the stationary mean by $\delta\bm{m}_\infty=\bm{\Gamma}^{-1}\bm{h}_0$, and the $j$-th column of $\bm{\Gamma}^{-1}$ is the perturbability map of a unit drive at node $j$.
The non-stationary $(t,s)$ forms, and the invariance of everything below to additive deterministic trends, are derived in \SIsec{sec:SM_OU} and \SIsec{sec:SM_trends}; in practice the series are detrended before fitting.

\subsection{Integral violation of the FDT}

The matrix differential FDT violation is $\mathbf{V}(t,s)=\partial_s\mathbf{C}(t,s)-\tfrac12\mathbf{R}(t,s)\mathbf{Q}$, which vanishes at equilibrium (for isotropic noise $\mathbf{Q}=2T\mathbb{I}$ it is the usual $\partial_s C-TR$~\cite{Cugliandolo1997_PRL_FDT}).
Its integral over a lag window,
\begin{equation}
\label{eq:I_def}
\mathbf{I}(t,s)=\int_s^t\mathbf{V}(t,t')\,\dd t'
=\mathbf{C}(t,t)-\mathbf{C}(t,s)-\tfrac12\bm{\chi}(t,s)\mathbf{Q},
\end{equation}
is in the stationary regime $\mathbf{I}(\tau)=\tfrac12\bm{\Gamma}^{-1}(\mathbb{I}-e^{-\bm{\Gamma}\tau})(\bm{\Gamma}\bm{\mathcal V}_\infty-\bm{\mathcal V}_\infty\bm{\Gamma}^\top)$${}=\bm{\Gamma}^{-1}(\mathbb{I}-e^{-\bm{\Gamma}\tau})\mathbf{J}_{ss}$ and tends, for $\tau\to\infty$, to
\begin{equation}
\label{eq:I_infty}
\mathbf{I}_\infty
=\tfrac12\bm{\Gamma}^{-1}\bigl(\bm{\Gamma}\bm{\mathcal V}_\infty-\bm{\mathcal V}_\infty\bm{\Gamma}^\top\bigr)
=\bm{\mathcal V}_\infty-\tfrac12\bm{\Gamma}^{-1}\mathbf{Q}
=\bm{\Gamma}^{-1}\mathbf{J}_{ss},
\end{equation}
where the second equality uses the Lyapunov equation and holds for any symmetric positive-definite $\mathbf{Q}$ (\SIsec{sec:SM_transient}, \SIsec{sec:SM_equivalence}); we verified it numerically for random non-normal $\bm{\Gamma}$ and full $\mathbf{Q}$ to machine precision.
$\mathbf{I}_\infty$ vanishes if and only if $\bm{\Gamma}\bm{\mathcal V}_\infty$ is symmetric.
In terms of the lag-independent fluctuation--dissipation ratio matrix $\mathbf{X}$ of Ref.~\cite{GodrecheLuck2019_JPhysA_OUNESS}, defined by $\mathbf{R}(\tau)\,\tfrac12\mathbf{Q}=-\dot{\mathbf{C}}(\tau)\,\mathbf{X}$, one has $\mathbf{J}_{ss}=\tfrac12\mathbf{Q}(\mathbf{X}^{-1}-\mathbb{I})$ and therefore $\mathbf{I}_\infty=\tfrac12\bm{\Gamma}^{-1}\mathbf{Q}(\mathbf{X}^{-1}-\mathbb{I})$, with $\mathbf{X}=\mathbb{I}$ at detailed balance (\SIsec{sec:SM_equivalence}).
It splits into
\begin{equation}
\label{eq:Iskew_sym}
\mathbf{I}^{\mathrm{sym}}_\infty=\tfrac12(\mathbf{I}_\infty+\mathbf{I}_\infty^\top),\qquad
\mathbf{I}^{\mathrm{skew}}_\infty=\tfrac12(\mathbf{I}_\infty-\mathbf{I}_\infty^\top),
\end{equation}
and $\mathbf{I}^{\mathrm{skew}}_\infty$ is not the current, since left multiplication by $\bm{\Gamma}^{-1}$ mixes rows.
Sign convention: in every signed matrix the row index is the source and the column index the target ($\tilde J_{ss,ij}>0$: $i$ drives $j$).

\subsection{Variance normalisation and reported metrics}

$z$-scoring is the change of variables $\bm{z}=\mathbf{S}^{-1}\bm{x}$ with $\mathbf{S}=\Diag(\bm{\mathcal V}_\infty)^{1/2}$, under which bilinear forms transform as $\mathbf{B}\mapsto\mathbf{S}^{-1}\mathbf{B}\mathbf{S}^{-1}$ (\SIsec{sec:SM_varnorm}); this gives $\mathbf{I}^{(\mathrm{var})}_\infty$ [Eq.~\eqref{eq:res_Ivar}] and $\tilde{\mathbf{J}}_{ss}$ [Eq.~\eqref{eq:res_Jtilde}], both dimensionless and invariant under $x_i\mapsto\alpha_ix_i$.
With $N$ variables (the full set of definitions is in \SIsec{sec:SM_metrics}), defined here on $\mathbf{I}^{(\mathrm{var})}_\infty$ as used for the brain data (for the market panels the same formulas are applied to $\mathbf{I}_\infty$; see Market data): the node self term $I_{\mathrm{self}}(i)=I^{(\mathrm{var})}_{\infty,ii}$; the node total $I_{\mathrm{tot}}(i)=[N^{-1}\sum_j(I^{(\mathrm{var})}_{\infty,ij})^2]^{1/2}$; the global total violation $I^{\mathrm{RMS}}_{\mathrm{tot}}=[N^{-2}\sum_{ij}(I^{(\mathrm{var})}_{\infty,ij})^2]^{1/2}$; the directional index $\rho_{\mathrm{brk}}$ of Eq.~\eqref{eq:res_rho}, with the convention $\rho_{\mathrm{brk}}=0$ when $\mathbf{I}^{(\mathrm{var})}_\infty=\mathbf{0}$; the directed block flux between groups of nodes $A$ and $B$,
\begin{equation}
\label{eq:Jtilde_block}
\tilde J_{A\to B}=\frac{1}{|A||B|}\sum_{i\in A}\sum_{j\in B}\tilde J_{ss,ij},
\end{equation}
which stays exactly antisymmetric; and the net current $\phi_i=\sum_j\tilde J_{ss,ij}$ ($+$ net source, $-$ net sink).
The influence $P^{(\mathrm{gen})}$ and susceptibility $S^{(\mathrm{gen})}$ [Eq.~\eqref{eq:res_DP}] reduce, for isotropic noise $\mathbf{Q}=\sigma^2\mathbb{I}$, to the perturbability of Ref.~\cite{Deco2023_PRE_FDT} up to the factor $\beta=2/\sigma^2$ (\SIsec{sec:SM_deco}); we checked that the closed form and the perturbation-based construction agree to floating-point precision for every subject (\SIfig{fig:SM_neuro_response}d,e).
These ratios require non-vanishing denominators.
All antisymmetric and block quantities are computed per subject or window and aggregated afterwards.

\subsection{Whole-brain model and fitting}

Each cortical region $j$ is a Stuart--Landau oscillator with bifurcation parameter $a$, intrinsic frequency $\omega_j$ and noise amplitude $\sigma$, coupled through an effective connectivity $\mathbf{C}$~\cite{Deco2017_SciRep_Hopf}.
Linearised about the noise-driven fixed point ($a<0$), the real and imaginary parts form a $2N$-dimensional OU process~\cite{PonceAlvarez2024_SciRep_LinearHopf} whose drift $\bm{\Gamma}=-\mathbf{A}$ is minus the Jacobian $\mathbf{A}$, which has diagonal blocks $\Diag(\bm{a}-g\bm{s})+g\mathbf{C}$ ($s_i=\sum_jC_{ij}$) and off-diagonal blocks $\mp\Diag(\bm{\omega})$, with $\mathbf{Q}=\sigma^2\mathbb{I}$.
The BOLD signal is the real part; all quantities are computed on the full $2N$ system and restricted to the observed block before normalisation (\SIsec{sec:SM_lin_hopf}).
Per subject and condition, $\omega_j$ is the peak of the power spectrum of region $j$ in $0.008$--$0.08$~Hz, and $\mathbf{C}$ is fitted by pseudo-gradient descent~\cite{Gilson2016_PLoSCB_MOU,Monti2025_PRR_FDT} to the empirical zero-lag and lag-$\tau$ covariances, starting from structural connectivity (below), updating only structurally connected (and homotopic) pairs, and rescaling to $\max|C_{ij}|=0.2$; $a=-0.02$ and $\sigma=0.05$ are fixed for all nodes and subjects (details and multistart configuration in \SIsec{sec:SM_neuro_fitting}).
The lag is $\tau=3$~TR ($2.16$~s) for HCP, the largest lag that does not degrade the fit across tasks (\SIfig{fig:SM_neuro_tau}), and $\tau=1$~TR ($2.08$~s) for the sleep data.

\subsection{Brain data}

\emph{HCP.}
Parcellated BOLD series of 968 participants (REST1 and seven tasks: emotion, gambling, language, motor, relational, social, working memory; TR $0.72$~s) from the public release at \url{https://zenodo.org/records/14508470}~\cite{Roffet2025_SciRep_HCPHopfDL}, in the DK62 cortical parcellation~\cite{Desikan2006_NeuroImage_DKAtlas} (the 62 cortical regions of the DBS80 release), assigned to the seven Yeo networks~\cite{Yeo2011_SevenNetworks} (\SIsec{sec:SM_neuro_data}).
\emph{Structural connectivity.}
The group-average matrix released with the same data~\cite{Roffet2025_SciRep_HCPHopfDL}, built from multi-shell diffusion MRI of 32 HCP participants by generalised q-sampling tractography (DSI Studio; $2\times10^5$ streamlines seeded in white matter per participant), with fibre density between DBS80 regions as connection strength.
We use its 62 cortical regions, set its diagonal to zero and scale it to a maximum of $0.2$; it initialises $\mathbf{C}$, and its non-zero entries, together with the homotopic pairs, define the couplings that are fitted, for both datasets.
\emph{Sleep.}
The wakefulness and N3 data of a simultaneous EEG--fMRI study~\cite{TagliazucchiLaufs2014_Neuron_SleepDrifts}, in the same parcellation and with the preprocessing of Ref.~\cite{Deco2023_PRE_FDT} (TR $2.08$~s; sleep stages scored from the EEG); series of at least 200 volumes, 15 participants per stage, 12 in both (\SIsec{sec:SM_sleep_data}).
Each parcel series was detrended, $z$-scored and band-pass filtered ($0.008$--$0.08$~Hz, second-order Butterworth, zero-phase) before fitting.
Stationarity was assessed per series with ADF, DF-GLS and Phillips--Perron unit-root tests (a series is stationary when at least two of the three support it at $\alpha=0.05$), and goodness of fit by the correlation between empirical and model covariances at the fitted and at a held-out lag (\SIfig{fig:SM_neuro_stationarity}, \SIfig{fig:SM_neuro_gof}).

\subsection{Market data and fitting}

Daily adjusted closing prices (Yahoo Finance, \texttt{yfinance}) of two 22-equity NYSE panels with two equities per GICS sector~\cite{MSCI_GICS}: the 1985 panel (AEP, AXP, BA, CMCSA, CNP, CVX, DD, DIS, F, FRT, HPQ, IBM, IP, JNJ, KO, MCD, MMM, MO, MRK, WFC, WY, XOM; 1985-01 to 2026-08) used for the main results, and the 2015 panel (2015-01 to 2026-08) used as a composition check (\SIsec{sec:SM_mark_data}).
Log returns were filtered by a single causal fourth-order Butterworth band-pass ($1/252$--$1/5$ cycles per trading day), and OU parameters were estimated by conditional maximum likelihood refined by gradient descent with multistart (\SIsec{sec:SM_ou_estimators}) in 12-month windows advanced by one month (489 windows for the 1985 panel, 129 for the 2015 panel), each plotted at its end date.
For the market panels all metrics are computed on $\mathbf{I}_\infty$ itself, without variance normalisation: the series are daily log returns, which share units and comparable scales, and the comparison is between windows of the same panel rather than between systems.
Episode dates (onset, trough, and end of the bear market, taken as the first close $20\%$ above the trough, a threshold rule of the kind used to date bull and bear markets~\cite{LundeTimmermann2004_JBES_BullBear}) are listed in \SItab{tab:SM_mark_crises}; recessions follow the NBER chronology~\cite{NBER_BusinessCycleDates}.
Ending the crisis periods at the trough instead selects the same windows for the dot-com bust and the global financial crisis.

\subsection{Node-level crisis profiles}

For an episode with crash onset $t_0$ and crisis end $t_1$, each window with end date $w_n$ is assigned to the baseline if $t_0-(m_p+m_b)/12\le w_n<t_0-m_p/12$, to the pre-onset period if $t_0-m_p/12\le w_n<t_0$, and to the crisis period if $t_0\le w_n<t_1$, with $m_p=3$ and $m_b=24$ months; pre-onset windows contain no data from after $t_0$.
The relative pre-onset change of ticker $i$ is
\begin{equation}
r_i^{\mathrm{pre}}=\frac{\langle I_{\mathrm{self}}(i)\rangle_{\mathrm{pre}}-\langle I_{\mathrm{self}}(i)\rangle_{\mathrm{base}}}
{\lvert\langle I_{\mathrm{self}}(i)\rangle_{\mathrm{base}}\rvert},
\end{equation}
with $\langle\cdot\rangle$ the mean over the windows of a period, and $r_i^{\mathrm{crisis}}$ is defined in the same way.
Within each episode the changes are $z$-scored across the 22 tickers; the pre-onset score of a ticker is the mean of $z_i^{\mathrm{pre}}$ over episodes and its resilience score the mean of $-z_i^{\mathrm{crisis}}$.
The market-level signals are the relative change of the ticker-mean $I_{\mathrm{self}}$ and the fraction of tickers with $r_i^{\mathrm{pre}}>0$.
Episodes are classified a priori~\cite{SornetteHelmstetter2003_PhysicaA_EndoExo,JohansenSornette2010_BrusselsEconRev_Crashes} as structural (Black Monday, dot-com bust, global financial crisis) or exogenous (COVID-19 crash, 2025 tariff crash).
The sensitivity to $m_p$ and $m_b$ is reported in \SIfig{fig:SM_mark_nodes}.

\subsection{Statistics}

Brain conditions were compared per subject with paired Wilcoxon signed-rank tests (HCP conditions, same subjects) or Mann--Whitney tests (W vs N3, W vs REST1), with rank-biserial effect sizes and Benjamini--Hochberg correction~\cite{BenjaminiHochberg1995_JRSSB_FDR}.
The direction of each block flux was tested with a sign-flip permutation test: each subject's sign is flipped with probability $1/2$, the cohort median recomputed, and the two-sided $p$-value taken from $10^4$ permutations.
Whether the antisymmetric magnitude exceeds estimation noise was tested with a null model that symmetrises each subject's coupling, simulates and refits (\SIfig{fig:SM_null_model}).
Conditions were decoded from network-level IV--FDT features with a logistic-regression classifier on held-out subjects (\SIfig{fig:SM_neuro_response}).
Market results are descriptive; consecutive windows share eleven of twelve months and no significance is attached to them.

\section*{Data availability}

Parcellated Human Connectome Project BOLD series are publicly available at \url{https://zenodo.org/records/14508470}~\cite{Roffet2025_SciRep_HCPHopfDL} (CC-BY 4.0) in the DBS80 parcellation, of which the 62 cortical regions were used; raw HCP data require the WU-Minn HCP Consortium data-use agreement.
The group-average structural connectivity is distributed with the same record~\cite{Roffet2025_SciRep_HCPHopfDL}.
The sleep data are those of Refs.~\cite{TagliazucchiLaufs2014_Neuron_SleepDrifts,Deco2023_PRE_FDT} and are available upon request.
Equity prices were downloaded from Yahoo Finance via the \texttt{yfinance} package; the ticker panels are listed in the Methods and in the code repository.
The derived data (fitted model parameters, per-subject and per-window IV--FDT metrics, and the source data of all figures) are available at Zenodo, \url{https://doi.org/10.5281/zenodo.24835553}.

\section*{Code availability}

Code implementing the analytic IV--FDT framework and reproducing all results in this manuscript and its Supplementary Information is available at \url{https://github.com/juanmontiz/analytic-ivfdt}.

\bibliography{Analytical_FDT_References,Analytical_FDT_SupMat_References}

\section*{Acknowledgements}

Data were provided in part by the Human Connectome Project, WU-Minn Consortium (Principal Investigators: David Van Essen and Kamil Ugurbil; 1U54MH091657) funded by the 16 NIH Institutes and Centers that support the NIH Blueprint for Neuroscience Research; and by the McDonnell Center for Systems Neuroscience at Washington University.
J.M.M. acknowledges support from CONICET (PIP 2021-3245) and Universidad Nacional de Rosario (PID 80020230200067UR).
G.D. acknowledges support from the European Research Council (ERC Synergy, Horizon Europe; project NEMESIS, NEurological MEchanismS of Injury, and Sleep-like cellular dynamics, grant 101071900) and from MICIU/AEI/10.13039/501100011033 and ERDF ``A way of making Europe'' (grants PID2024-155136NI-I00 and PID2022-136216NB-I00).

\section*{Author contributions}

J.M.M. conceived the study, developed the theory and the methodology, performed the formal analysis, validation and investigation, and wrote the original draft.
J.M.M., T.B.-B., S.M.G. and G.D. wrote the software.
J.M.M., T.B.-B., S.M.G. and M.L.K. curated the data.
All authors provided resources.
J.M.M., T.B.-B. and S.M.G. prepared the figures.
J.M.M., M.L.K. and G.D. supervised the work and acquired funding, and J.M.M. and G.D. administered the project.
All authors reviewed and edited the manuscript.
T.B.-B. and S.M.G. contributed equally to this work.

\section*{Competing interests}

The authors declare no competing interests.

\clearpage

\clearpage
\setcounter{section}{0}
\setcounter{subsection}{0}
\setcounter{figure}{0}
\setcounter{table}{0}
\setcounter{equation}{0}
\renewcommand{\figurename}{Supplementary Fig.}
\renewcommand{\tablename}{Supplementary Table}
\renewcommand{\theequation}{S\arabic{equation}}
\renewcommand{\thefigure}{\arabic{figure}}
\renewcommand{\thetable}{\arabic{table}}
\renewcommand{\thesection}{\arabic{section}}
\renewcommand{\thesubsection}{\thesection.\arabic{subsection}}
\renewcommand{\thesubsubsection}{\thesubsection.\arabic{subsubsection}}
\renewcommand{\theHequation}{S.\arabic{equation}}
\renewcommand{\theHfigure}{S.\arabic{figure}}
\renewcommand{\theHtable}{S.\arabic{table}}
\renewcommand{\theHsection}{S.\arabic{section}}
\renewcommand{\theHsubsection}{S.\arabic{section}.\arabic{subsection}}
\renewcommand{\theHsubsubsection}{S.\arabic{section}.\arabic{subsection}.\arabic{subsubsection}}
\makeatletter
\def\@sectioncntformat#1{Supplementary Note \thesection:\quad}
\makeatother

\begin{center}
{\large\bfseries Supplementary Information for:}\\[0.3cm]
{\large\bfseries Closed-form quantification of nonequilibrium in linear Langevin systems}
\end{center}
\vspace{0.3cm}
\noindent
References cited in this Supplementary Information are listed in the reference list of the main text.

\noindent
This Supplementary Information contains the derivations behind the closed-form integral violation of the fluctuation--dissipation theorem (IV--FDT) and the metrics derived from it (Section~\ref{SI-sec:SM_math}), the estimators used to fit Ornstein--Uhlenbeck (OU) processes (Section~\ref{SI-sec:SM_ou_estimators}), and, for each of the two applications, the data and fitting procedures followed by the supplementary results: whole-brain fMRI (Sections~\ref{SI-sec:SM_neuro} and~\ref{SI-sec:SM_neuro_results}, Supplementary Figs.~\ref{SI-fig:SM_neuro_stationarity}--\ref{SI-fig:SM_neuro_flux_parcels} and Supplementary Tables~\ref{SI-tab:SM_neuro_data}--\ref{SI-tab:SM_flux_sources}, including region- and network-level tests of the brain-state differences, Section~\ref{SI-sec:SM_regional}) and equity markets (Sections~\ref{SI-sec:SM_mark} and~\ref{SI-sec:SM_mark_results}, Supplementary Figs.~\ref{SI-fig:SM_mark_stationarity}--\ref{SI-fig:SM_mark_nodes} and Supplementary Table~\ref{SI-tab:SM_mark_crises}), and a comparison of the directional index with a model-free irreversibility index (Section~\ref{SI-sec:SM_insideout}, Supplementary Fig.~\ref{SI-fig:SM_insideout}).
Figure and equation numbers without the prefix ``Supplementary'' or ``S'' refer to the main text.

\addtocontents{toc}{\protect\setcounter{tocdepth}{2}}%
\tableofcontents
\clearpage

\section{Extended derivations}
\label{SI-sec:SM_math}

This section collects the derivations that the main text and its Methods state only in closed, stationary form: the two-time covariance and linear response of the OU process (Sec.~\ref{SI-sec:SM_OU}); the invariance of the IV--FDT to deterministic trends (Sec.~\ref{SI-sec:SM_trends}); the transient $(t,s)$ expressions for the differential and integral FDT violation (Sec.~\ref{SI-sec:SM_transient}); the equivalence of the three forms of $\mathbf{I}_\infty$ (Sec.~\ref{SI-sec:SM_equivalence}); the variance-normalisation algebra (Sec.~\ref{SI-sec:SM_varnorm}); the full set of node-, block- and global-level metrics (Sec.~\ref{SI-sec:SM_metrics}); the OU representation of the linearised Hopf model (Sec.~\ref{SI-sec:SM_lin_hopf}); the analytic reconstruction of the perturbative FDT deviations of Deco \emph{et al.} (Sec.~\ref{SI-sec:SM_deco}); complementary nonequilibrium metrics (Sec.~\ref{SI-sec:SM_epr}); and an effective temperature reading of the diagonal of $\mathbf{I}_\infty$ (Sec.~\ref{SI-sec:SM_teff}).

\subsection{Two-time covariance and linear response of the OU process}
\label{SI-sec:SM_OU}

We use the OU process of Eq.~\eqref{eq:OU_dynamics}, with noise covariance $\mathbf{Q}$ [Eq.~\eqref{eq:noise_cov}] and stationary covariance $\bm{\mathcal V}_\infty$ solving the Lyapunov equation [Eq.~\eqref{eq:Lyapunov}], and denote the initial condition $\bm{x}(0)=\bm{x}_0$, with $\langle\bm{x}_0\rangle=\bm{0}$ and $\langle\bm{x}_0\bm{x}_0^\top\rangle=\bm{\mathcal V}_0$.
Angular brackets denote ensemble averages over realisations of the noise and initial conditions.

The formal solution of~\eqref{eq:OU_dynamics} is
\begin{equation}
\label{SI-eq:OU_solution}
\bm{x}(t)
=
e^{-\bm{\Gamma}t}\,\bm{x}_0
+
\int_{0}^{t} e^{-\bm{\Gamma}(t-\tau)}\,\bm{\eta}(\tau)\,d\tau .
\end{equation}
For $s\le t$ we define the two-time covariance
\begin{equation}
\label{SI-eq:Cts_def}
\mathbf{C}(t,s)
:=
\big\langle \bm{x}(t)\,\bm{x}(s)^\top \big\rangle .
\end{equation}
Inserting~\eqref{SI-eq:OU_solution} at times $t$ and $s$ and using $\langle \bm{x}_0\,\bm{\eta}(\cdot)^\top\rangle=\bm{0}$ and $\langle \bm{\eta}(\tau)\,\bm{\eta}(\sigma)^\top\rangle=\mathbf{Q}\,\delta(\tau-\sigma)$ one obtains the standard decomposition
\begin{align}
\mathbf{C}(t,s)
&=
e^{-\bm{\Gamma}t}\,\bm{\mathcal{V}}_0\,e^{-\bm{\Gamma}^\top s}
+
\int_{0}^{s}
e^{-\bm{\Gamma}(t-\tau)}\,\mathbf{Q}\,e^{-\bm{\Gamma}^\top (s-\tau)}\,d\tau,
\qquad s\le t.
\label{SI-eq:Cts_integral_t_s}
\end{align}
Using the Lyapunov equation~\eqref{eq:Lyapunov}, the integral in~\eqref{SI-eq:Cts_integral_t_s} can be evaluated in closed form, yielding
\begin{equation}
\label{SI-eq:C_closed_form}
\mathbf{C}(t,s)
=
e^{-\bm{\Gamma}(t-s)} \bm{\mathcal{V}}_\infty
+
e^{-\bm{\Gamma}t}\,\big(\bm{\mathcal{V}}_0 - \bm{\mathcal{V}}_\infty\big)\,e^{-\bm{\Gamma}^\top s},
\qquad s\le t.
\end{equation}
In particular, $\mathbf{C}(0,0)=\bm{\mathcal{V}}_0$ and
\begin{equation}
\label{SI-eq:Cts_from_Css}
\mathbf{C}(t,s)
=
e^{-\bm{\Gamma}(t-s)} \mathbf{C}(s,s),
\qquad s\le t.
\end{equation}

In the stationary regime, the covariance becomes time-translation invariant, $\mathbf{C}(t,s) = \mathbf{C}(t-s)$, and for $\tau:=t-s\ge 0$ one recovers
\begin{equation}
\label{SI-eq:Ctau}
\mathbf{C}(\tau)
=
\langle \bm{x}(t+\tau)\,\bm{x}(t)^\top \rangle
=
e^{-\bm{\Gamma}\tau}\,\bm{\mathcal V}_\infty,
\qquad \tau \ge 0,
\end{equation}
with $\mathbf{C}(-\tau)=\mathbf{C}(\tau)^\top=\bm{\mathcal V}_\infty e^{-\bm{\Gamma}^\top \tau}$.

\subsubsection{Linear response and integrated susceptibility}

To define the causal response, it is convenient to introduce a small additive perturbation $\bm{h}(t)$,
\begin{equation}
\label{SI-eq:OU_perturbed}
\dot{\bm{x}}(t)
=
- \bm{\Gamma}\,\bm{x}(t)
+
\bm{h}(t)
+
\bm{\eta}(t).
\end{equation}
The mean $\bm{m}(t) := \langle \bm{x}(t) \rangle$ evolves as
\begin{equation}
\dot{\bm{m}}(t)
=
- \bm{\Gamma}\,\bm{m}(t)
+
\bm{h}(t),
\end{equation}
and the matrix-valued response function is defined by
\begin{equation}
\label{SI-eq:R_def}
\delta \bm{m}(t)
=
\int_{-\infty}^t \mathbf{R}(t,s)\,\bm{h}(s)\,ds,
\qquad
\mathbf{R}_{ij}(t,s)
=
\left.
\frac{\delta \langle x_i(t) \rangle}{\delta h_j(s)}
\right|_{\bm{h}=0},
\quad t>s.
\end{equation}
Equivalently, one can define $\mathbf{R}(t,s)$ from the noise response as $\mathbf{R}(t,s)=\langle \bm{x}(t)\,\bm{\eta}(s)^\top\rangle\,\mathbf{Q}^{-1}$, which yields the same Green’s function.
Using~\eqref{SI-eq:OU_solution} and the noise covariance~\eqref{eq:noise_cov} one obtains the closed form
\begin{equation}
\label{SI-eq:R_closed}
\mathbf{R}(t,s)
=
\begin{cases}
e^{-\bm{\Gamma}(t-s)}, & t>s,\\[4pt]
\mathbf{0}, & t\le s.
\end{cases}
\end{equation}
In the stationary regime we can write $\mathbf{R}(t,s)=\mathbf{R}(\tau)$ with
\begin{equation}
\label{SI-eq:Rtau}
\mathbf{R}(\tau)
=
\Theta(\tau)\,e^{-\bm{\Gamma}\tau},
\qquad
\Theta(\tau)=
\begin{cases}
1, & \tau>0,\\
0, & \tau\le 0.
\end{cases}
\end{equation}
The matrix-valued integrated response (susceptibility) is defined by
\begin{equation}
\label{SI-eq:chi_tau}
\bm{\chi}(t,s)
:=
\int_s^t \mathbf{R}(t,u)\,du,
\qquad t\ge s,
\end{equation}
which, using~\eqref{SI-eq:R_closed}, depends only on the lag $\tau=t-s$:
\begin{equation}
\bm{\chi}(t,s) = \bm{\chi}(\tau)
=
\int_0^\tau e^{-\bm{\Gamma}u}\,du.
\end{equation}
For $\bm{\Gamma}$ with $-\bm{\Gamma}$ Hurwitz (hence invertible) this integral admits the closed form
\begin{equation}
\label{SI-eq:chi_general}
\bm{\chi}(t,s)
=
\bm{\chi}(\tau)
=
\bm{\Gamma}^{-1}\!\big(\mathbb{I}-e^{-\bm{\Gamma}\tau}\big),
\qquad \tau>0,
\end{equation}
and the static susceptibility is obtained in the limit $\tau\to\infty$,
\begin{equation}
\label{SI-eq:chi_inf}
\bm{\chi}_\infty
:=
\int_0^\infty \mathbf{R}(\tau)\,d\tau
=
\bm{\Gamma}^{-1}.
\end{equation}

\subsection{Deterministic trends and non-zero means}
\label{SI-sec:SM_trends}
In practical applications, particularly in neuroimaging and other complex systems, observed signals often exhibit deterministic trends, slow drifts, or non-zero means.
For instance, fMRI BOLD time series are typically contaminated by scanner drifts and physiological artifacts that manifest as low-frequency polynomial or linear trends.
It is therefore crucial to establish how the presence of a deterministic trend $\bm{m}(t)$ affects the analytical IV--FDT framework.

Consider the extended multivariate linear Langevin equation with an additive deterministic forcing $\bm{h}(t)$:
\begin{equation}
\label{SI-eq:OU_forced}
\dot{\bm{x}}(t)
=
- \bm{\Gamma}\,\bm{x}(t)
+
\bm{h}(t)
+
\bm{\eta}(t),
\end{equation}
where $\bm{h}(t) \in \R^d$ is a deterministic function of time (e.g., a constant offset, a linear ramp, or a polynomial).

By taking the ensemble average of Eq.~\eqref{SI-eq:OU_forced} and using the fact that $\langle \bm{\eta}(t) \rangle = \bm{0}$, the deterministic mean trajectory $\bm{m}(t) := \langle \bm{x}(t) \rangle$ evolves according to the ordinary differential equation:
\begin{equation}
\label{SI-eq:mean_dynamics}
\dot{\bm{m}}(t)
=
- \bm{\Gamma}\,\bm{m}(t)
+
\bm{h}(t).
\end{equation}
We can then decompose the full stochastic process into its deterministic mean and a zero-mean fluctuating component:
\begin{equation}
\label{SI-eq:decomposition}
\bm{x}(t) = \bm{m}(t) + \bm{y}(t),
\end{equation}
where $\bm{y}(t) := \bm{x}(t) - \bm{m}(t)$ represents the stochastic fluctuations around the trend.
Subtracting Eq.~\eqref{SI-eq:mean_dynamics} from Eq.~\eqref{SI-eq:OU_forced} yields the dynamics of the fluctuating component:
\begin{equation}
\label{SI-eq:fluctuation_dynamics}
\dot{\bm{y}}(t)
=
- \bm{\Gamma}\,\bm{y}(t)
+
\bm{\eta}(t).
\end{equation}
Crucially, Eq.~\eqref{SI-eq:fluctuation_dynamics} is \emph{identical} to the homogeneous OU process defined in Eq.~\eqref{eq:OU_dynamics}.
Because the Langevin equation is linear and the noise is additive, the deterministic trend $\bm{m}(t)$ and the stochastic fluctuations $\bm{y}(t)$ completely decouple.

This decoupling has profound implications for the fluctuation--dissipation framework.
All second-order statistical quantities that enter the IV--FDT depend exclusively on the fluctuations $\bm{y}(t)$:
\begin{enumerate}
    \item \textbf{Autocovariance:} The two-time covariance is defined as $\mathbf{C}(t,s) = \langle (\bm{x}(t)-\bm{m}(t))(\bm{x}(s)-\bm{m}(s))^\top \rangle = \langle \bm{y}(t)\bm{y}(s)^\top \rangle$, which is entirely independent of $\bm{m}(t)$.
    \item \textbf{Linear Response:} The response function $\mathbf{R}(t,s)$ measures the change in the mean state due to a perturbation.
    Since the homogeneous drift matrix $-\bm{\Gamma}$ governs the relaxation of both the mean and the fluctuations, $\mathbf{R}(t,s) = \Theta(t-s)e^{-\bm{\Gamma}(t-s)}$ remains unchanged.
    \item \textbf{IV--FDT:} Consequently, the stationary covariance $\bm{\mathcal{V}}_\infty$, the static susceptibility $\bm{\chi}_\infty = \bm{\Gamma}^{-1}$, and the asymptotic IV--FDT matrix $\mathbf{I}_\infty = \bm{\mathcal{V}}_\infty - \frac{1}{2}\bm{\Gamma}^{-1}\mathbf{Q}$ are completely invariant to the presence of any additive deterministic trend $\bm{h}(t)$.
\end{enumerate}

\paragraph{Practical implications for empirical data.}
While the theoretical IV--FDT is invariant to deterministic trends, \emph{empirical} estimation of the covariance matrix is highly sensitive to them.
If a non-stationary mean $\bm{m}(t)$ is not removed from the observed data $\bm{x}_{\text{obs}}(t)$ before computing sample covariances, the resulting empirical covariance will be contaminated by the non-stationary trend.
This breaks the assumption of time-translation invariance, leads to a spurious estimation of the drift matrix $\bm{\Gamma}$, and yields artificially inflated or biased IV--FDT values.

Therefore, to correctly apply the IV--FDT framework to empirical signals with trends, one must explicitly estimate and remove the deterministic component prior to any statistical analysis.
The standard pipeline consists of:
\begin{enumerate}
    \item \textbf{Trend estimation and detrending:} Estimate $\hat{\bm{m}}(t)$ from the observed data $\bm{x}_{\text{obs}}(t)$ using an appropriate model (e.g., linear/polynomial regression, high-pass filtering, or spline detrending).
    \item \textbf{Extraction of fluctuations:} Compute the detrended time series $\hat{\bm{y}}(t) = \bm{x}_{\text{obs}}(t) - \hat{\bm{m}}(t)$.
    \item \textbf{Parameter estimation and IV--FDT computation:} Estimate $\bm{\Gamma}$ and $\mathbf{Q}$, compute the stationary covariance $\bm{\mathcal{V}}_\infty$, and evaluate the IV--FDT metrics using \emph{only} the centered fluctuations $\hat{\bm{y}}(t)$.
\end{enumerate}
In the context of the linearised Hopf whole-brain model applied to fMRI data, this procedure is fully consistent with standard neuroimaging preprocessing pipelines, where BOLD signals are routinely high-pass filtered and z-scored to isolate the zero-mean fluctuating component $\bm{y}(t)$ before fitting whole-brain models.

\FloatBarrier
\subsection{Full \texorpdfstring{$(t,s)$}{(t,s)} expressions for the differential and integral FDT violation}
\label{SI-sec:SM_transient}

The main text works with the stationary and asymptotic forms of the FDT violation.
Here we give the full, non-stationary $(t,s)$ derivation from which those forms follow.
Starting from the scalar FDT relation given in the Methods of the main text, Eq.~\eqref{eq:I_def}, the matrix differential FDT violation is defined as
\begin{align}
\label{SI-eq:SM_V_def}
\mathbf{V}(t,s)
&:=
\partial_s \mathbf{C}(t,s)
-
\frac{1}{2}\,\mathbf{R}(t,s)\,\mathbf{Q}.
\end{align}
At thermal equilibrium the FDT holds and $\mathbf{V}(t,s)\equiv\mathbf{0}$; out of equilibrium, $\mathbf{V}(t,s)$ quantifies, at each pair of times $(t,s)$, the difference between the decay of correlations and the linear response.

Using the closed-form two-time covariance $\mathbf{C}(t,s)$ of Sec.~\ref{SI-sec:SM_OU} and the relation
\begin{equation}
\label{SI-eq:SM_dCds_R}
\frac{\partial}{\partial s} \mathbf{C}(t,s)
=
-\mathbf{C}(t,s)\,\bm{\Gamma}^\top
+
\mathbf{R}(t,s)\,\mathbf{Q},
\end{equation}
one obtains the explicit expression
\begin{equation}
\label{SI-eq:SM_Vts_closed}
\mathbf{V}(t,s)
=
\frac{1}{2}\,\mathbf{R}(t,s)\,\mathbf{Q}
-
\mathbf{C}(t,s)\,\bm{\Gamma}^\top,
\qquad t>s.
\end{equation}
In the stationary regime, $\mathbf{C}(t,s)=\mathbf{C}(\tau)$ and $\mathbf{R}(t,s)=\mathbf{R}(\tau)$ depend only on the lag $\tau=t-s$.
Writing $\mathbf{V}(\tau):=\mathbf{V}(t,s)$, one finds
\begin{equation}
\label{SI-eq:SM_V_stationary}
\mathbf{V}(\tau)
=
e^{-\bm{\Gamma}\tau}
\Big(\bm{\Gamma}\,\bm{\mathcal V}_\infty - \frac{1}{2}\,\mathbf{Q}\Big)
=
e^{-\bm{\Gamma}\tau}
\Big(\frac{1}{2}\,\bm{\Gamma}\,\bm{\mathcal V}_\infty - \frac{1}{2}\,\bm{\mathcal V}_\infty \bm{\Gamma}^\top\Big),
\qquad \tau>0,
\end{equation}
where the two bracketed forms are equivalent by the Lyapunov equation [Eq.~\eqref{eq:Lyapunov}].
In the isotropic case $\mathbf{Q}=2T\mathbb{I}$ this reduces to
\begin{equation}
\label{SI-eq:SM_Vtau_def}
\mathbf{V}(\tau)
=
\partial_s \mathbf{C}(\tau)
-
T\,\mathbf{R}(\tau)
=
- \frac{d}{d\tau}\,\mathbf{C}(\tau)
-
T\,\mathbf{R}(\tau),
\qquad \tau>0,
\end{equation}
which matches the usual scalar definition.

Using the stationary forms of $\mathbf{C}(\tau)$ and $\mathbf{R}(\tau)$ given in Sec.~\ref{SI-sec:SM_OU}, equation~\eqref{SI-eq:SM_V_stationary} can be written explicitly as
\begin{equation}
\label{SI-eq:SM_Vtau_explicit}
\mathbf{V}(\tau)
=
e^{-\bm{\Gamma}\tau}
\left(
\bm{\Gamma}\,\bm{\mathcal V}_\infty - T\,\mathbb{I}
\right)
\quad\text{for }\mathbf{Q}=2T\mathbb{I},
\end{equation}
or, more generally, as the first form in~\eqref{SI-eq:SM_V_stationary} when $\mathbf{Q}$ is arbitrary.

The \emph{integral} violation of FDT accumulates the lag-dependent violation~\eqref{SI-eq:SM_V_def} over a time window and is defined as
\begin{align}
\label{SI-eq:SM_I_def}
\mathbf{I}(t,s)
&:=
\int_{s}^{t}\mathbf{V}(t,t')\,dt'
=
\mathbf{C}(t,t)
-
\mathbf{C}(t,s)
-
\frac{1}{2}\,\bm{\chi}(t,s)\,\mathbf{Q},
\end{align}
where $\bm{\chi}(t,s)$ is the integrated response of Eq.~\eqref{SI-eq:chi_tau}.
Substituting the closed forms of $\mathbf{C}(t,s)$ and $\bm{\chi}(t,s)$ [Eqs.~\eqref{SI-eq:C_closed_form} and~\eqref{SI-eq:chi_general}], and assuming $\bm{\Gamma}$ invertible, one arrives at a compact expression
\begin{equation}
\label{SI-eq:SM_I_closed_2}
\mathbf{I}(t,s)
=
\big(\mathbb{I}-e^{-\bm{\Gamma}\tau}\big)
\Big(\bm{\mathcal V}_\infty - \frac12\,\bm{\Gamma}^{-1}\mathbf{Q} \Big)
+
e^{-\bm{\Gamma}\tau}\,e^{-\bm{\Gamma}s}\,\big(\bm{\mathcal V}_0-\bm{\mathcal V}_\infty\big)\,
e^{-\bm{\Gamma}^\top s}\,\big(e^{-\bm{\Gamma}^\top \tau}-\mathbb{I}\big)
\end{equation}
which clearly separates the \emph{stationary} contribution from the \emph{transient} term that depends on the initial covariance $\bm{\mathcal V}_0$.

In the stationary regime (thermalized initial condition $\bm{\mathcal V}_0=\bm{\mathcal V}_\infty$ and/or $s\to\infty$ for fixed lag $\tau$), the transient term in~\eqref{SI-eq:SM_I_closed_2} vanishes and $\mathbf{I}(t,s)$ depends only on $\tau=t-s$, recovering the stationary IV--FDT of the main text.

\FloatBarrier
\subsection{Equivalence of the three forms of \texorpdfstring{$\mathbf{I}_\infty$}{I-infinity}}
\label{SI-sec:SM_equivalence}

For completeness we record explicitly that the three expressions for the asymptotic IV--FDT quoted in the main text are identical for \emph{any} symmetric positive-definite noise covariance $\mathbf{Q}$, and in particular do not require isotropy or diagonality.
Starting from
\begin{equation}
\label{SI-eq:SM_Iinf_form1}
\mathbf{I}_\infty
=
\tfrac12\,\bm{\Gamma}^{-1}\!\left(\bm{\Gamma}\bm{\mathcal V}_\infty
- \bm{\mathcal V}_\infty\bm{\Gamma}^\top\right),
\end{equation}
distributing $\bm{\Gamma}^{-1}$ and using $\bm{\Gamma}^{-1}\bm{\Gamma}=\mathbb{I}$ gives immediately
\begin{equation}
\label{SI-eq:SM_Iinf_form2}
\mathbf{I}_\infty
=
\tfrac12\left(\bm{\mathcal V}_\infty
- \bm{\Gamma}^{-1}\bm{\mathcal V}_\infty\bm{\Gamma}^\top\right),
\end{equation}
which uses only the invertibility of $\bm{\Gamma}$ (guaranteed by the Hurwitz condition on $-\bm{\Gamma}$).
Inserting the Lyapunov relation $\bm{\mathcal V}_\infty\bm{\Gamma}^\top = \mathbf{Q} - \bm{\Gamma}\bm{\mathcal V}_\infty$ into \eqref{SI-eq:SM_Iinf_form2} yields
\begin{equation}
\mathbf{I}_\infty
=
\tfrac12\left(\bm{\mathcal V}_\infty - \bm{\Gamma}^{-1}\mathbf{Q}
+ \bm{\mathcal V}_\infty\right)
=
\bm{\mathcal V}_\infty - \tfrac12\,\bm{\Gamma}^{-1}\mathbf{Q},
\label{SI-eq:SM_Iinf_form3}
\end{equation}
where the two contributions $\tfrac12\bm{\mathcal V}_\infty$ \emph{add} rather than cancel; the factor $\tfrac12$ therefore remains attached to $\bm{\Gamma}^{-1}\mathbf{Q}$ alone.

\paragraph{Symmetry structure.}
Identifying the steady-state probability current matrix
\begin{equation}
\mathbf{J}_{ss} := \bm{\Gamma}\bm{\mathcal V}_\infty - \tfrac12\mathbf{Q}
= \tfrac12\left(\bm{\Gamma}\bm{\mathcal V}_\infty
- \bm{\mathcal V}_\infty\bm{\Gamma}^\top\right),
\end{equation}
one has $\mathbf{I}_\infty = \bm{\Gamma}^{-1}\mathbf{J}_{ss}$.
The matrix $\mathbf{J}_{ss}$ is \emph{exactly} antisymmetric and vanishes if and only if detailed balance holds.
We emphasise, however, that $\mathbf{I}_\infty$ itself is \emph{not} antisymmetric in general: left-multiplication by $\bm{\Gamma}^{-1}$ does not preserve antisymmetry unless $\bm{\Gamma}$ is proportional to the identity.
This is precisely why the decomposition $\mathbf{I}_\infty = \mathbf{I}_\infty^{\mathrm{sym}} + \mathbf{I}_\infty^{\mathrm{skew}}$ carries non-trivial information.

\paragraph{Sign convention.}
Throughout, for every signed matrix the row index is the source and the column index is the target: a positive entry $(i,j)$ corresponds to $i\to j$.
The entry $\tilde{\mathbf{J}}_{ss}[X,Y]$ represents the projection of the phase-space circulation onto the coordinate plane $(X,Y)$. A directed arrow $X\!\to\!Y$ in the network-flux figures denotes a net current \emph{from} $X$ \emph{into} $Y$, i.e.\ the sign of $\tilde{\mathbf{J}}_{ss}[X,Y]$: $\tilde{\mathbf{J}}_{ss}[X,Y]>0$ indicates that fluctuations in $X$ lead those in $Y$ along a state-space circulation cycle, which we represent as a directed edge $X\!\to\!Y$.

Directional claims are anchored to $\tilde{\mathbf{J}}_{ss}$, which is exactly antisymmetric, and \emph{not} to $\mathbf{I}_\infty^{\mathrm{skew}}$.
Because $\mathbf{I}_\infty=\bm{\Gamma}^{-1}\mathbf{J}_{ss}$ and left-multiplication by $\bm{\Gamma}^{-1}$ mixes rows, the sign of an $\mathbf{I}_\infty^{\mathrm{skew}}$ entry need not match the sign of the corresponding current, and the two can disagree in sign.
$\mathbf{I}_\infty^{\mathrm{skew}}$ is retained here only as a magnitude decomposition.

\paragraph{Relation to the fluctuation--dissipation ratio matrix.}
Godr\`eche and Luck~\cite{GodrecheLuck2019_JPhysA_OUNESS} characterise the nonequilibrium stationary state of a multivariate OU process through a fluctuation--dissipation ratio (FDR) matrix $\mathbf{X}$, defined in the stationary state by
\begin{equation}
\label{SI-eq:SM_GL_FDR}
\mathbf{R}(\tau)\,\mathbf{D}=-\frac{\dd\mathbf{C}(\tau)}{\dd\tau}\,\mathbf{X},
\qquad \mathbf{D}=\tfrac12\mathbf{Q},
\end{equation}
which for isotropic noise reduces to the usual ratio between response and the derivative of the correlation in the literature on ageing systems~\cite{Cugliandolo1997_PRL_FDT}.
With $\mathbf{C}(\tau)=e^{-\bm{\Gamma}\tau}\bm{\mathcal V}_\infty$ and $\mathbf{R}(\tau)=e^{-\bm{\Gamma}\tau}$, one has $-\dd\mathbf{C}/\dd\tau=e^{-\bm{\Gamma}\tau}\bm{\Gamma}\bm{\mathcal V}_\infty$, so the FDR matrix does not depend on the lag,
\begin{equation}
\mathbf{X}^{-1}=\mathbf{D}^{-1}\bm{\Gamma}\bm{\mathcal V}_\infty ,
\end{equation}
and $\mathbf{X}=\mathbb{I}$ if and only if $\bm{\Gamma}\bm{\mathcal V}_\infty=\mathbf{D}$, that is, at detailed balance.
Since $\mathbf{J}_{ss}=\bm{\Gamma}\bm{\mathcal V}_\infty-\mathbf{D}$,
\begin{equation}
\label{SI-eq:SM_I_from_X}
\mathbf{J}_{ss}=\mathbf{D}\left(\mathbf{X}^{-1}-\mathbb{I}\right),
\qquad
\mathbf{I}_\infty=\bm{\Gamma}^{-1}\mathbf{D}\left(\mathbf{X}^{-1}-\mathbb{I}\right),
\end{equation}
which we verified numerically for random non-normal $\bm{\Gamma}$ and full $\mathbf{Q}$.
The two objects therefore contain the same information about the departure from equilibrium, and the closed form of $\mathbf{I}_\infty$ can be read as a consequence of the results of Ref.~\cite{GodrecheLuck2019_JPhysA_OUNESS}.
They are nonetheless different tools.
$\mathbf{X}$ is a dimensionless ratio referenced to the identity, and it is defined only through the matrix relation~\eqref{SI-eq:SM_GL_FDR}: its entry $X_{ij}$ is not the ratio of $R_{ij}$ to $\dot C_{ij}$ for the pair $(i,j)$, and sums or averages of its entries over groups of variables have no direct meaning.
$\mathbf{I}_\infty$ is the time-integrated difference between fluctuation and response, Eq.~\eqref{SI-eq:SM_Iinf_form1}, which vanishes at equilibrium and has the units of a covariance; each entry is the time-integrated mismatch for one pair of variables, and sums over groups of variables keep that meaning; it is the quantity estimated by perturbing a fitted model in Ref.~\cite{Deco2023_PRE_FDT} and from its unperturbed trajectories in Refs.~\cite{Monti2025_PRR_FDT,BerjagaBuisan2026_CellRep_ThermoConsciousness}, it can be variance-normalised and aggregated over nodes and groups of nodes (Sections~\ref{SI-sec:SM_varnorm} and~\ref{SI-sec:SM_metrics}), and its factorisation through the static susceptibility $\bm{\chi}_\infty=\bm{\Gamma}^{-1}$ gives the perturbability maps of Section~\ref{SI-sec:SM_deco}.

\FloatBarrier
\subsection{Variance-normalisation transformation algebra}
\label{SI-sec:SM_varnorm}

To compare nonequilibrium structure across variables with different scales and units, the main text introduces a variance-normalised version of the IV--FDT matrix.
Here we record the full transformation algebra behind it.
Under the linear change of variables $\bm{x}=\mathbf{S}\bm{z}$, vectors, linear maps and bilinear forms transform as
\begin{align}
\text{vectors:}\quad
\label{SI-eq:SM_S_transform_vectors}
& \bm{z} = \mathbf{S}^{-1}\bm{x},
\\[3pt]
\text{linear maps:}\quad
\label{SI-eq:SM_S_transform_linear_maps}
& \tilde{\mathbf{L}} = \mathbf{S}^{-1}\mathbf{L}\mathbf{S},
\qquad
\mathbf{L}\in\{\bm{\Gamma},\mathbf{R}(\tau),\bm{\chi}(\tau)\},
\\[3pt]
\text{bilinear forms:}\quad
\label{SI-eq:SM_S_transform_bilinear_forms}
& \tilde{\mathbf{B}} = \mathbf{S}^{-1}\mathbf{B}\,\mathbf{S}^{-T},
\qquad
\mathbf{B}\in\{\bm{\mathcal V}_\infty,\mathbf{C}(\tau),\mathbf{I}(\tau),\mathbf{I}_\infty\}.
\end{align}
The transpose is required for a general bilinear form; for the diagonal $\mathbf{S}$ used below, $\mathbf{S}^{-T}=\mathbf{S}^{-1}$.
Writing $\bm{\Delta}_\infty:=\Diag(\bm{\mathcal V}_\infty)$ for the diagonal matrix of stationary variances, the choice
\begin{equation}
\label{SI-eq:SM_S_def}
\mathbf{S}
:=
\bm{\Delta}_\infty^{1/2}
\end{equation}
turns the change of variables
\begin{equation}
\label{SI-eq:SM_z_def}
\bm{z}(t)
:=
\mathbf{S}^{-1} \bm{x}(t)
\end{equation}
into $z$-scoring of each component ($z_i = x_i/\sqrt{\mathcal V_{\infty,ii}}$).
The stationary covariance in the new coordinates is then
\begin{equation}
\label{SI-eq:SM_Vinf_tilde}
\tilde{\bm{\mathcal V}}_\infty
=
\mathbf{S}^{-1}\bm{\mathcal V}_\infty \mathbf{S}^{-1},
\end{equation}
which by construction has unit diagonal, $\Diag(\tilde{\bm{\mathcal V}}_\infty)=\mathbb{I}$, and from \eqref{SI-eq:SM_S_transform_bilinear_forms} the variance-normalised IV--FDT is
\begin{equation}
\label{SI-eq:SM_Iinf_var_def}
\mathbf{I}_\infty^{(\mathrm{var})}
:=
\mathbf{S}^{-1}\mathbf{I}_\infty \mathbf{S}^{-1},
\end{equation}
matching the definition given in the main text.
This object is dimensionless and invariant under rescaling of the original variables $x_i\mapsto \alpha_i x_i$, making it suitable for comparing nonequilibrium structure across brain regions, subjects and, more generally, across the three domains considered in this work.

\FloatBarrier
\subsection{Analytic reconstruction of the Deco~\emph{et al.} perturbability construction}
\label{SI-sec:SM_deco}

Deco~\emph{et al.}~\cite{Deco2023_PRE_FDT} study deviations from the equilibrium fluctuation--dissipation theorem (FDT) by (i) explicitly perturbing a linearised Hopf whole-brain model and (ii) comparing the measured linear response to the equilibrium FDT prediction.
Here we give the full derivation, summarised in the main text, showing that the same pairwise deviation matrix $D_{ij}$ and node-wise perturbability map $P_j$ follow analytically from the fitted drift $\bm{\Gamma}$, stationary covariance $\bm{\mathcal V}_\infty$ and noise covariance $\mathbf{Q}$, without performing any explicit perturbation.

Deco~\emph{et al.} consider two observables $A$ and $B$, apply a small constant perturbation $\varepsilon$ coupled to $B$ at time $t=0$, and measure the asymptotic change in $\langle A\rangle$.
For the linearised Hopf model they choose $A(\bm{x}) = x_i$ and $B(\bm{x}) = x_j$.
The (static) susceptibility is defined as
\begin{equation}
\chi_{ij}
=
\frac{\partial\langle x_i\rangle}{\partial\varepsilon}\bigg|_{\varepsilon=0}
=
\lim_{\varepsilon\to 0}
\frac{\langle x_i\rangle_j^\varepsilon - \langle x_i\rangle_0}{\varepsilon},
\end{equation}
where $\langle\cdot\rangle_j^\varepsilon$ denotes an average in the presence of a constant perturbation applied to node $j$.
The equilibrium FDT prediction for these observables would be
\begin{equation}
\chi_{ij}^{\mathrm{(eq)}}
=
\beta\,\langle x_i x_j\rangle_0
=
\beta\,(\bm{\mathcal V}_\infty)_{ij},
\end{equation}
where $\langle\cdot\rangle_0$ denotes averages in the unperturbed stationary state.
Deco~\emph{et al.} then define the \emph{pairwise FDT deviation}
\begin{equation}
D_{ij}^{\mathrm{Deco}}
:=
\frac{\beta\,\langle x_i x_j\rangle_0 - \chi_{ij}}{\chi_{ij}}
=
\frac{\beta\,(\bm{\mathcal V}_\infty)_{ij} - \chi_{ij}}{\chi_{ij}}.
\label{SI-eq:SM_Dij_Deco_def}
\end{equation}
In the Hopf implementation used in \cite{Deco2023_PRE_FDT}, the noise covariance is isotropic, $\mathbf{Q} = \sigma^2\mathbb{I}$, so that $2/\sigma^2$ plays the role of the inverse temperature, $\beta = 2/\sigma^2$.
They further summarise $D^{\mathrm{Deco}}_{ij}$ into a node-wise \emph{perturbability map} by averaging over receivers $i$:
\begin{equation}
P_j^{\mathrm{Deco}}
:=
\frac{\frac{1}{N}\sum_i \big[\beta\,(\bm{\mathcal V}_\infty)_{ij} - \chi_{ij}\big]}
     {\frac{1}{N}\sum_i \chi_{ij}}
=
\frac{\sum_i \big[\beta\,(\bm{\mathcal V}_\infty)_{ij} - \chi_{ij}\big]}
     {\sum_i \chi_{ij}}.
\label{SI-eq:SM_Pj_Deco_def}
\end{equation}
Both $D_{ij}^{\mathrm{Deco}}$ and $P_j^{\mathrm{Deco}}$ were computed in \cite{Deco2023_PRE_FDT} by explicitly perturbing the linearised Hopf model and measuring the induced change in $\langle x_i\rangle$.

\paragraph{Reconstructing $D_{ij}$ and $P_j$ from $\bm{\Gamma}$, $\bm{\mathcal V}_\infty$ and $\mathbf{Q}$.}
Within our formalism, the same quantities are obtained without explicit perturbation experiments.
The static susceptibility is \emph{exactly} $\bm{\chi}_\infty = \bm{\Gamma}^{-1}$ (main text), so $\chi_{ij} = (\bm{\Gamma}^{-1})_{ij}$, and the asymptotic integral violation of FDT is $\mathbf{I}_\infty = \bm{\mathcal V}_\infty - \tfrac12\,\bm{\Gamma}^{-1}\mathbf{Q}$ (main text).
For the isotropic noise $\mathbf{Q} = \sigma^2\mathbb{I}$ considered in \cite{Deco2023_PRE_FDT}, this becomes $\mathbf{I}_\infty = \bm{\mathcal V}_\infty - \tfrac12\sigma^2\bm{\Gamma}^{-1}$, so that with $\beta := 2/\sigma^2$,
\begin{equation}
\beta\,\mathbf{I}_\infty
=
\frac{2}{\sigma^2}\bm{\mathcal V}_\infty - \bm{\Gamma}^{-1}.
\end{equation}
Component-wise, this reads
\begin{equation}
\beta\,I_{\infty,ij}
=
\beta\,(\bm{\mathcal V}_\infty)_{ij} - (\bm{\Gamma}^{-1})_{ij}
=
\beta\,(\bm{\mathcal V}_\infty)_{ij} - \chi_{ij}.
\label{SI-eq:SM_betaI_equals_numerator}
\end{equation}
Comparing Eq.~\eqref{SI-eq:SM_betaI_equals_numerator} with the numerator in Eq.~\eqref{SI-eq:SM_Dij_Deco_def}, we see that
\begin{equation}
D_{ij}^{\mathrm{Deco}}
=
\frac{\beta\,(\bm{\mathcal V}_\infty)_{ij} - \chi_{ij}}{\chi_{ij}}
=
\frac{\beta\,I_{\infty,ij}}{\chi_{ij}}.
\label{SI-eq:SM_Dij_from_I_inf}
\end{equation}
Similarly, substituting Eq.~\eqref{SI-eq:SM_betaI_equals_numerator} into Eq.~\eqref{SI-eq:SM_Pj_Deco_def} yields
\begin{equation}
P_j^{\mathrm{Deco}}
=
\frac{\sum_i \beta\,I_{\infty,ij}}{\sum_i \chi_{ij}}
=
\frac{\sum_i \beta\,I_{\infty,ij}}{\sum_i (\bm{\Gamma}^{-1})_{ij}}.
\label{SI-eq:SM_Pj_from_I_inf}
\end{equation}
Equations~\eqref{SI-eq:SM_Dij_from_I_inf}--\eqref{SI-eq:SM_Pj_from_I_inf} show that $D_{ij}^{\mathrm{Deco}}$ and $P_j^{\mathrm{Deco}}$ can be computed \emph{entirely} from the fitted drift matrix $\bm{\Gamma}$ (via $\bm{\chi}_\infty=\bm{\Gamma}^{-1}$), the stationary covariance $\bm{\mathcal V}_\infty$, and the noise covariance $\mathbf{Q}$ (to fix $\beta$ in the isotropic case), through the analytically available integral FDT violation $\mathbf{I}_\infty$.
No explicit perturbation simulations are required: the effect of a small, constant perturbation is fully encoded in the linear response operator $\bm{\Gamma}^{-1}$, and the deviation from equilibrium FDT is encoded in $\mathbf{I}_\infty$.

\paragraph{Comments and generalisations.}
\begin{itemize}
\item The derivation above assumes isotropic noise $\mathbf{Q}=\sigma^2\mathbb{I}$, as in the Hopf model of \cite{Deco2023_PRE_FDT}.
In this case, $\beta=2/\sigma^2$ has the standard Langevin interpretation of an inverse temperature, and Eqs.~\eqref{SI-eq:SM_Dij_from_I_inf}--\eqref{SI-eq:SM_Pj_from_I_inf} reproduce exactly the $D_{ij}$ and $P_j$ used in that work.
The unscaled quantities used in the main text satisfy $D^{(\mathrm{gen})}_{ij}=D^{\mathrm{(Deco)}}_{ij}/\beta$ and $P^{(\mathrm{gen})}_j=P^{\mathrm{(Deco)}}_j/\beta$ in the isotropic case.

\item For a general $\mathbf{Q}$, our matrix $\mathbf{I}_\infty$ is the natural generalisation of the ``FDT-deviation numerator'', without introducing a single scalar $\beta$.
One can still define
\begin{equation}
D_{ij}^{\mathrm{(gen)}} := \frac{I_{\infty,ij}}{\chi_{ij}},
\qquad
P_j^{\mathrm{(gen)}} := \frac{\sum_i I_{\infty,ij}}{\sum_i \chi_{ij}},
\end{equation}
which reduce to Eqs.~\eqref{SI-eq:SM_Dij_from_I_inf}--\eqref{SI-eq:SM_Pj_from_I_inf} up to an overall scaling by $\beta$ in the isotropic case.

\item In our framework, $\bm{\Gamma}$ and $\mathbf{Q}$ are fitted directly from the empirical two-time covariance structure.
Thus, the perturbative quantities $D_{ij}^{\mathrm{Deco}}$ and $P_j^{\mathrm{Deco}}$ are reconstructed \emph{non-invasively} from spontaneous fluctuations, without the need to explicitly simulate (or experimentally apply) perturbations to individual nodes.
\end{itemize}

\FloatBarrier
\subsection{Complementary nonequilibrium metrics: entropy production and irreversibility}
\label{SI-sec:SM_epr}

For completeness, we record how complementary nonequilibrium metrics can be computed in the same OU framework.
The steady-state probability current of the OU process is \cite{Gilson2016_PLoSCB_MOU,Gilson2023_PRE_OUEPR}
\begin{equation}
\bm{J}_\infty(\bm{x})
=
\left(
- \bm{\Gamma}\,\bm{x}
+
\mathbf{D}\,\bm{\mathcal V}_\infty^{-1}\bm{x}
\right)
p_\infty(\bm{x}),
\end{equation}
where $\mathbf{D} := \mathbf{Q}/2$ is the diffusion matrix and $p_\infty$ is the stationary Gaussian density.
Its directional structure is carried by $\mathbf{J}_{ss}$, the stationary probability-current matrix already defined in Sec.~\ref{SI-sec:SM_equivalence} ($\mathbf{J}_{ss}=\tfrac12(\bm{\Gamma}\bm{\mathcal V}_\infty-\bm{\mathcal V}_\infty\bm{\Gamma}^\top)$, exactly antisymmetric, vanishing iff detailed balance holds) --- not a new object introduced here: $\mathbf{J}_{ss}$ coincides exactly with the antisymmetric part of the Onsager matrix $\mathbf{L}=\bm{\Gamma}\bm{\mathcal V}_\infty$ used by \cite{Gilson2023_PRE_OUEPR} in their independent entropy-production framework.
The associated entropy production rate (EPR) can be written as a quadratic form of $\mathbf{J}_{ss}$ \cite{Cugliandolo1997_PRL_FDT,Gilson2023_PRE_OUEPR}:
\begin{equation}
\Phi
=
\Tr\!\big(
\bm{\Gamma}^\top \mathbf{D}^{-1} \mathbf{J}_{ss}
\big)
\ge 0,
\label{SI-eq:SM_epr_phi}
\end{equation}
verified against \cite{Gilson2023_PRE_OUEPR} eq.~24 (their $B/S/Q$ = our $\bm{\Gamma}/\bm{\mathcal V}_\infty/\mathbf{J}_{ss}$; identical, not a re-derivation).
Other measures of irreversibility, such as time-reversal asymmetry in covariance or higher-order statistics, can also be defined and have recently been applied to brain data \cite{Lynn2021_PNAS_EPR,Deco2023_NetNeuro_ArrowTime,Idesis2024_PCBI_FerretReversibility}.

A comparison of $\rho_{\mathrm{brk}}$ with the model-free INSIDEOUT non-reversibility index~\cite{Deco2022_CommunBiol_InsideOut} on the HCP fits is given in Sec.~\ref{SI-sec:SM_insideout} (Supplementary Fig.~\ref{SI-fig:SM_insideout}).

\subsection{Node-wise, block-wise and global IV--FDT metrics}
\label{SI-sec:SM_metrics}
Given a variance-normalised IV--FDT matrix $\mathbf{I}_\infty^{(\mathrm{var})}\in\R^{N\times N}$ associated with $N$ brain parcels, we define several summary metrics.
By construction, $\mathbf{I}_\infty^{(\mathrm{var})}$ is dimensionless and invariant under parcel-wise rescalings of the signals (i.e.\ it is computed after $z$-scoring), so that all the metrics below quantify \emph{shape} properties of the non-equilibrium structure rather than trivial differences in overall signal variance.
Physically, each entry $\mathbf{I}_\infty^{(\mathrm{var})}(i,j)$ measures the variance-normalised, time-integrated difference between the spontaneous correlations of parcel $i$ and $j$ and the linear response of $i$ to perturbations in $j$, i.e.\ how far this pair of variables lies from a detailed-balance-consistent fluctuation--response relation.
Large values indicate pairs of regions whose ongoing activity is not compatible with a reversible, equilibrium-like interaction; they do not by themselves establish directed dissipation or a specific mechanism.

\subsubsection{Node-wise metrics}

For each node $i$ we consider:
\begin{itemize}
\item \textbf{Self-IV--FDT}
\begin{equation}
I_{\mathrm{self}}(i)
:=
\mathbf{I}_\infty^{(\mathrm{var})}(i,i),
\end{equation}
which provides a local diagonal summary of the violation for parcel $i$.
\\
$I_{\mathrm{self}}(i)$ is the variance-normalised diagonal violation involving $(\bm{\Gamma}^{-1}\mathbf{Q})_{ii}$ and the corresponding stationary covariance term.
Both terms are determined by the full fitted system, so this summary includes network coupling through $\bm{\Gamma}^{-1}$ and $\bm{\mathcal V}_\infty$; it is not an effective one-dimensional or local-stability/noise interpretation.
It does not by itself identify external drive, dissipative loops, or a local mechanism.

\item \textbf{Cross-IV--FDT (incoming)} as the root-mean-square (RMS) of off-diagonal entries in row $i$:
\begin{equation}
I_{\mathrm{cross}}(i)
:=
\left[
\frac{1}{N-1}
\sum_{\substack{j=1\\ j\neq i}}^N
\big(
\mathbf{I}_\infty^{(\mathrm{var})}(i,j)
\big)^2
\right]^{1/2},
\end{equation}
which aggregates the magnitude of FDT violations involving node $i$ and all other nodes.
\\
$I_{\mathrm{cross}}(i)$ measures how far the \emph{network-mediated} fluctuations of node $i$ depart from the equilibrium fluctuation--response relation when all its couplings to other parcels are taken into account.
It can be interpreted as a variance-normalised measure of how much non-equilibrium structure involving node $i$ departs from reciprocal coupling.
It does not by itself identify whether node $i$ receives from or exports to the rest of the system, nor does it establish a hub or network mechanism.

\item \textbf{Node-wise total IV--FDT metric}:
\begin{equation}
I_{\mathrm{tot}}(i)
:=
\left[
\frac{1}{N}
\sum_{j=1}^N
\big(
\mathbf{I}_\infty^{(\mathrm{var})}(i,j)
\big)^2
\right]^{1/2}.
\end{equation}
Using the definitions of $I_{\mathrm{self}}(i)$ and $I_{\mathrm{cross}}(i)$, this can be rewritten as
\begin{equation}
I_{\mathrm{tot}}(i)
=
\left[
\frac{1}{N}
\Big(
I_{\mathrm{self}}(i)^2
+
(N-1)\,I_{\mathrm{cross}}(i)^2
\Big)
\right]^{1/2},
\end{equation}
showing that $I_{\mathrm{tot}}(i)$ combines in a single scalar both the local and interaction-driven non-equilibrium contributions associated with node $i$.

\item \textbf{Skew-IV--FDT} as the RMS of antisymmetric contributions involving node $i$ (see \eqref{eq:Iskew_sym}):
\begin{equation}
I_{\mathrm{skew}}(i)
:=
\left[
\frac{1}{N-1}
\sum_{\substack{j=1\\ j\neq i}}^N
\left(
\frac{
\mathbf{I}_\infty^{(\mathrm{var})}(i,j)
-
\mathbf{I}_\infty^{(\mathrm{var})}(j,i)
}{2}
\right)^2
\right]^{1/2},
\end{equation}
which captures the local contribution of node $i$ to time-asymmetric couplings.
\\
Here $I_{\mathrm{skew}}(i)$ isolates the \emph{antisymmetric} component of the variance-normalised IV--FDT involving node $i$, i.e.\ the imbalance between the IV--FDT from $i$ to $j$ and from $j$ to $i$.
This antisymmetry is current-related through the transformed observable $\mathbf{I}_\infty=\bm{\Gamma}^{-1}\mathbf{J}_{ss}$; a non-zero $I_{\mathrm{skew}}(i)$ indicates coordinate-level time asymmetry, not direct participation in a probability-current cycle.
Left multiplication can alter coordinate-level signs and directions, so the metric does not identify sources, sinks, or node-to-node drives.
\end{itemize}

\subsubsection{Block-wise (RSN) metrics}

Let $\{B_1,\dots,B_K\}$ be a partition of the $N$ parcels into $K$ blocks (e.g.~resting-state networks defined from an atlas such as AAL or Schaefer \cite{TzourioMazoyer2002_AAL}).
For a block $B\subset\{1,\dots,N\}$ we define:
\begin{itemize}
\item \textbf{Within-block IV--FDT}:
\begin{equation}
I_{\mathrm{within}}(B)
:=
\left[
\frac{1}{|B|(|B|-1)}
\sum_{\substack{i,j\in B\\ i\neq j}}
\big(
\mathbf{I}_\infty^{(\mathrm{var})}(i,j)
\big)^2
\right]^{1/2}.
\end{equation}

This metric summarises within-block projected IV--FDT entries of the transformed full-system matrix.
A large $I_{\mathrm{within}}(B)$ indicates a large within-block projected violation summary, not internal network dynamics or non-reversible engagement among the parcels.
When blocks correspond to resting-state networks (RSNs), $I_{\mathrm{within}}(B)$ remains a summary of transformed full-system entries; it does not establish that the block is dynamically self-contained or that it contains driven dissipative loops.

\item \textbf{Between-block IV--FDT magnitude} over the row-block $A$, column-block $B$:
\begin{equation}
I^{\mathrm{mag}}_{A,B}
:=
\left[
\frac{1}{|A||B|}
\sum_{i\in A}
\sum_{j\in B}
\big(
\mathbf{I}_\infty^{(\mathrm{var})}(i,j)
\big)^2
\right]^{1/2}.
\end{equation}

This quantity is \emph{unsigned but ordered}: it is non-negative by construction, yet it retains the distinction between the row-block and the column-block, so that $I^{\mathrm{mag}}_{A,B}\neq I^{\mathrm{mag}}_{B,A}$ in general, since $\mathbf{I}_\infty^{(\mathrm{var})}$ is not symmetric.
For $K$ blocks there are therefore $K(K-1)$ distinct off-diagonal entries, not $K(K-1)/2$.
We write it with a comma rather than an arrow because it carries no sign and hence no direction of flow.
It is only a transformed full-system violation summary between the block projections associated with $A$ and $B$.
It does not establish tightly coupled modules, irreversible population dynamics, or a symmetric-versus-equilibrium interaction mechanism.

\item \textbf{Skew between blocks}:
\begin{equation}
I_{A,B}^{\mathrm{skew}}
:=
\frac{1}{|A||B|}
\sum_{i\in A}
\sum_{j\in B}
\left[\frac{
\mathbf{I}_\infty^{(\mathrm{var})}(i,j)
-
\mathbf{I}_\infty^{(\mathrm{var})}(j,i)}
{2}
\right],
\end{equation}
which measures the net directional asymmetry in the transformed IV--FDT observable between blocks $A$ and $B$.
While $I^{\mathrm{mag}}_{A,B}$ carries no sign, $I_{A,B}^{\mathrm{skew}}$ probes the \emph{net} directional asymmetry between blocks.
By construction, $I_{A,B}^{\mathrm{skew}}$ is antisymmetric under exchanging the two blocks, so that $I_{B,A}^{\mathrm{skew}} = -\,I_{A,B}^{\mathrm{skew}}$ and only $K(K-1)/2$ of its off-diagonal entries are independent.
In our convention, $\mathbf{I}_\infty^{(\mathrm{var})}(i,j)$ quantifies a variance-normalized fluctuation--response violation.
A positive or negative $I_{A,B}^{\mathrm{skew}}$ records coordinate-level asymmetry in the transformed observable; it does not identify a net driver, receiver, current, or causal direction.
For this reason we write it with a comma rather than a double arrow: the sign orders the pair, but that ordering is not a statement about flow.
Values close to zero correspond either to nearly reciprocal interactions or to a balance of opposing directional biases at the pairwise level.

A non-zero $I_{A,B}^{\mathrm{skew}}$ indicates a non-reciprocal fluctuation--response difference between blocks.
It is a coarse-grained directional observable, not evidence of information or energy flow, a driver--receiver relationship, hierarchical control, or causal gating.

\item \textbf{Directed block flux} (main-text directional statistic, Fig.~3):
\begin{equation}
\label{SI-eq:Jtilde_block}
\tilde J_{A\to B}
:=
\frac{1}{|A||B|}
\sum_{i\in A}
\sum_{j\in B}
\tilde J_{ss,ij},
\end{equation}
the block-averaged entry of $\tilde{\mathbf{J}}_{ss}=\mathbf{S}^{-1}\mathbf{J}_{ss}\mathbf{S}^{-1}$ (Eq.~\eqref{eq:res_Jtilde}), evaluated on the same full $2N\times2N$ system, restricted to the observable $x$-block, then normalised, as $\mathbf{I}_\infty^{(\mathrm{var})}$ above.
Unlike $I_{A,B}^{\mathrm{skew}}$, $\tilde{\mathbf{J}}_{ss}$ is exactly antisymmetric \emph{before} block-averaging, so $\tilde J_{A\to B}$ is the mean probability current per region pair from network $A$ into network $B$ in the $z$-scored system --- equivalently, the steady-state current between the network-averaged $z$-scored signals $X_A=|A|^{-1}\sum_{i\in A}z_i$, since block-averaging is the linear projection $\mathbf{P}\tilde{\mathbf{J}}_{ss}\mathbf{P}^\top$ with $P_{Ai}=1/|A|$ for $i\in A$ (and $0$ otherwise).
The $1/(|A||B|)$ normalisation keeps $\tilde J_{A\to B}$ intensive, so that edges between large networks are not favoured merely by their number of region pairs.
It remains exactly antisymmetric, $\tilde J_{B\to A}=-\tilde J_{A\to B}$, and a positive value is an unambiguous driver/receiver statement, not merely a coordinate convention.
The row index is the source and the column index is the target: $\tilde J_{ss,ij}>0$ means $i$ drives $j$.
This is the only quantity in this work written with a directional arrow, and it is the only one for which the arrow is a physical statement.
\end{itemize}

\paragraph{Notation for block quantities.}
Three block-reduced quantities appear above and must not be conflated.
$I^{\mathrm{mag}}_{A,B}$ is unsigned but ordered ($K(K-1)$ independent off-diagonal entries); $I^{\mathrm{skew}}_{A,B}$ is signed and exactly antisymmetric under block exchange ($K(K-1)/2$ independent entries), but is a transformed observable whose sign is not a flux; and $\tilde J_{A\to B}$ is signed, exactly antisymmetric, and is a genuine probability flux.
Only the last carries an arrow.

\subsubsection{Global metrics}

We also consider global RMS metrics:
\begin{align}
I_{\mathrm{self}}^{\mathrm{RMS}}
&:=
\left[
\frac{1}{N}
\sum_{i=1}^N
\big(
\mathbf{I}_\infty^{(\mathrm{var})}(i,i)
\big)^2
\right]^{1/2},
\\[4pt]
I_{\mathrm{cross}}^{\mathrm{RMS}}
&:=
\left[
\frac{1}{N(N-1)}
\sum_{\substack{i,j=1\\ i\neq j}}^N
\big(
\mathbf{I}_\infty^{(\mathrm{var})}(i,j)
\big)^2
\right]^{1/2},
\\[4pt]
I_{\mathrm{tot}}^{\mathrm{RMS}}
&:=
\left[
\frac{1}{N^2}
\sum_{i,j=1}^N
\big(
\mathbf{I}_\infty^{(\mathrm{var})}(i,j)
\big)^2
\right]^{1/2},
\\[4pt]
I_{\mathrm{skew}}^{\mathrm{RMS}}
&:=
\left[
\frac{1}{N(N-1)}
\sum_{\substack{i,j=1\\ i\neq j}}^N
\left(
\frac{
\mathbf{I}_\infty^{(\mathrm{var})}(i,j)
-
\mathbf{I}_\infty^{(\mathrm{var})}(j,i)
}{2}
\right)^2
\right]^{1/2}.
\end{align}

These quantities are, respectively, magnitude summaries of diagonal, off-diagonal and total variance-normalised violation.

From a physical standpoint, $I_{\mathrm{self}}^{\mathrm{RMS}}$ captures the average strength of \emph{local} violation across the whole system, whereas $I_{\mathrm{cross}}^{\mathrm{RMS}}$ reflects the average strength of \emph{interaction-driven} difference between distinct nodes.
The total metric $I_{\mathrm{tot}}^{\mathrm{RMS}}$ is a compact, system-level magnitude summary of variance-normalised violation under the OU/Hopf approximation; it is not a normalized distance or directional index.
Complementarily, the skew metric $I_{\mathrm{skew}}^{\mathrm{RMS}}$ isolates the antisymmetric, non-reciprocal component of the variance-normalized IV--FDT matrix.
While $I_{\mathrm{cross}}^{\mathrm{RMS}}$ mixes symmetric and antisymmetric contributions, $I_{\mathrm{skew}}^{\mathrm{RMS}}$ quantifies the average magnitude of pairwise asymmetry.
It measures time-reversal and detailed-balance breaking in a transformed directional observable, not direct probability-current, heat-flow, feedforward, or feedback magnitudes.

These global metrics provide summaries of non-equilibrium character under the OU/Hopf approximation.
$I_{\mathrm{skew}}^{\mathrm{RMS}}$ adds a complementary dimension by reporting variance-normalized deviation from reciprocal, equilibrium-like interactions in the transformed directional observable; it is not a direct map of influence or an ``arrow of time'' mechanism.

\subsection{What \texorpdfstring{$\rho_{\mathrm{brk}}$}{rho\_brk} measures, and detailed balance in the linearised Hopf model}
\label{SI-sec:SM_rho_db}

\paragraph{$\rho_{\mathrm{brk}}>0$ if and only if detailed balance is broken.}
If $\mathbf{I}_\infty=\bm{\Gamma}^{-1}\mathbf{J}_{ss}$ is symmetric, then $\bm{\Gamma}^{-1}\mathbf{J}_{ss}=-\mathbf{J}_{ss}\bm{\Gamma}^{-\top}$, since $\mathbf{J}_{ss}$ is antisymmetric; multiplying by $\bm{\Gamma}$ on the left and by $\bm{\Gamma}^{\top}$ on the right gives $\bm{\Gamma}\mathbf{J}_{ss}+\mathbf{J}_{ss}\bm{\Gamma}^{\top}=\mathbf{0}$, a Lyapunov equation whose only solution for $-\bm{\Gamma}$ Hurwitz is $\mathbf{J}_{ss}=\mathbf{0}$.
A non-zero $\mathbf{I}_\infty$ therefore always has a non-zero antisymmetric part, and the same holds for $\mathbf{I}^{(\mathrm{var})}_\infty$, because the congruence with the diagonal matrix $\mathbf{S}^{-1}$ preserves symmetry.
Hence $\rho_{\mathrm{brk}}>0$ exactly when detailed balance is broken, and $\rho_{\mathrm{brk}}=0$ (by convention) at equilibrium.

\paragraph{$\rho_{\mathrm{brk}}$ is a share, not an amount.}
$\rho_{\mathrm{brk}}$ is not a monotonic function of the degree to which detailed balance is broken.
For a two-dimensional damped rotation, $\bm{\Gamma}=\gamma\mathbb{I}+\omega\mathbf{A}$ with $\mathbf{A}=\bigl(\begin{smallmatrix}0&-1\\1&0\end{smallmatrix}\bigr)$ and $\mathbf{Q}=\sigma^2\mathbb{I}$, one has $\bm{\mathcal V}_\infty=\sigma^2/(2\gamma)\,\mathbb{I}$, $\mathbf{J}_{ss}=\sigma^2\omega/(2\gamma)\,\mathbf{A}$ and, using $\mathbf{A}^2=-\mathbb{I}$,
\begin{equation}
\label{SI-eq:SM_rho_rotation}
\mathbf{I}^{(\mathrm{var})}_\infty=\frac{\omega}{\gamma^2+\omega^2}
\left(\omega\,\mathbb{I}+\gamma\,\mathbf{A}\right),
\qquad
\rho_{\mathrm{brk}}=\frac{\gamma}{\gamma+\omega}.
\end{equation}
The current, the entropy production and the total violation all grow with $\omega$, whereas $\rho_{\mathrm{brk}}$ falls from $1$ (for $\omega\to0^+$) towards $0$: a fast rotation produces a violation that is mostly symmetric, because $\bm{\Gamma}^{-1}$ turns the antisymmetric current into a symmetric contribution.
More generally, for $\bm{\Gamma}=\bm{\Gamma}_s+\varepsilon\bm{\Gamma}_a$ with $\bm{\Gamma}_s$ symmetric and $\bm{\Gamma}_a$ antisymmetric, both parts of $\mathbf{I}_\infty$ are of order $\varepsilon$, so $\rho_{\mathrm{brk}}$ tends, as $\varepsilon\to0^+$, to a non-zero value set by the structure of $\bm{\Gamma}$ (for example $0.81$ for a random $\bm{\Gamma}_s$ with $d=6$ that we checked numerically), not to zero.
$\rho_{\mathrm{brk}}$ thus measures how the violation is distributed between its antisymmetric and symmetric parts, not how far the system is from equilibrium; that is the role of $I^{\mathrm{RMS}}_{\mathrm{tot}}$, which is why the two are always reported together.
For the same reason $\rho_{\mathrm{brk}}$ is not an order parameter in the thermodynamic sense, and we refer to it as a directional index.

\paragraph{Detailed balance and intrinsic rotation in the linearised Hopf model.}
Each linearised Stuart--Landau node with $\omega_j\neq0$ is a damped rotation in its (real, imaginary) plane, Eq.~\eqref{SI-eq:SM_rho_rotation} with $\gamma=-a$, so it carries a steady-state probability current even without coupling: the full $2N$-dimensional process breaks detailed balance whenever the intrinsic frequencies are non-zero.
For an isolated node, the variance-normalised self term of the observed (real) variable is $\omega^2/(\gamma^2+\omega^2)$.
In the coupled model the effective damping of node $i$ also contains the coupling term $g s_i$ of the drift (Section~\ref{SI-sec:SM_lin_hopf}), and the fitted self terms are well below this isolated-node value.
Currents \emph{between} regions in the observed block are a different matter: with uniform bifurcation parameter and noise they vanish when the effective connectivity is symmetric and the intrinsic frequencies are equal, and they are produced by connectivity asymmetry, by frequency differences, or by both (Section~\ref{SI-sec:SM_flux_sources}).
The directional quantities reported in the main text, $\tilde{\mathbf{J}}_{ss}$ and its block and node summaries, refer to these between-region currents.

\subsection{Linearised Hopf whole-brain model and its OU representation}
\label{SI-sec:SM_lin_hopf}
\subsubsection{Hopf whole-brain dynamics}

We consider a whole-brain model in which each region $j=1,\dots,N$ is described by a noisy Stuart--Landau (Hopf) oscillator coupled through a generative effective connectivity matrix $\mathbf{C}$ \cite{Deco2017_SciRep_Hopf,SanzPerl2022_PCBI_PerturbHopf,Patow2024_WholeBrainNRMP}.
In complex notation, the local dynamics reads
\begin{equation}
\dot{z}_j
=
\left(a_j + i \omega_j - |z_j|^2\right) z_j
+
g\sum_{k=1}^N C_{jk}\,(z_k - z_j)
+
\sigma_j\,\xi_j(t),
\qquad
z_j = x_j + i y_j,
\end{equation}
where $a_j$ is a bifurcation parameter, $\omega_j$ is the intrinsic frequency, $g$ is a global coupling-factor, $\sigma_j$ is the noise amplitude and $\xi_j(t)$ are independent complex zero-mean Gaussian white noises with unit variance.
We focus on the noise-driven regime $a_j<0$, in which the fixed point $z_j=0$ is linearly stable and oscillations are sustained by noise and coupling.

Writing $z_j=x_j+i y_j$ and separating real and imaginary parts yields coupled stochastic differential equations for $\bm{x}=(x_1,\dots,x_N)^\top$ and $\bm{y}=(y_1,\dots,y_N)^\top$,
\begin{align}
\dot{x}_j
&=
(a_j - x_j^2 - y_j^2)x_j
-
\omega_j y_j
+
g \sum_{k=1}^N C_{jk}(x_k - x_j)
+
\sigma_j \xi_j^{(x)}(t), \\
\dot{y}_j
&=
(a_j - x_j^2 - y_j^2)y_j
+
\omega_j x_j
+
g \sum_{k=1}^N C_{jk}(y_k - y_j)
+
\sigma_j \xi_j^{(y)}(t).
\end{align}
with independent real zero-mean Gaussian noises $\xi_j^{(x)}$, $\xi_j^{(y)}$.

\subsubsection{Linear approximation and OU representation}

Following \cite{PonceAlvarez2024_SciRep_LinearHopf}, we linearise the Hopf dynamics around the fixed point $z_j=0$, neglecting the cubic term $-|z_j|^2 z_j$.
Introducing the $2N$-dimensional state vector
\begin{equation}
\bm{u}
:=
\begin{pmatrix}
\bm{x}\\[2pt]
\bm{y}
\end{pmatrix}
\in \R^{2N},
\end{equation}
so the linearised Langevin equation is
\begin{equation}
\frac{d}{dt}\delta {\bm{u}}=\bm{A}\,\delta {\bm{u}}+{\bm{\eta}},
\end{equation}
where $\delta \bm{u}$ denotes the linear fluctuations,
\begin{equation}
\delta \bm{u} = (\delta \bm{x},\delta \bm{y})={\left[{\delta x}_1,\dots,{\delta x}_N,{\delta y}_1,\dots,{\delta y}_N\right]}^\top
\end{equation}
with
\begin{equation}
\langle \bm{\eta}(t)\,\bm{\eta}(s)^\top\rangle = \mathbf{Q}\,\delta(t-s)
\end{equation}
where $\mathbf{Q}$ is the application-specific diagonal noise covariance used for this Hopf configuration:
\begin{equation}
\mathbf{Q} = \textrm{Diag}\left[\sigma_1^2,\dots,\sigma_N^2,\sigma_1^2,\dots,\sigma_N^2\right]
\end{equation}
Also,
\begin{align}
\bm{a} &= \left[a_1,\dots,a_N\right]^\top
\\[6pt]
\bm{\omega} &= \left[\omega_1,\dots,\omega_N\right]^\top
\\[6pt]
\bm{s} &= \left[s_1,\dots,s_N\right]^\top
\\[6pt]
s_i &= \sum_{j=1}^N\,C_{ij}
\end{align}

\begin{equation}
\bm{A}=
\left[
\begin{array}{cc}
\bm{A}_{\mathbf{x}\mathbf{x}}& \bm{A}_{\mathbf{x}\mathbf{y}}
\\[6pt]
\bm{A}_{\mathbf{y}\mathbf{x}}& \bm{A}_{\mathbf{y}\mathbf{y}}
\end{array}
\right]
\end{equation}
where $\bm{A}_{\mathbf{x}\mathbf{x}}$, $\bm{A}_{\mathbf{x}\mathbf{y}}$, $\bm{A}_{\mathbf{y}\mathbf{x}}$, $\bm{A}_{\mathbf{y}\mathbf{y}}$ are matrices given by:
\begin{align}
 \bm{A}_{\mathbf{x}\mathbf{x}} &= \bm{A}_{\mathbf{y}\mathbf{y}} =  \mathrm{Diag}\left(\bm{a} - g\bm{s}\right)+g\mathbf{C}
 \\[6pt]
 \bm{A}_{\mathbf{x}\mathbf{y}} &= -\bm{A}_{\mathbf{y}\mathbf{x}}= - \mathrm{Diag}\left(\bm{\omega}\right)
\end{align}
Here each component $\delta u_i$ is described as a linearized Hopf bifurcation where $\delta x_i$ and $\delta y_i$ are its real and imaginary parts.
Also, $g$ is a constant (global coupling), $(\mathbf{C})_{ij}=C_{ij}$ is the connectivity of the system, $\bm{\omega}$ contains the frequencies of each node, and $\bm{a}$ the bifurcation parameters of each node.
We will denote $\bm{\Gamma}_H = -\bm{A}$.
The stationary covariance $\bm{\mathcal{V}}_\infty^{(H)}$ for $(\bm{x},\bm{y})$ solves
\begin{equation}
 \bm{\Gamma}_H \bm{\mathcal{V}}_\infty^{(H)} + \bm{\mathcal{V}}_\infty^{(H)} \bm{\Gamma}_H^\top = \mathbf{Q}
\end{equation}

In fMRI applications, we identify the observable variables with the real parts $\bm{x}$ of the full linearised Hopf state $\bm{u} = (\bm{x},\bm{y})^\top \in \R^{2N}$.
Let $\mathbf{P}\in\R^{N\times 2N}$ be the projection matrix that extracts the $\bm{x}$ components from $\bm{u}$, i.e.
\begin{equation}
\bm{x}(t) = \mathbf{P}\,\bm{u}(t),
\qquad
\mathbf{P} = \bigl[\;\mathbb{I}_N \;\; \mathbf{0}_{N\times N}\bigr].
\end{equation}
The stationary covariance of the observable is
\begin{equation}
\bm{\mathcal V}_\infty^{(x)}
:=
\langle \bm{x}(t)\bm{x}(t)^\top \rangle
=
\mathbf{P}\,\bm{\mathcal V}_\infty^{(H)}\,\mathbf{P}^\top,
\end{equation}
where $\bm{\mathcal V}_\infty^{(H)}$ is the $2N\times 2N$ stationary covariance of the full Hopf state $\bm{u}$.

If a small perturbation $\bm{h}_x(t)$ is applied to the observable components (and zero to the hidden components), the corresponding full perturbation is $\bm{h}_u(t)=(\bm{h}_x(t),\bm{0})^\top = \mathbf{P}^\top \bm{h}_x(t)$, and the linear response of $\bm{x}$ to $\bm{h}_x$ is
\begin{equation}
\mathbf{R}^{(x)}(\tau)
=
\mathbf{P}\,e^{-\bm{\Gamma}_H \tau}\,\mathbf{P}^\top,
\qquad \tau>0,
\end{equation}
so that the observable static susceptibility is
\begin{equation}
\bm{\chi}_\infty^{(x)}
:=
\int_0^\infty \mathbf{R}^{(x)}(\tau)\,\dd\tau
=
\mathbf{P}\,\bm{\Gamma}_H^{-1}\,\mathbf{P}^\top,
\end{equation}
assuming $\mathbf{A}=-\bm{\Gamma}_H$ is Hurwitz, so that $\bm{\Gamma}_H$ is invertible.

The asymptotic IV--FDT matrix for the full state $\bm{u}$ is, from \eqref{eq:I_infty},
\begin{equation}
\mathbf{I}_\infty^{(H)}
=
\bm{\mathcal V}_\infty^{(H)}
-
\frac{1}{2}\,\bm{\Gamma}_H^{-1}\,\mathbf{Q},
\end{equation}
where $\mathbf{Q}$ is the $2N\times 2N$ noise covariance.
Projecting this full-state IV--FDT-derived matrix onto the observable variables $\bm{x}$ via $\mathbf{P}$ gives
\begin{equation}
\label{SI-eq:Iinf_x_projected}
\mathbf{I}_{\infty,\mathrm{projected}}^{(x)}
:=
\mathbf{P}\,\mathbf{I}_\infty^{(H)}\,\mathbf{P}^\top.
\end{equation}
This is a projected full-state IV--FDT-derived metric, not generally the IV--FDT matrix of an autonomous reduced observable process: eliminating hidden variables can induce memory.
Its variance-normalised version is obtained by applying Eq.~\eqref{eq:res_Ivar} to this projected quantity and $\bm{\mathcal V}_\infty^{(x)}$.
A true reduced observable IV--FDT response would require treating hidden-state effects explicitly; that reduction is not derived here.
Node-wise, block-wise and global metrics are then defined as in the previous subsection, now applied to $\mathbf{I}_\infty^{(\mathrm{var},x)}$.

This provides a principled full-state-derived summary and perturbability maps from spontaneous activity in the Hopf whole-brain model, consistent with recent perturbative studies \cite{SanzPerl2022_PCBI_PerturbHopf,Stikvoort2025_PCBI_PCI}.

\subsection{Effective temperature}
\label{SI-sec:SM_teff}

The diagonal of Eq.~\eqref{eq:res_Iinf} admits a complementary reading in the language of glassy and other slowly-relaxing systems, where an effective temperature is defined node-by-node as the ratio of a fluctuation to a response, evaluated where the equilibrium FDT would otherwise fix that ratio to the bath temperature.
Writing $\bm{\Gamma}^{-1}\mathbf{Q}$ for the equilibrium covariance the drift alone would imply, the difference between it and the observed $\bm{\mathcal V}_\infty$ defines, per node, $T_{\mathrm{eff},i}=(\bm{\Gamma}^{-1}\mathbf{Q})_{ii}/(2\mathcal V_{\infty,ii})$; by construction $T_{\mathrm{eff},i}=1$ at equilibrium and departs from unity by exactly the diagonal of $\mathbf{I}_\infty$ relative to $\mathcal V_{\infty,ii}$.

A single, node-independent effective temperature is meaningful only when $T_{\mathrm{eff},i}$ is approximately constant across $i$, which is not guaranteed by the construction itself: it requires the FDT violation to be distributed proportionally to the local variance rather than concentrated in a subset of nodes.
Where that approximate constancy holds, $T_{\mathrm{eff}}$ offers a single-number, thermodynamically flavoured summary alongside $\rho_{\mathrm{brk}}$; where it fails, the node-to-node spread of $T_{\mathrm{eff},i}$ is itself informative, and is more directly read off the full diagonal of $\mathbf{I}_\infty$ than collapsed into one scalar.

\FloatBarrier
\section{OU parameter estimation methods}
\label{SI-sec:SM_ou_estimators}

The market application requires fitting the multivariate Ornstein--Uhlenbeck (OU) model
\begin{equation}
\mathrm{d}\mathbf{x} = -\bm{\Gamma}\mathbf{x}\,\mathrm{d}t + \mathrm{d}\bm{\xi}(t),
\qquad
\langle \mathrm{d}\bm{\xi}(t)\,\mathrm{d}\bm{\xi}(t)^\top\rangle = \mathbf{Q}\,\mathrm{d}t,
\end{equation}
to discretely sampled data.
This section documents, in one place, the five estimators available and the gradient-descent refinement step.

\subsection{Shared moment-based recovery of \texorpdfstring{$\bm\Phi$}{Phi} and \texorpdfstring{$\bm\Gamma$}{Gamma}}

All five estimators share the same first step.
From the demeaned observations $\mathbf{x}_1,\dots,\mathbf{x}_T$ ($T$ samples, $d$ dimensions, sampling interval $\Delta t$), form the empirical lag-0 and lag-1 covariances
\begin{equation}
\mathbf{C}_0 = \frac{1}{T-1}\sum_{t=1}^{T-1}\mathbf{x}_t\mathbf{x}_t^\top,
\qquad
\mathbf{C}_1 = \frac{1}{T-1}\sum_{t=1}^{T-1}\mathbf{x}_{t+1}\mathbf{x}_t^\top,
\end{equation}
and recover the discrete transition matrix $\bm{\Phi}=\mathbf{C}_1\mathbf{C}_0^{-1}$, which satisfies $\bm{\Phi}=e^{-\bm{\Gamma}\Delta t}$ for the underlying continuous-time process.
The continuous drift is then obtained by the matrix logarithm, $\bm{\Gamma}=-\log(\bm{\Phi})/\Delta t$ (falling back to the first-order approximation $(\mathbb{I}-\bm{\Phi})/\Delta t$ if $\log(\bm{\Phi})$ is numerically ill-conditioned).
The five estimators below differ only in how the stationary covariance $\bm{\mathcal V}_\infty$ and the noise covariance $\mathbf{Q}$ are subsequently recovered from $\bm{\Phi}$.

\subsection{The five estimators}

\begin{itemize}
\item \textbf{Yule--Walker (method of moments).}
Sets $\bm{\mathcal V}_\infty=\mathbf{C}_0$ directly (the empirical zero-lag covariance), with $\mathbf{Q}$ recovered from the continuous Lyapunov equation $\mathbf{Q}=\bm{\Gamma}\bm{\mathcal V}_\infty+\bm{\mathcal V}_\infty\bm{\Gamma}^\top$.
This is the fastest estimator and is unbiased for long, well-mixed series, but $\mathbf{C}_0$ can drift from the true stationary covariance in short windows.

\item \textbf{Conditional MLE.}
Uses the same $\bm{\Phi}$ as Yule--Walker, but instead of taking $\bm{\mathcal V}_\infty=\mathbf{C}_0$ on faith, it estimates the one-step innovation covariance from the residuals $\mathbf{r}_t=\mathbf{x}_{t+1}-\bm{\Phi}\mathbf{x}_t$,
\begin{equation}
\hat{\bm{\Sigma}}_\epsilon = \frac{1}{T-1}\sum_t \mathbf{r}_t\mathbf{r}_t^\top,
\end{equation}
and solves the \emph{discrete} Lyapunov equation $\bm{\mathcal V}_\infty=\bm{\Phi}\bm{\mathcal V}_\infty\bm{\Phi}^\top+\hat{\bm{\Sigma}}_\epsilon$ for $\bm{\mathcal V}_\infty$, which is then converted to the continuous $\mathbf{Q}$ as above.
This is the profile conditional-Gaussian MLE and is more internally consistent than Yule--Walker whenever the finite-sample $\mathbf{C}_0$ departs from the model-implied stationary covariance.

\item \textbf{Least squares (LSE), with degrees-of-freedom correction.}
Identical to the MLE construction above, except the innovation covariance uses the bias-corrected denominator $T-1-d$ rather than $T-1$,
\begin{equation}
\hat{\bm{\Sigma}}_\epsilon = \frac{1}{T-1-d}\sum_t \mathbf{r}_t\mathbf{r}_t^\top .
\end{equation}
The correction matters when the window length $T$ approaches the dimension $d$, where the uncorrected MLE denominator systematically under-estimates the noise level and hence $\mathbf{Q}$.

\item \textbf{EM with Kalman/RTS smoothing.}
Treats $\bm{\Phi}$ and the process noise as latent-state-space parameters and alternates a Kalman forward filter with a Rauch--Tung--Striebel backward smoother (E-step) with closed-form updates of $\bm\Phi$ and the process noise covariance from the smoothed sufficient statistics (M-step), iterating to convergence ($\lVert\bm\Phi^{(k+1)}-\bm\Phi^{(k)}\rVert_F/\lVert\bm\Phi^{(k)}\rVert_F<10^{-6}$).
A small regularising observation-noise term ($10^{-3}\times$ mean marginal variance) is added to keep the filter well-conditioned; as this term $\to 0$ the EM estimate converges to the conditional MLE above.
This is the most flexible but also the slowest of the five estimators.

\item \textbf{Self-weighted robust estimator.}
Down-weights each lag-1 pair by $w_t = 1/(1+\lVert\mathbf{x}_t\rVert^2/h^2)$, with bandwidth $h^2$ set to the median of $\lVert\mathbf{x}_t\rVert^2$ by default (inspired by the self-weighting of Ling~\cite{Ling2005_JRSSB_SelfWeightedLAD}; the weight form is ours, not the LAD estimator of that paper), before forming the weighted moment equations for $\bm\Phi$ and the weighted residual covariance for $\bm{\mathcal V}_\infty$.
This reduces the influence of large-amplitude outliers and heavy-tailed innovations relative to the other four estimators, which are all unweighted least-squares/moment constructions.
\end{itemize}

\subsection{Cross-check: VAR(\texorpdfstring{$p$}{p}) companion embedding}

As an additional robustness check independent of the five estimators above, a VAR($p$) model can be fit by ordinary least squares for $p=1,\dots,p_{\max}$, with the order selected by AIC/BIC subject to a minimum samples-per-parameter ratio; the fitted VAR($p$) is then embedded in a $pd$-dimensional companion OU system, whose implied lag-0/lag-1 blocks give a Yule--Walker-recovered $d$-dimensional $(\bm\Gamma,\mathbf{Q})$ that reflects dynamics beyond a single lag.
This is used to confirm that the reported metrics are not an artefact of assuming a lag-1-sufficient (Markovian) OU structure, not as an alternative production estimator.

\subsection{Gradient-descent refinement of \texorpdfstring{$\bm\Gamma$}{Gamma} (Q fixed)}

Whichever of the five estimators is chosen as a seed, $\bm\Gamma$ may optionally be refined by L-BFGS-B to better match the empirical lag-$\tau_1$ and lag-$\tau_2$ normalised covariances simultaneously (default $\tau_1=1,\tau_2=2$), holding $\mathbf{Q}$ fixed at the seed value throughout.
$\mathbf{Q}$ is deliberately not re-optimised: allowing it to vary can inflate or deflate the stationary covariance $\bm{\mathcal V}_\infty=\mathrm{Lyapunov}(\bm\Gamma,\mathbf{Q})$ away from the empirical zero-lag variance the seed estimator already matched.
Three loss functions are available (plain MSE; MSE normalised by the empirical lag-$\tau$ power, used for the reported results; and $1-$Pearson-$r$ across the upper-triangle entries), each with an exact analytical gradient obtained via the Fr\'echet derivative of the matrix exponential (for the $\bm\Phi_\tau=e^{-\tau\Delta t\,\bm\Gamma}$ dependence) composed with the adjoint continuous Lyapunov equation (for the $\bm{\mathcal V}_\infty(\bm\Gamma)$ dependence).
A multi-start wrapper repeats the optimisation from the unperturbed seed plus $n-1$ randomly perturbed seeds (perturbation applied multiplicatively to both $\bm\Gamma$ and $\mathbf{Q}$ before re-projecting $\mathbf{Q}$ to be positive semi-definite) and keeps the lowest-loss result, guarding against the optimiser settling in a poor local minimum from any single starting point.

\subsection{Estimator and refinement configuration used for the reported results}
\label{SI-sec:SM_ou_config}

The brain data are fitted with the linearised Hopf model of Sec.~\ref{SI-sec:SM_neuro_fitting}, not with the estimators of this section.
The market windows use the conditional MLE as seed, refined by gradient descent with the lag-power-normalised MSE loss at lags $\tau_1=1$ and $\tau_2=2$ trading days, 20 multistart repeats and a 20\% perturbation scale.

\FloatBarrier
\section{Whole-brain fMRI: data and model fitting}
\label{SI-sec:SM_neuro}

\subsection{Human Connectome Project data}
\label{SI-sec:SM_neuro_data}
The parcellated BOLD time series used here are those publicly released at \url{https://zenodo.org/records/14508470}, distributed in the \textbf{DBS80} parcellation (80 regions: 62 cortical parcels of the Desikan--Killiany atlas plus 18 subcortical regions).
Because the linearised Hopf model and the YEO7 \cite{Yeo2011_SevenNetworks} network coarse-graining used in this work are defined on cortex, the subcortical regions were removed, yielding the \textbf{DK62} parcellation (62 cortical parcels) used throughout the main text and this Supplement.

The structural connectivity used to initialise and constrain the model fits (Section~\ref{SI-sec:SM_neuro_fitting}) is the group-average DBS80 matrix released with the same data~\cite{Roffet2025_SciRep_HCPHopfDL}.
It was built from multi-shell diffusion-weighted imaging of 32 healthy HCP participants: tractography by generalised q-sampling imaging in DSI Studio, with $2\times10^5$ streamlines seeded within a white-matter mask per participant, a pipeline chosen to limit false-positive connections, and the fibre density between each pair of DBS80 regions as connection strength, averaged over participants.
We keep its 62 cortical rows and columns, set the diagonal to zero and scale the matrix to a maximum of $0.2$.
The same matrix is used for the HCP and for the sleep data, so differences in effective connectivity between conditions and datasets arise from the fits to the functional data alone.

The dataset comprises $N_{\mathrm{subj}} = 968$ subjects and eight conditions: one resting-state session (\texttt{REST1}, used as the reference/baseline throughout) and seven cognitive tasks (\texttt{EMOTION}, \texttt{GAMBLING}, \texttt{LANGUAGE}, \texttt{MOTOR}, \texttt{RELATIONAL}, \texttt{SOCIAL}, \texttt{WM}).

Acquisition followed the standard WU-Minn HCP protocol.
As described for this release~\cite{Roffet2025_SciRep_HCPHopfDL}, the data were processed with the HCP minimal preprocessing pipeline (head-motion and distortion correction, registration to standard space) \cite{Glasser2013_NeuroImage_HCPMinimalPreprocessing}, with FIX artefact removal for the resting-state runs and regression of head-motion-related noise, before parcellation into the DBS80 series; no global-signal regression was applied, so the common mode (first principal component of the correlations) remains in the fitted series and is analysed in Supplementary Fig.~\ref{SI-fig:SM_null_model}f--h.
All participants gave informed consent under the WU-Minn HCP Consortium's institutional review board approval \cite{Glasser2013_NeuroImage_HCPMinimalPreprocessing}.

Downstream of that release, the parcellated series were further processed per parcel as: linear detrend, demean and $z$-score, then a zero-phase Butterworth bandpass filter (order 2, SOS form, \texttt{scipy.signal.sosfiltfilt}, effective order 4) with passband $0.008$--$0.08$~Hz.
Run length (volumes per condition) is fixed within a condition but differs across the eight conditions, since REST1 is a single long resting-state run while the seven tasks are shorter, task-paced blocks; Table~\ref{SI-tab:SM_neuro_volumes} gives the exact count per condition.

\begin{table}[htbp]
\centering
\caption{Summary of the HCP dataset used in this work.}
\label{SI-tab:SM_neuro_data}
\begin{tabular}{ll}
\hline
Quantity & Value \\
\hline
Source & HCP, parcellated series from Zenodo record \href{https://zenodo.org/records/14508470}{14508470} \\
Native parcellation & DBS80 (62 cortical + 18 subcortical) \\
Parcellation used & DK62 (62 cortical parcels) \\
Subjects & 968 \\
Conditions & 8 (\texttt{REST1} + 7 tasks) \\
Repetition time $TR$ & $0.72$~s \\
Volumes per session & varies by condition (Table~\ref{SI-tab:SM_neuro_volumes}) \\
Bandpass band & $0.008$--$0.08$~Hz \\
Network partition & YEO7 (\texttt{dk62\_labels\_YEO7.csv}, derived from \texttt{dbs802Yeo7.csv} of Zenodo record \href{https://zenodo.org/records/14508470}{14508470}) \\
\hline
\end{tabular}
\end{table}

\begin{table}[htbp]
\centering
\caption{Volumes per condition, $TR=0.72$~s.}
\label{SI-tab:SM_neuro_volumes}
\begin{tabular}{lc}
\hline
Condition & Volumes \\
\hline
REST1      & 1200 \\
EMOTION    & 176 \\
GAMBLING   & 253 \\
LANGUAGE   & 316 \\
MOTOR      & 284 \\
RELATIONAL & 232 \\
SOCIAL     & 274 \\
WM         & 405 \\
\hline
\end{tabular}
\end{table}

\paragraph{YEO7 assignment.}
The DK62-to-YEO7 labels (\texttt{dk62\_labels\_YEO7.csv}) were derived from the DBS80 network assignment in \texttt{dbs802Yeo7.csv}, from the same Zenodo record \href{https://zenodo.org/records/14508470}{14508470} as the parcellated time series, by keeping the 62 cortical DK62 parcels used throughout.

\subsection{Sleep data (wakefulness and N3)}
\label{SI-sec:SM_sleep_data}

The sleep data are the simultaneous EEG--fMRI recordings of Tagliazucchi and Laufs~\cite{TagliazucchiLaufs2014_Neuron_SleepDrifts}, in the DK62 parcellation and with the preprocessing used by Deco \emph{et al.}~\cite{Deco2023_PRE_FDT}, who analysed the same wakefulness and N3 data with the perturbative FDT construction.
Participants lay still in the scanner with their eyes closed.
Functional images were acquired on a 3-T Siemens Trio (1505 T2$^*$-weighted echo-planar volumes, repetition time $2.08$~s, echo time 30~ms, voxel size $3\times3\times2$~mm$^3$), realigned, normalised to MNI space and smoothed (8~mm FWHM); cardiac and respiratory noise (RETROICOR) and the motion parameters were regressed out, and the series were band-pass filtered at $0.008$--$0.08$~Hz.
Polysomnography (30-channel EEG, EMG, ECG, EOG, pulse oximetry and respiration) was recorded simultaneously, and sleep stages were scored by a sleep expert from the EEG according to the AASM criteria.
Written informed consent was obtained and the study was approved by the ethics committee of the Faculty of Medicine of the Goethe University of Frankfurt, Germany~\cite{Deco2023_PRE_FDT}.

Of the 18 participants of Ref.~\cite{Deco2023_PRE_FDT}, we keep for each stage the series of at least 200 volumes: 15 in wakefulness (W, 208--768 volumes) and 15 in N3 (224--1002 volumes), with 12 participants in both; the two samples are therefore treated as unpaired throughout.
Each parcel series was then detrended, $z$-scored and band-pass filtered as the HCP series ($0.008$--$0.08$~Hz, second-order Butterworth, zero-phase), and the same linearised Hopf model was fitted per subject and stage with the configuration of Sec.~\ref{SI-sec:SM_neuro_fitting}, except for the lag of the lagged-covariance target: $\tau=1$~TR ($2.08$~s), the lag closest to the $2.16$~s used for HCP (Supplementary Fig.~\ref{SI-fig:SM_neuro_tau}).
Neither dataset was global-signal regressed.

\FloatBarrier
\subsection{Model and parameter fitting}
\label{SI-sec:SM_neuro_fitting}
Whole-brain dynamics are described by the linearised Hopf (Stuart--Landau) model, which around the noise-driven fixed point reduces to a $2N$-dimensional OU process for the real and imaginary parts of the $N=62$ local oscillators, coupled through a generative effective connectivity matrix $C_{\mathrm{eff}}$ and driven by additive noise.
The IV--FDT is then evaluated analytically from the fitted $(\bm{\Gamma}, \mathbf{Q})$ and the associated $\bm{\mathcal V}_\infty$, and projected onto the observable (real-part, BOLD-like) subspace.

\paragraph{Intrinsic frequencies.}
Following Monti~\emph{et al.}~\cite{Monti2025_PRR_FDT}, the intrinsic frequency $f_j$ of each parcel is taken as the peak of the power spectrum of that parcel's band-limited (0.008--0.08\,Hz) BOLD time series.
Unlike the group-level frequencies of \cite{Monti2025_PRR_FDT}, here $f_j$ is estimated per subject and condition, consistent with the subject-level fitting of $C_{\mathrm{eff}}$ below.

\paragraph{Generative effective connectivity $C_{\mathrm{eff}}$.}
$C_{\mathrm{eff}}$ is obtained by the pseudo-gradient descent procedure of Monti~\emph{et al.}~\cite{Monti2025_PRR_FDT} (after \cite{Gilson2016_PLoSCB_MOU}), fitted per subject and condition.
$C_{\mathrm{eff}}$ is initialised from the empirical structural connectivity matrix (group average of 32 HCP participants, generalised q-sampling tractography; Section~\ref{SI-sec:SM_neuro_data}), with zero diagonal and scaled to a maximum of $0.2$, and only entries with nonzero structural connectivity (together with the homotopic inter-hemispheric pairs, always included to compensate for the known tractography underestimation of interhemispheric fibre counts) are updated.
At each iteration the model's stationary functional connectivity (FC) and lag-$\tau$ covariance are compared with their empirical counterparts and $C_{\mathrm{eff}}$ is updated by $C_{\mathrm{eff}}\mathrel{+}=\epsilon_{\mathrm{FC}}(\mathrm{FC}^{\mathrm{emp}}-\mathrm{FC}^{\mathrm{sim}}) +\epsilon_{\mathrm{COV}\tau}(\mathrm{COV}\tau^{\mathrm{emp}}-\mathrm{COV}\tau^{\mathrm{sim}})$, with $\epsilon_{\mathrm{FC}}=4\times10^{-4}$, $\epsilon_{\mathrm{COV}\tau}=1\times10^{-4}$, then rescaled so that $\max|C_{\mathrm{eff}}|=0.2$.
Convergence is checked every 50 iterations against a relative-improvement tolerance of $10^{-4}$ (rolling back to the last checkpoint on divergence), for at most $10^4$ iterations.
Each fit is repeated from 10 starting points (the initial coupling and nine multiplicative random perturbations of it, $30\%$ standard deviation per entry, negative entries set to zero), and the solution with the lowest loss is kept; the loss is the sum of the mean-squared errors of the two targets, each divided by the mean square of the empirical matrix.

\paragraph{Configuration.}
The configuration used for all results uses normalised effective connectivity (\texttt{Ceffnorm}), subject-level $C_{\mathrm{eff}}$ and subject-level frequencies, and a lag of $\tau = 3$~TR (2.16\,s) for the lagged-covariance target; the choice of this lag is justified in Sec.~\ref{SI-sec:SM_page3} (Supplementary Fig.~\ref{SI-fig:SM_neuro_tau}); the sleep data use $\tau=1$~TR (2.08\,s).
The bifurcation parameter $a$ and the noise amplitude $\sigma$ are fixed global constants ($a=-0.02$, $\sigma=0.05$), identical across every node and every subject, and are not updated during fitting; only $C_{\mathrm{eff}}$ and $f_j$ carry subject- and node-specific structure.
$a$ is held in the linear (subcritical) regime; only the coupling and the frequencies carry fitted structure (see below).

\paragraph{Sign convention in the Hopf Jacobian.}
We note that the antisymmetric off-diagonal blocks of the Hopf Jacobian must be assigned consistently with the rotation convention adopted for the oscillator phase.
An inconsistent assignment leaves the fit to functional connectivity unchanged but flips the sign of the antisymmetric component of $\mathbf{I}_\infty$, and therefore the direction of all reported network fluxes.
The convention used here is stated in Sec.~\ref{SI-sec:SM_equivalence} and is applied uniformly to all fits.

\paragraph{Homogeneous bifurcation parameter and noise amplitude.}
Throughout, $a_j\equiv a=-0.02$ and $\mathbf{Q}=\sigma^2\mathbb{I}$ with $\sigma=0.05$ are fixed global constants, identical across every node and every subject (Methods); only the coupling matrix $\bm\Gamma$ carries fitted, subject- and node-specific structure.
Relaxing this --- allowing $a_j$ and the diagonal of $\mathbf{Q}$ to vary by node, while keeping $\mathbf{Q}$ diagonal --- is a natural extension left for future work.

\FloatBarrier
\section{Whole-brain fMRI: supplementary results}
\label{SI-sec:SM_neuro_results}

\subsection{Stationarity of the fitted BOLD time series}
\label{SI-sec:SM_page1}

\begin{figure}[htb]
\centering
    \includegraphics[width=\textwidth]{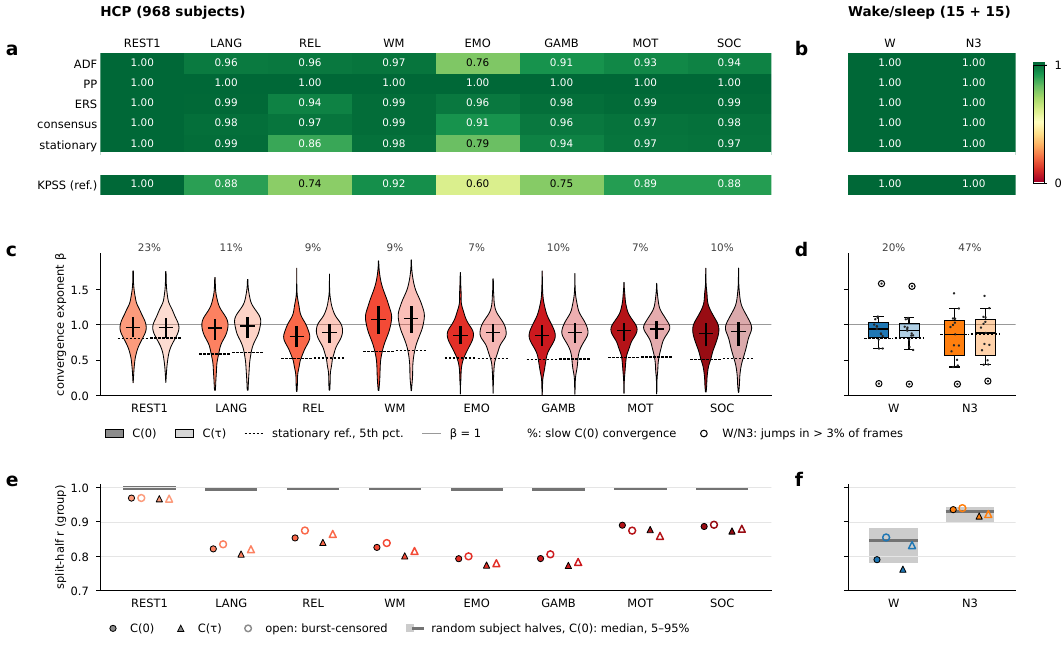}
    \caption{\textbf{Stationarity of the fitted BOLD time series.}
    Left, HCP~\cite{VanEssen2013_NeuroImage_HCP,Barch2013_NeuroImage_HCPTasks} (968 subjects, eight conditions, TR $=0.72$\,s, fitting lag $\tau=3$\,TR $=2.16$\,s); right, wake (W) and deep sleep (N3)~\cite{TagliazucchiLaufs2014_Neuron_SleepDrifts} (15 subjects each, 12 shared; TR $=2.08$\,s, $\tau=1$\,TR).
    All tests use the demeaned, detrended, band-pass filtered (0.008--0.08\,Hz) DK62~\cite{Desikan2006_NeuroImage_DKAtlas} parcel series that enter the fit.
    \plSM{a},\plSM{b}, Mean test score per condition (parcel scores averaged over subjects and parcels; 1 = strong evidence for stationarity): ADF, PP and ERS (null: unit root), their mean (consensus), the fraction of parcel series declared stationary (at least two of ADF, ERS and PP reject the unit root at $\alpha=0.05$) and, for reference only, KPSS (null: level stationarity).
    \plSM{c},\plSM{d}, Convergence exponent $\beta$ of the sample covariances $C(0)$ (dark) and $C(\tau)$ (light) per subject: $\beta\approx1$ when fluctuations average out as in a stationary series.
    HCP: violins, density over subjects (kernel estimate, cut at the data range) with interquartile range (vertical bar) and median (tick); W and N3: boxes, interquartile range and median, whiskers 5--95\%; dots in \plSM{d}: subjects.
    Dashed: 5th percentile of $\beta$, for each covariance, over 100 stationary synthetic series with the same length, number of parcels, TR and preprocessing (in \plSM{d}, median over subjects, whose run lengths differ); percentages: subjects below it (``slow'' $C(0)$ convergence).
    Rings in \plSM{d}: subjects with large global signal jumps (see \plSM{e},\plSM{f} and Methods) in more than 3\% of the frames.
    \plSM{e},\plSM{f}, Correlation between the group-average covariance of the first and of the second half of the runs, raw (filled) and after censoring 30\,s around large global signal jumps (open); grey bar and band: median and 5--95\% range of the correlation between the group-average $C(0)$ of two random halves of the subjects (full runs).
    HCP abbreviations: LANG, language; REL, relational; WM, working memory; EMO, emotion; GAMB, gambling; MOT, motor; SOC, social; conditions ordered as in Fig.~2.}
    \label{SI-fig:SM_neuro_stationarity}
\end{figure}
\subsubsection*{Stationarity of the neural time series}
The OU description assumes that the fitted fluctuations are second-order stationary: the model is fitted to two time averages per run, the zero-lag covariance $C(0)$ and the lagged covariance $C(\tau)$, and these are only meaningful if they converge to well-defined values.
We checked this in two complementary ways, on exactly the series that enter the fit.

Unit-root tests support stationarity of the individual parcel series in all conditions (Supplementary Fig.~\ref{SI-fig:SM_neuro_stationarity}a,b).
In resting state and in both wake and N3 every parcel series is declared stationary (fraction $1.00$), and in the HCP tasks the fraction ranges from $0.79$ (emotion) to $0.99$ (language).
The lower values occur in the shortest runs (emotion: 176 frames, 2.1\,min; relational: 232 frames, 2.8\,min) and in medial temporal and occipital parcels (entorhinal, parahippocampal, lingual, pericalcarine).
Unit-root tests have little power on 2--3\,min of band-passed data, so these lower values do not by themselves demonstrate non-stationarity: white noise passed through the same band-pass filter is declared stationary by ADF, with the settings used here, in only $12\%$ of 176-frame series and $58\%$ of 232-frame series (500 simulated series each).
The covariance tests below address the quantities the fit actually uses.
KPSS, whose null is stationarity, is reported for completeness; strong low-frequency autocorrelation of BOLD inflates its statistic, so it is not part of the decision.

Because the fit uses only $C(0)$ and $C(\tau)$, the more direct question is whether these averages converge.
For each subject we computed the covariance over the first $L$ frames and measured how fast it approaches the full-run covariance (Methods below).
The median convergence exponent is close to the value expected for stationary fluctuations, $\beta=1$, in every condition (HCP: $0.83$--$1.08$ for $C(0)$; W $0.94$, N3 $0.87$), and $C(\tau)$ behaves like $C(0)$ (Supplementary Fig.~\ref{SI-fig:SM_neuro_stationarity}c,d).
Compared with stationary synthetic series of the same length, 7--11\% of HCP task subjects converge more slowly than the 5th percentile, 23\% in REST1, 20\% in W and 47\% in N3.
The reference is stricter for long runs (5th percentile $0.81$--$0.86$ in REST1, W and N3 against $0.51$--$0.62$ in the tasks), which partly explains the higher fractions in REST1 and in the sleep data; the synthetic series also have weaker inter-regional correlation than real BOLD, so these fractions are approximate.
In N3, the fraction falls to 20\% after censoring 30\,s around large global signal jumps (median $\beta$ 1.09), and in W to 13\%.
The slowest W and N3 subjects ($\beta=0.17$ and $0.16$) are two of the three subjects with such jumps in more than 3\% of their frames (rings in Supplementary Fig.~\ref{SI-fig:SM_neuro_stationarity}d; the same three subjects have the poorest lagged-covariance fits, Supplementary Fig.~\ref{SI-fig:SM_neuro_gof}).
Slow convergence in sleep is therefore driven largely by a few transient events, brief jumps of the signal in all parcels at once, rather than by a drift of the covariance.

At the group level, the covariances of the first and second halves of the runs agree closely: $r=0.97$ in REST1, $0.94$ in N3 and $0.76$--$0.89$ in the HCP tasks and W (Supplementary Fig.~\ref{SI-fig:SM_neuro_stationarity}e,f).
In W and N3 this agreement lies within the range expected from resampling the subjects, so the two halves are as similar as two independent groups of subjects.
In the HCP tasks it is lower than the subject-resampling range (which is above $0.99$ with 484 subjects per half).
The difference is time-locked across subjects: the halves of different subjects agree when they are the same half ($r\approx0.99$) and less when they are different halves ($r=0.77$--$0.89$).
This is expected, because all subjects follow the same block schedule within a run, so the first and second halves contain different stimulus blocks.
The fitted model therefore describes the run-averaged covariance of each task, which is the quantity the IV--FDT is computed from; it does not claim that the covariance is constant within a run.
Censoring changes the half-run correlations by at most $0.07$ (W).

\subsubsection*{Methods: stationarity tests}
\emph{Unit-root tests.}
For each subject, parcel and condition we applied the Augmented Dickey--Fuller (ADF)~\cite{DickeyFuller1979_JASA_ADF}, Phillips--Perron (PP)~\cite{PhillipsPerron1988_Biometrika_PP} and Elliott--Rothenberg--Stock DF-GLS (ERS)~\cite{ElliottRothenbergStock1996_Econometrica_ERS} tests (null: unit root) and the KPSS test~\cite{Kwiatkowski1992_JEconom_KPSS} (null: level stationarity).
Each test is turned into a score in $[0,1]$: $1-p$ for ADF, PP and ERS and $(p-0.01)/0.09$ for KPSS, whose $p$-values are reported in $[0.01,0.10]$.
A series is declared stationary when at least two of ADF, ERS and PP reject the unit root at $\alpha=0.05$.

\emph{Covariance convergence.}
For a run of $T$ frames, let $C_L$ be the covariance (zero-lag, or at lag $\tau$) computed over the first $L$ frames and $d(L)=\lVert C_L-C_T\rVert_F/\lVert C_T\rVert_F$ its distance to the full-run value, for $L$ from 10\% to 95\% of $T$ ($L$ and $T$ counted in kept frames when censoring).
For a stationary series the sampling error of a time average decays as $L^{-1/2}$; because the first $L$ frames are part of the full run, the expected distance is $d(L)\propto\sqrt{1/L-1/T}$.
We therefore fit $\log d(L)=\beta\,\log\sqrt{1/L-1/T}+\mathrm{const}$; $\beta\approx1$ for stationary fluctuations, and $\beta<1$ when the covariance keeps changing over the run, so that $d$ decreases more slowly than sampling error alone.
The reference distribution of $\beta$ uses 100 synthetic stationary series per run length (Gaussian noise with a $1/f$ spectrum, random spatial mixing, same $N$, $T$, TR and preprocessing).

\emph{Burst censoring and split halves.}
A frame is a burst when the mean over parcels of the absolute first difference of the $z$-scored raw series exceeds a robust $z$ of 8; 30\,s on each side are removed and $C(\tau)$ uses only pairs of kept frames.
For the group split-half test the runs are cut in two halves, the covariances are averaged over subjects within each half, and the two group-average matrices are correlated.
The subject resampling range compares the group-average $C(0)$ of two random halves of the subjects (50 splits).

\FloatBarrier
\subsection{Goodness of fit of the linearised Hopf (OU) model}
\label{SI-sec:SM_page2}

\begin{figure}[htb]
\centering
    \includegraphics[width=\textwidth]{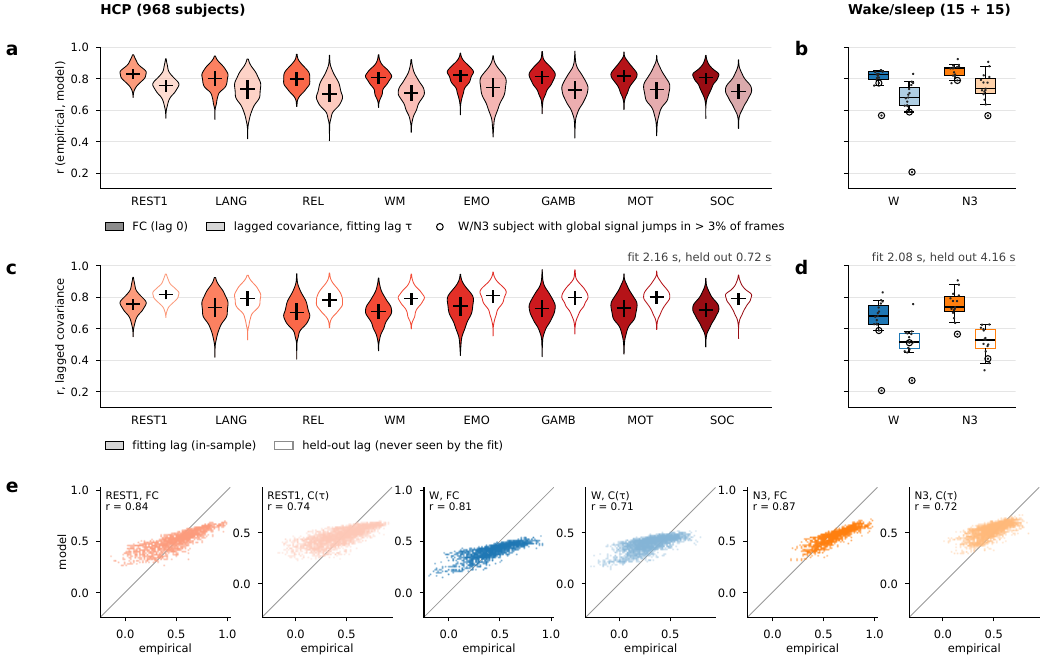}
    \caption{\textbf{Goodness of fit of the linearised Hopf (OU) model.}
    Left, HCP~\cite{VanEssen2013_NeuroImage_HCP,Barch2013_NeuroImage_HCPTasks} (968 subjects; TR $=0.72$\,s, fitting lag $\tau=3$\,TR $=2.16$\,s); right, wake (W) and deep sleep (N3)~\cite{TagliazucchiLaufs2014_Neuron_SleepDrifts} (15 subjects each; TR $=2.08$\,s, $\tau=1$\,TR).
    Each subject is fitted separately; $r$ is the Pearson correlation between empirical and model matrices over all off-diagonal entries ($62\times61=3782$).
    \plSM{a},\plSM{b}, Functional connectivity (FC, lag 0; dark) and lagged covariance at the fitting lag (light), the two targets of the fit.
    \plSM{c},\plSM{d}, Lagged covariance at the fitting lag (filled) and at a lag the fit never used (open): 1\,TR $=0.72$\,s in HCP, between lag 0 and the fitting lag; 2\,TR $=4.16$\,s in W and N3, beyond the fitting lag.
    The model side is computed analytically from the fitted parameters, without refitting.
    HCP: violins, density over subjects (kernel estimate, cut at the data range) with interquartile range (vertical bar) and median (tick); W and N3: boxes, interquartile range and median, whiskers 5--95\%; dots in \plSM{b},\plSM{d}: subjects; rings: subjects with large global signal jumps in more than 3\% of the frames (Supplementary Fig.~\ref{SI-fig:SM_neuro_stationarity}).
    \plSM{e}, Empirical against model entries for the subject with the median goodness of fit in REST1, W and N3: FC and lagged covariance $C(\tau)$ at the fitting lag; line: identity.
    HCP abbreviations as in Supplementary Fig.~\ref{SI-fig:SM_neuro_stationarity}.}
    \label{SI-fig:SM_neuro_gof}
\end{figure}
\subsubsection*{Goodness of fit}
The coupling matrix of each subject is fitted to reproduce two empirical matrices, the functional connectivity (zero-lag covariance) and the covariance at the fitting lag $\tau$, which is $2.16$\,s in HCP and $2.08$\,s in the sleep data (Methods).
Both are therefore in-sample: a high correlation confirms that the optimisation converged, not yet that the model captures temporal structure it was not asked to reproduce.

In-sample, the fit reproduces the empirical patterns at the subject level in all conditions (Supplementary Fig.~\ref{SI-fig:SM_neuro_gof}a,b).
The median $r$ is $0.80$--$0.83$ for FC and $0.70$--$0.76$ for the lagged covariance across the eight HCP conditions, and $0.83$ and $0.68$ (W) and $0.87$ and $0.74$ (N3) in the sleep data.
The lagged covariance is always the harder target: it is smaller and noisier than FC.
The poorest lagged-covariance fits in the sleep data belong to the subjects with the most frames showing large global signal jumps (Supplementary Fig.~\ref{SI-fig:SM_neuro_stationarity}): two W subjects with 26 such frames each ($r=0.21$ and $0.59$; all other W subjects $\ge0.62$) and the N3 subject with the most such frames (18; $r=0.57$, the lowest in N3); they are the only subjects with such jumps in more than 3\% of the frames (rings in Supplementary Fig.~\ref{SI-fig:SM_neuro_gof}b,d).
The most affected W subject also has the lowest FC fit ($r=0.57$) and the lowest held-out correlation ($0.27$).
Across all subjects the association is weak (Spearman $\rho=-0.44$ in W and $-0.35$ in N3, both $p>0.05$), so these transients degrade the fit of a few subjects rather than of the sample.
The subjects are kept, as in all other analyses.

The independent test is the lagged covariance at a lag the fit never used, computed analytically from the fitted parameters and compared with the covariance of the measured time series (Supplementary Fig.~\ref{SI-fig:SM_neuro_gof}c,d).
The two datasets probe different situations, dictated by their sampling.
In HCP, the held-out lag ($0.72$\,s) lies between the two fitted lags, and the correlation is higher than at the fitting lag in every subject (median $0.78$--$0.82$ across conditions): the held-out covariance is close to FC, which is the better-fitted target, so this test shows that the model interpolates correctly between the lags it was fitted on.
In the sleep data, with a TR of $2.08$\,s, no lag lies between $0$ and $\tau$, and the held-out lag ($4.16$\,s) is an extrapolation to twice the fitting lag.
The correlation drops to a median of $0.52$ (W) and $0.53$ (N3) and stays positive in every subject (minimum $0.27$ and $0.34$).
A decrease is expected here: covariances at longer lags are smaller relative to the sampling noise, and the sleep runs are short (7--35\,min, 208--1002 frames), so the empirical lagged covariance at $4.16$\,s is itself estimated with considerable error.
The model nevertheless predicts a substantial part of the spatial pattern of a covariance it was never fitted to.

The examples in Supplementary Fig.~\ref{SI-fig:SM_neuro_gof}e show what these correlations look like for a typical subject.
The model reproduces the ordering of the entries, but its values span a narrower range than the empirical ones: weak empirical correlations are overestimated and the strongest ones underestimated, while the mean level is reproduced.
The Pearson correlation does not see this compression, so we quantify it separately as the ratio of the standard deviations of model and empirical entries (Supplementary Table~\ref{SI-tab:SM_neuro_gof}).
The ratio is $0.30$--$0.42$ for FC and $0.29$--$0.39$ for the lagged covariance, similar in all ten conditions.
The fitted model therefore captures the spatial pattern of the covariances with a reduced dynamic range, and it does so to a similar extent in every condition, so comparisons between conditions, on which the main results rest, are not driven by differences in this compression.
Possible contributors, not tested here, are the constraints of the fit: couplings are updated only where a structural connection exists, kept non-negative, and rescaled to a maximum of $0.2$ at every step.
Absolute IV--FDT magnitudes are therefore best read on the scale of the fitted model, and comparisons between conditions as the primary result.

\begin{table}[t]
\centering\sffamily\scriptsize
\setlength{\tabcolsep}{2.2pt}
\caption{\textbf{Goodness of fit per condition, subject level.}
Median [interquartile range] over subjects of the Pearson $r$ between empirical and model matrices (off-diagonal entries): FC; lagged covariance at the fitting lag $\tau$ and at the held-out lag $\tau'$ (HCP: $\tau=3$, $\tau'=1$\,TR; W, N3: $\tau=1$, $\tau'=2$\,TR).
Spread: median ratio of the standard deviations of model and empirical entries.}
\label{SI-tab:SM_neuro_gof}
\begin{tabular}{@{}lrccccc@{}}
\hline
 & $n$ & $r_{\mathrm{FC}}$ & $r_{C(\tau)}$ & $r_{C(\tau')}$ & \multicolumn{2}{c}{spread} \\
 & & & & & FC & $C(\tau)$ \\
\hline
REST1 & 968 & 0.83 [0.80, 0.86] & 0.76 [0.72, 0.79] & 0.82 [0.79, 0.85] & 0.42 & 0.39 \\
LANGUAGE & 968 & 0.80 [0.76, 0.85] & 0.74 [0.67, 0.79] & 0.79 [0.74, 0.84] & 0.37 & 0.35 \\
RELATIONAL & 968 & 0.80 [0.76, 0.84] & 0.70 [0.65, 0.77] & 0.78 [0.74, 0.83] & 0.30 & 0.29 \\
WM & 968 & 0.81 [0.77, 0.84] & 0.71 [0.66, 0.76] & 0.79 [0.75, 0.83] & 0.35 & 0.33 \\
EMOTION & 968 & 0.83 [0.78, 0.86] & 0.74 [0.68, 0.80] & 0.81 [0.76, 0.85] & 0.36 & 0.34 \\
GAMBLING & 968 & 0.81 [0.77, 0.85] & 0.73 [0.67, 0.78] & 0.80 [0.75, 0.84] & 0.36 & 0.33 \\
MOTOR & 968 & 0.82 [0.78, 0.86] & 0.73 [0.67, 0.78] & 0.80 [0.76, 0.84] & 0.38 & 0.36 \\
SOCIAL & 968 & 0.81 [0.77, 0.84] & 0.72 [0.67, 0.76] & 0.79 [0.75, 0.82] & 0.36 & 0.33 \\
W & 15 & 0.83 [0.80, 0.84] & 0.68 [0.63, 0.75] & 0.52 [0.47, 0.57] & 0.38 & 0.39 \\
N3 & 15 & 0.87 [0.82, 0.87] & 0.74 [0.71, 0.80] & 0.53 [0.47, 0.59] & 0.40 & 0.38 \\
\hline

\end{tabular}
\end{table}

\subsubsection*{Methods: goodness of fit}
For each subject, the empirical matrices are the zero-lag covariance (FC) and the lagged covariance $C(\tau)=\langle\bm{x}(t+\tau)\bm{x}(t)^{\top}\rangle$ of the preprocessed DK62 series (19 edge frames trimmed, as in the fit), and the model matrices are the corresponding blocks of the stationary covariance $\bm{\mathcal V}_\infty$ of the fitted linearised Hopf model~\cite{Deco2017_SciRep_Hopf,PonceAlvarez2024_SciRep_LinearHopf} and of its lagged covariance
\begin{equation}
  \mathbf{C}_{\mathrm{model}}(\tau') = e^{-\bm{\Gamma}\tau'}\,\bm{\mathcal V}_\infty ,
\end{equation}
restricted to the real (BOLD) components.
Both lagged covariances are normalised by the zero-lag standard deviations, $C_{ij}(\tau')/\sqrt{C_{ii}(0)C_{jj}(0)}$.
The same expression with $\tau'=\tau$ gives the fitted target; with the held-out lag it uses the already-fitted $\bm{\Gamma}$ and $\bm{\mathcal V}_\infty$ without refitting.
Goodness of fit is the Pearson correlation between empirical and model matrices over all off-diagonal entries, both triangles included (FC is symmetric; the lagged covariance is not); the diagonal is excluded.
The held-out lag is $\tau'=1$\,TR in HCP and $\tau'=2$\,TR in the sleep data.

\FloatBarrier
\subsection{Choice of the fitting lag \texorpdfstring{$\bm{\tau}$}{tau} (HCP)}
\label{SI-sec:SM_page3}

\begin{figure}[htb]
\centering
    \includegraphics[width=\textwidth]{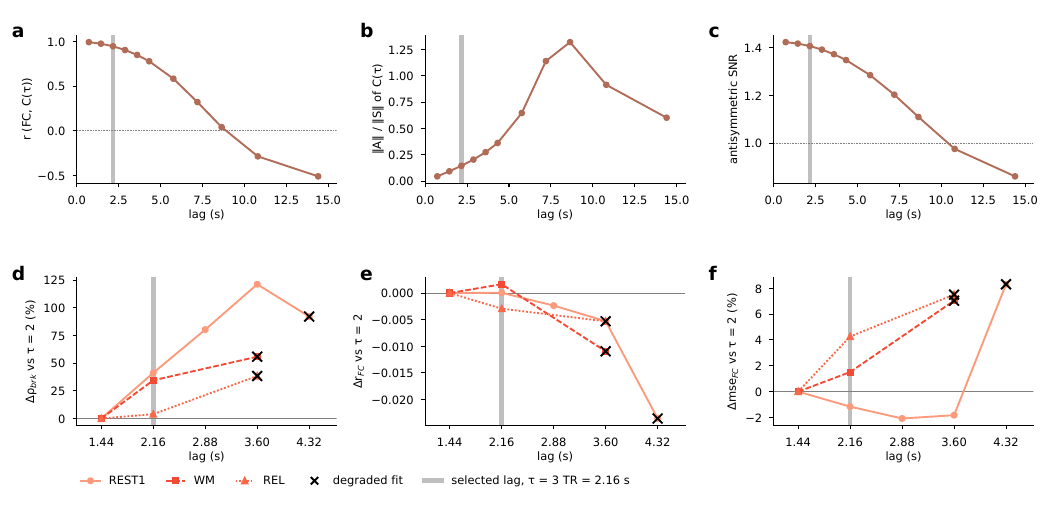}
    \caption{\textbf{Choice of the fitting lag $\bm{\tau}$ (HCP).}
    \plSM{a}--\plSM{c}, Properties of the empirical lagged covariance $C(\tau)$ as a function of lag, before any fit (REST1, 60 subjects): \plSM{a}, Pearson correlation between the off-diagonal entries of FC and $C(\tau)$; \plSM{b}, norm of the antisymmetric part $A$ of $C(\tau)$ relative to its symmetric part $S$; \plSM{c}, norm of $A$ relative to the same quantity after circularly shifting each parcel's series by an independent random offset, which keeps each autocorrelation and destroys the timing between parcels (dotted line: 1, no directional signal above the null).
    \plSM{d}--\plSM{f}, Fits at different lags (200 subjects per task, the same subjects at every lag), relative to the fit at $\tau=2$\,TR $=1.44$\,s of the same task: \plSM{d}, mean $\rho_{\mathrm{brk}}$; \plSM{e}, $r_{\mathrm{FC}}$; \plSM{f}, mean squared error of the model FC.
    FC is the same target at every lag, so \plSM{e},\plSM{f} measure damage to the fit rather than a change of target.
    Crosses: degraded fit (paired $t$-test $p<0.05$ for a decrease of $r_{\mathrm{FC}}$, together with an increase of the FC error).
    Grey band: selected lag, $\tau=3$\,TR $=2.16$\,s.
    REL, relational; WM, working memory.
    TR $=0.72$\,s.}
    \label{SI-fig:SM_neuro_tau}
\end{figure}
\subsubsection*{Choice of the fitting lag}
The fit targets two empirical matrices, FC and the lagged covariance $C(\tau)$.
The directional information that the IV--FDT extracts is contained in the part of $C(\tau)$ that FC cannot explain, and this part depends on the lag.
At short lags $C(\tau)$ is almost a copy of FC (Supplementary Fig.~\ref{SI-fig:SM_neuro_tau}a): at $\tau=2$\,TR ($1.44$\,s) the correlation between the two group-average matrices is $0.989$ (REST1, 968 subjects), a linear fit of $C(\tau)$ on FC leaves a residual of only 5.6\% of the norm of $C(\tau)$, and 99.8\% of that residual is antisymmetric.
As the lag grows, $C(\tau)$ becomes less redundant with FC and its antisymmetric part grows, from 5\% of the symmetric part at $0.72$\,s to 15\% at $2.16$\,s (Supplementary Fig.~\ref{SI-fig:SM_neuro_tau}b).
The antisymmetric signal relative to a null with no inter-regional timing, however, declines slowly from the shortest lag ($1.42$ at $0.72$\,s, $1.41$ at $2.16$\,s) and falls below 1 between $8.6$ and $10.8$\,s (Supplementary Fig.~\ref{SI-fig:SM_neuro_tau}c).
A longer lag therefore gives the fit more directional information to work with, up to the point where the lagged covariance is dominated by noise and the fit itself degrades.

We therefore chose the longest lag at which no task's fit to FC is degraded.
FC is the same target at every lag, so its goodness of fit isolates damage to the fit from changes in the lagged target; we used both its pattern agreement ($r_{\mathrm{FC}}$) and its error, and declared a fit degraded only when both worsen, with a significant decrease of $r_{\mathrm{FC}}$.
In REST1 (Supplementary Fig.~\ref{SI-fig:SM_neuro_tau}d--f), $\rho_{\mathrm{brk}}$ rises with the lag ($+41$\%, $+80$\% and $+121$\% at $\tau=3$, 4 and 5\,TR relative to $\tau=2$), while the FC fit is preserved: $r_{\mathrm{FC}}$ changes by less than $0.006$ and the FC error decreases by 1--2\%.
At $\tau=6$ ($4.32$\,s) both diagnostics worsen ($r_{\mathrm{FC}}$ $-0.024$, error $+8.3$\%), $\rho_{\mathrm{brk}}$ falls back, and the optimisation stops after 3.9 times fewer iterations in total than at $\tau=3$, the behaviour of a fit that settles prematurely rather than of a longer-lag measurement.
REST1 alone would thus admit $\tau=5$.
The same comparison in two tasks rejects it: at $\tau=5$ both diagnostics worsen in working memory ($r_{\mathrm{FC}}$ $-0.011$, error $+7.0$\%) and in the relational task ($-0.005$, $+7.5$\%).
At $\tau=3$ no task is degraded: $r_{\mathrm{FC}}$ does not change significantly in any task (largest change $-0.003$ in the relational task, $p=0.10$), although the FC error increases by 1.5\% (working memory) and 4.3\% (relational).
We adopted $\tau=3$\,TR ($2.16$\,s) for all HCP fits.
The gain in $\rho_{\mathrm{brk}}$ from $\tau=2$ to $\tau=3$ is task dependent ($+41$\%, $+35$\% and $+4$\% in REST1, working memory and relational), and in all three it comes from the antisymmetric component ($+44$\%, $+38$\% and $+6$\%), the symmetric one changing by less than $1.5\%$.
This result gives quantitative support to the lag of about 2\,s recommended for this class of models, in which the effective connectivity is fitted to the zero-lag and lagged functional connectivity: Rolls et al.~\cite{Rolls2022_NeuroImage_LanguageEC} set $\tau$ to the number of TRs closest to 2\,s, ``to take into account the time within which a change in the BOLD signal can occur''.
Supplementary Fig.~\ref{SI-fig:SM_neuro_tau} shows what bounds this choice on both sides: at shorter lags the lagged covariance adds little to FC beyond a small antisymmetric part, so the directional information available to the fit is small, and at lags above about 3--4\,s the fit to FC itself degrades.

These lag comparisons used 200 subjects per task; all other HCP results use the $\tau=3$ fits of the full sample of 968 subjects.
The sleep data were fitted at $\tau=1$\,TR $=2.08$\,s, the closest lag to $2.16$\,s available at their TR of $2.08$\,s; with that sampling no lag lies between 0 and $2.08$\,s, and the next one, $4.16$\,s, is beyond the range at which the HCP fits degrade.

\subsubsection*{Methods: lag selection}
For each lag $\tau$ (in TR) the empirical $C(\tau)$ was computed from the preprocessed series as in the fit.
Its symmetric and antisymmetric parts are $S=(C+C^{\top})/2$ and $A=(C-C^{\top})/2$, and \plSM{b} shows $\lVert A\rVert/\lVert S\rVert$ (Frobenius norms, off-diagonal).
The null in \plSM{c} shifts each parcel's series circularly by an independent random offset (between 50 frames and the run length minus 50), which preserves its autocorrelation and removes consistent lead--lag relations between parcels.
The norms in \plSM{b},\plSM{c} are computed per subject and averaged over the 60 subjects; the signal-to-noise ratio is the mean $\lVert A\rVert$ of the data divided by its mean in the null.
For \plSM{d}--\plSM{f}, 200 subjects per task were refitted at each lag with the same settings as the main fits (10 random starts, normalised error), and each quantity is the mean over subjects, compared with the fit at $\tau=2$ of the same subjects; the FC error is the mean squared difference between empirical and model FC over the upper triangle, and changes of $r_{\mathrm{FC}}$ are tested with paired $t$-tests across subjects.

\FloatBarrier
\subsection{Estimation-noise floor of the antisymmetric part}
\label{SI-sec:SM_page4}

\begin{figure}[htb]
\centering
    \includegraphics[width=\textwidth]{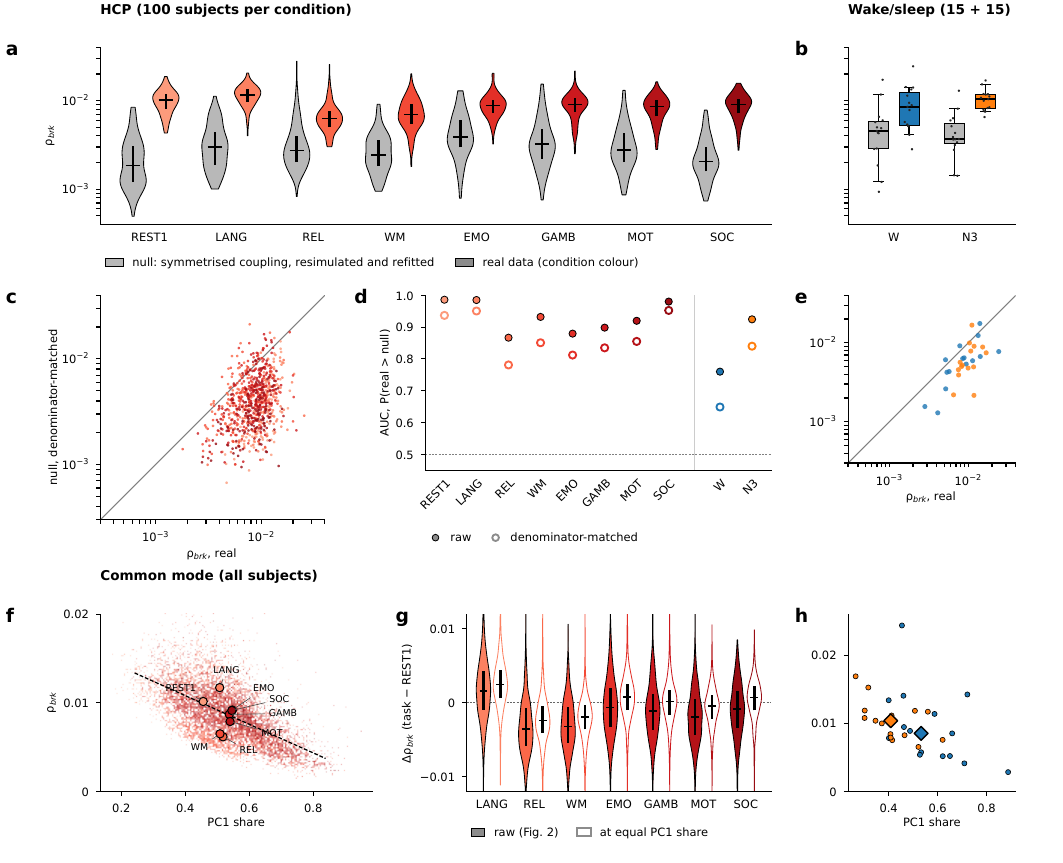}
    \caption{\textbf{Estimation-noise floor of the antisymmetric part.}
    For each subject, the fitted coupling matrix was made symmetric, synthetic data of the same length were simulated from the model, and these data were refitted with the unmodified pipeline; any antisymmetric part of such a null fit is estimation noise.
    Left, HCP~\cite{VanEssen2013_NeuroImage_HCP,Barch2013_NeuroImage_HCPTasks} (100 randomly drawn subjects per condition, the same subjects in every condition); right, wake (W) and deep sleep (N3)~\cite{TagliazucchiLaufs2014_Neuron_SleepDrifts} (15 subjects each).
    \plSM{a},\plSM{b}, Break ratio $\rho_{\mathrm{brk}}=I^{\mathrm{RMS}}_{\mathrm{skew}}/(I^{\mathrm{RMS}}_{\mathrm{skew}}+I^{\mathrm{RMS}}_{\mathrm{sym}})$ of the null refits (grey) and of the real fits of the same subjects (colour); HCP: violins with interquartile range and median; W, N3: boxes (interquartile range, median, whiskers 5--95\%) and subjects.
    \plSM{c},\plSM{e}, Conservative paired comparison: each subject's null antisymmetric magnitude combined with the symmetric magnitude of that subject's real fit (denominator-matched), against the subject's real $\rho_{\mathrm{brk}}$; points below the identity line have a real value above their own null.
    \plSM{d}, Probability that a real value exceeds a null value (area under the ROC curve, AUC) for the raw (filled) and denominator-matched (open) comparisons; 0.5: no separation.
    Statistics in Supplementary Table~\ref{SI-tab:SM_null}.
    \plSM{f}--\plSM{h}, Common mode, all subjects (968 HCP subjects per condition; 15 W, 15 N3): PC1 share, the fraction of the variance carried by the first principal component of each subject's $62\times62$ correlation matrix (preprocessed series as fitted).
    \plSM{f}, HCP $\rho_{\mathrm{brk}}$ against PC1 share (small dots: subjects; large: condition medians; dashed: linear fit over all subjects and conditions).
    \plSM{g}, Change of $\rho_{\mathrm{brk}}$ from REST1 to each task, per subject: raw (filled; the comparison of Fig.~2) and at equal PC1 share (open), $\Delta\rho_{\mathrm{brk}}-b\,\Delta\mathrm{PC1}$ with $b$ the slope of $\Delta\rho_{\mathrm{brk}}$ on $\Delta\mathrm{PC1}$ across subjects for that task.
    \plSM{h}, W and N3 subjects (dots) and medians (diamonds).
    HCP abbreviations as in Supplementary Fig.~\ref{SI-fig:SM_neuro_stationarity}.}
    \label{SI-fig:SM_null_model}
\end{figure}
\subsubsection*{Is the antisymmetric part larger than estimation noise?}
The antisymmetric part of the IV--FDT is small, $\rho_{\mathrm{brk}}\approx0.01$ (Fig.~2), and a fit to a finite time series returns a coupling matrix with some asymmetry even when the underlying coupling is symmetric.
We therefore built a null model that has no antisymmetric part by construction and passes through exactly the same estimation steps as the data.
For 100 randomly chosen subjects per HCP condition (seeded subset, to limit the cost of the refits) and for all 15 subjects in W and N3, each subject's fitted coupling matrix was symmetrised, $\mathbf{C}\to(\mathbf{C}+\mathbf{C}^{\top})/2$, synthetic BOLD series of the subject's length were simulated with the subject's fitted frequencies and the same noise, and the synthetic series were refitted with the unmodified pipeline (same lag, 10 random starts).
The $\rho_{\mathrm{brk}}$ of these null refits measures the antisymmetric part that estimation alone produces.
The null keeps each subject's own, region-specific intrinsic frequencies, and these alone make the full $2N$-dimensional process break detailed balance (Section~\ref{SI-sec:SM_rho_db}).
They do not, however, give the observed block an antisymmetric part.
With a symmetric coupling the diagonal blocks of the drift are symmetric, and flipping the sign of the imaginary parts, $\mathbf{P}=\mathrm{Diag}(\mathbb{I}_N,-\mathbb{I}_N)$, maps the Jacobian onto its transpose, $\mathbf{P}\bm{A}\mathbf{P}=\bm{A}^\top$.
Hence $(\bm{A}^{-1})_{xx}$ is symmetric, and with uniform noise, $\mathbf{Q}=\sigma^2\mathbb{I}$ as in the fitted models, so is the observed block of $\mathbf{I}_\infty=\mathbf{V}_\infty+\tfrac{\sigma^2}{2}\bm{A}^{-1}$, for any set of frequencies.
The true $\rho_{\mathrm{brk}}$ of the null is therefore exactly zero, and any non-zero value in its refits comes from estimation.
The same is not true of the between-region current $\tilde{\mathbf J}_{ss}$, which frequency differences alone make non-zero (Section~\ref{SI-sec:SM_flux_sources}); the null is used only for $\rho_{\mathrm{brk}}$.

In all eight HCP conditions the real $\rho_{\mathrm{brk}}$ lies well above the null (Supplementary Fig.~\ref{SI-fig:SM_null_model}a): the medians are $0.0063$--$0.0115$ for the real fits of these subjects (the full cohorts give $0.0062$--$0.0117$, Fig.~2) and $0.0019$--$0.0039$ for the null refits (one-sided Mann--Whitney $p\le1.6\times10^{-19}$, AUC $0.87$--$0.99$; Supplementary Table~\ref{SI-tab:SM_null}).
The null refits, however, also have a larger symmetric part than the corresponding real fits (paired median ratio $1.28$--$1.45$), which lowers their $\rho_{\mathrm{brk}}$ and makes the raw comparison too favourable.
The denominator-matched comparison removes this effect by combining each null antisymmetric magnitude with the symmetric magnitude of the same subject's real fit.
It remains significant in every HCP condition ($p\le3.3\times10^{-12}$, AUC $0.78$--$0.95$), and the real value exceeds the subject's own null in 79--100\% of the subjects (Supplementary Fig.~\ref{SI-fig:SM_null_model}c,d).
The margin is smallest in the relational task, the condition with the smallest real $\rho_{\mathrm{brk}}$, and largest in language, social and resting state.

The sleep data give a mixed result (Supplementary Fig.~\ref{SI-fig:SM_null_model}b,d,e).
In N3 the real values exceed the null in both comparisons (raw AUC $0.92$, $p=4\times10^{-5}$; denominator-matched AUC $0.84$, $p=8\times10^{-4}$; 93\% of subjects above their own null).
In W the raw comparison is significant (AUC $0.76$, $p=0.008$) and 12 of the 15 W subjects exceed their own null (sign test $p=0.02$), but the denominator-matched comparison is not (AUC $0.65$, $p=0.09$).
The weaker separation in W does not come from a weak signal: the real W median, $0.0085$, lies within the HCP range (between working memory, $0.0069$, and resting state, $0.0102$).
It comes from a higher noise floor.
The null refits of the sleep dataset give larger antisymmetric parts than those of HCP, in both W and N3 (median $\rho_{\mathrm{brk}}$ $0.0045$ and $0.0037$, against $0.0019$--$0.0032$ in seven of the eight HCP conditions and $0.0039$ in the emotion task).
Run length does not explain this difference: several HCP tasks have shorter runs than W (176--316 against a median of 354 frames) and lower null values, and across the ten conditions the null median is not related to the number of frames (Spearman $-0.24$, $p=0.51$).
The higher floor is shared by both sleep-dataset conditions and therefore points to the dataset rather than to the wake state; candidate factors, not tested here, are its acquisition and sampling (TR $2.08$\,s, fitting lag of a single frame), preprocessing and parcel signal quality.
N3 passes the conservative test only because its real values are slightly larger.
With 15 subjects per state the test has limited power; W values of $\rho_{\mathrm{brk}}$ are therefore at the edge of what this dataset can resolve, and are best interpreted together with N3 and the HCP conditions rather than on their own.
Excluding the two W subjects with frequent global signal jumps (Supplementary Fig.~\ref{SI-fig:SM_neuro_stationarity}) does not change the result (denominator-matched AUC $0.67$, $p=0.07$).

This null tests the magnitude of the antisymmetric part, not its direction.
Whether the direction of a given edge is consistent across subjects is tested separately by sign-flip permutation (Methods).
The null is also a best case for the estimation: its synthetic data come from the model class assumed by the fit, whereas real BOLD contains measurement noise and dynamics the model does not capture, so the true noise floor may be higher than estimated here.

\subsubsection*{Does a global common mode set $\rho_{\mathrm{brk}}$?}
In the market data the global $\rho_{\mathrm{brk}}$ largely tracks how strongly all equities move together (Supplementary Fig.~\ref{SI-fig:SM_mark_crises}).
We applied the same test to the brain data, using the share of the variance carried by the first principal component (PC1) of each subject's parcel correlation matrix, which for BOLD signals is close to the global signal (Supplementary Fig.~\ref{SI-fig:SM_null_model}f--h).
The same relation is present: within every condition, subjects with stronger global co-movement have a lower $\rho_{\mathrm{brk}}$ (Spearman $-0.54$ to $-0.77$ across the eight HCP conditions, $-0.51$ in W and $-0.55$ in N3).
A common mode adds a symmetric component to the covariance, so the share of the violation that is directional shrinks.
In the brain, however, it explains only $23$--$59\%$ of the variance of $\rho_{\mathrm{brk}}$ across subjects ($22\%$ and $32\%$ in W and N3), against about $80\%$ across market windows, and the ordering of the conditions does not follow it (f): every task has a higher PC1 share than REST1 (median increase $0.06$--$0.095$), yet LANGUAGE has a higher $\rho_{\mathrm{brk}}$ and RELATIONAL and WM a much lower one.

To separate the task effect from the change in co-movement, we compared each subject's change of $\rho_{\mathrm{brk}}$ from REST1 with their change of PC1 share (g).
Within subjects the change of $\rho_{\mathrm{brk}}$ follows the change of PC1 with the same slope as across subjects ($-0.013$ to $-0.016$ per task, against $-0.015$), so the two can be compared at equal co-movement.
At equal PC1 share, RELATIONAL and WM remain clearly less directional than REST1 (median change $-2.3\times10^{-3}$ and $-1.9\times10^{-3}$, against $-3.5\times10^{-3}$ and $-3.2\times10^{-3}$ raw) and LANGUAGE more ($+2.5\times10^{-3}$ against $+1.6\times10^{-3}$).
The smaller decreases of the other tasks are accounted for by their stronger co-movement: MOTOR is reduced to $-0.5\times10^{-3}$, GAMBLING to $+0.2\times10^{-3}$ (not significant, $p=0.17$), and EMOTION and SOCIAL become slightly positive ($+0.8$ and $+0.7\times10^{-3}$).
The task-specific changes of directionality are therefore those of RELATIONAL, WM and LANGUAGE.
In the sleep data N3 has a lower PC1 share than W ($0.41$ against $0.53$) and a slightly higher $\rho_{\mathrm{brk}}$, the direction the common mode predicts (h).
Neither dataset was global-signal regressed (Secs.~\ref{SI-sec:SM_neuro_data} and~\ref{SI-sec:SM_sleep_data}), so the common mode is present in the fitted series.

\begin{table}[t]
\centering\sffamily\scriptsize
\setlength{\tabcolsep}{1.6pt}
\caption{\textbf{Null model, all conditions.}
Median $\rho_{\mathrm{brk}}$ of the real fits and of the null refits; one-sided Mann--Whitney $p$ (real $>$ null) and AUC for the raw and denominator-matched (dm) comparisons; paired: fraction of subjects whose real value exceeds their own denominator-matched null; sym: paired median ratio of null to real symmetric magnitude.
HCP: 100 subjects per condition, seeded random subset; W, N3: all 15 subjects.}
\label{SI-tab:SM_null}
\begin{tabular}{@{}lrcccccccc@{}}
\hline
 & $n$ & real & null & raw $p$ & AUC & dm $p$ & AUC & paired & sym \\
\hline
REST1 & 100 & 0.0102 & 0.0019 & $8.1\times10^{-33}$ & 0.99 & $6.9\times10^{-27}$ & 0.94 & 100\% & 1.45 \\
LANGUAGE & 100 & 0.0115 & 0.0030 & $1.1\times10^{-32}$ & 0.99 & $1.7\times10^{-28}$ & 0.95 & 97\% & 1.33 \\
RELATIONAL & 100 & 0.0063 & 0.0027 & $1.6\times10^{-19}$ & 0.87 & $3.3\times10^{-12}$ & 0.78 & 79\% & 1.31 \\
WM & 100 & 0.0069 & 0.0024 & $2.4\times10^{-26}$ & 0.93 & $5.2\times10^{-18}$ & 0.85 & 91\% & 1.41 \\
EMOTION & 100 & 0.0088 & 0.0039 & $9.2\times10^{-21}$ & 0.88 & $1.2\times10^{-14}$ & 0.81 & 83\% & 1.28 \\
GAMBLING & 100 & 0.0091 & 0.0032 & $1.1\times10^{-22}$ & 0.90 & $1.4\times10^{-16}$ & 0.83 & 93\% & 1.33 \\
MOTOR & 100 & 0.0086 & 0.0028 & $5.6\times10^{-25}$ & 0.92 & $2.1\times10^{-18}$ & 0.85 & 92\% & 1.36 \\
SOCIAL & 100 & 0.0091 & 0.0020 & $4.4\times10^{-32}$ & 0.98 & $1.1\times10^{-28}$ & 0.95 & 98\% & 1.34 \\
W & 15 & 0.0085 & 0.0045 & $0.008$ & 0.76 & $0.086$ & 0.65 & 80\% & 1.31 \\
N3 & 15 & 0.0104 & 0.0037 & $4.1\times10^{-5}$ & 0.92 & $8.1\times10^{-4}$ & 0.84 & 93\% & 1.43 \\
\hline

\end{tabular}
\end{table}

\subsubsection*{Methods: null model}
For each subject in the null sample, the fitted coupling matrix $\mathbf{C}_{\mathrm{eff}}$ was replaced by its symmetric part and used, together with the subject's fitted natural frequencies, bifurcation parameter and noise amplitude, to simulate the linearised Hopf model~\cite{Deco2017_SciRep_Hopf,PonceAlvarez2024_SciRep_LinearHopf} for the length of the subject's run, sampled exactly at the TR (discrete-time solution of the linear stochastic system); the simulated series were band-pass filtered and fitted exactly as the data (lag $\tau=3$\,TR in HCP and $1$\,TR in the sleep data, 10 random starts).
With symmetric coupling the antisymmetric part of the analytic IV--FDT is zero, so a nonzero value in the refit is estimation error.
For both real and null fits we computed $\rho_{\mathrm{brk}}$ from the global RMS of the antisymmetric and symmetric parts.
The denominator-matched null value of subject $s$ is $I^{\mathrm{RMS}}_{\mathrm{skew}}[\mathrm{null},s]/(I^{\mathrm{RMS}}_{\mathrm{skew}}[\mathrm{null},s]+I^{\mathrm{RMS}}_{\mathrm{sym}}[\mathrm{real},s])$.
Real and null distributions were compared with one-sided Mann--Whitney tests; AUC is the Mann--Whitney statistic divided by the product of the sample sizes.

\FloatBarrier
\subsection{Regional and network-level changes of the violation}
\label{SI-sec:SM_regional}

\begin{figure}[htb]
\centering
    \includegraphics[width=\textwidth]{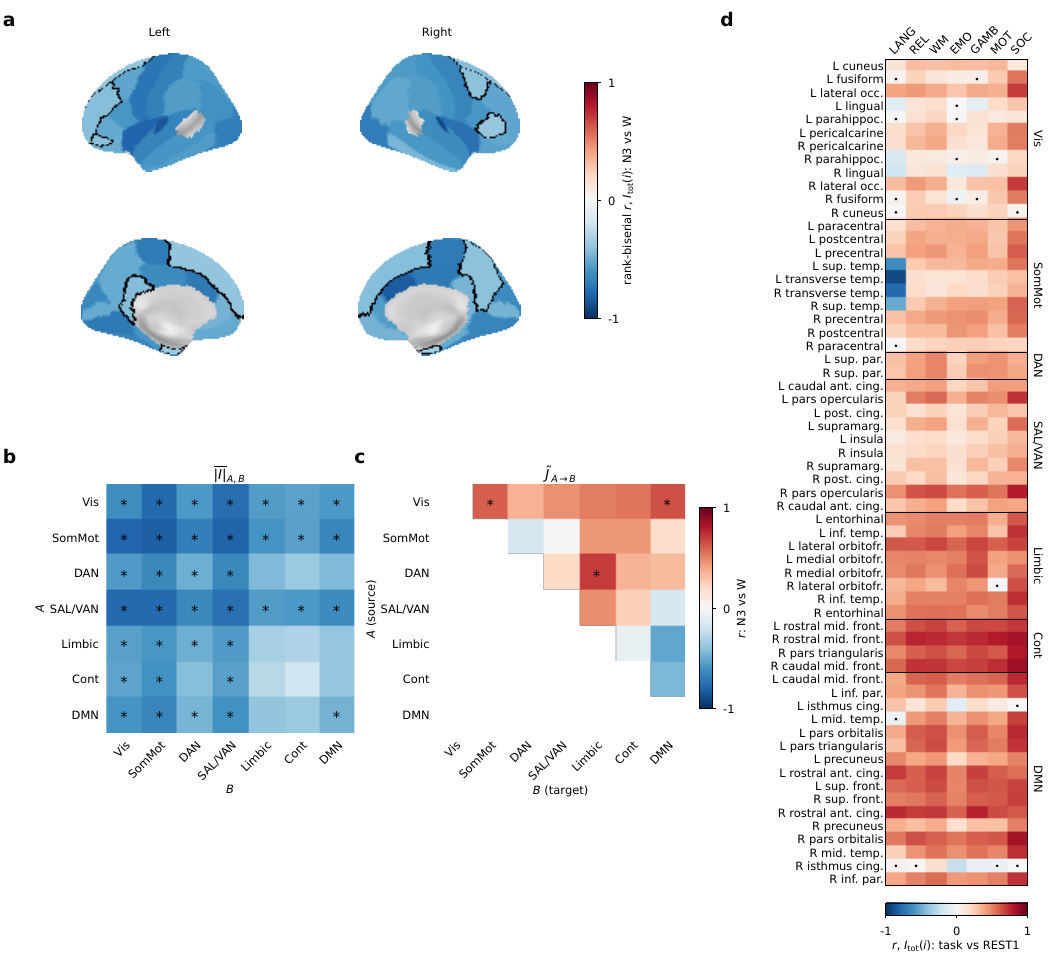}
    \caption{\textbf{Regional and network-level changes of the violation between wakefulness and N3 sleep and between rest and tasks.}
    \plSM{a}--\plSM{c}, Wakefulness (W) against N3 sleep~\cite{TagliazucchiLaufs2014_Neuron_SleepDrifts} ($N=15$ each; $\tau=1$~TR), Mann--Whitney tests on per-subject values, rank-biserial $r$ (positive: N3 $>$ W), Benjamini--Hochberg correction~\cite{BenjaminiHochberg1995_JRSSB_FDR} within each panel.
    \plSM{a}, Node total violation $I_{\mathrm{tot}}(i)$ of the 62 DK regions~\cite{Desikan2006_NeuroImage_DKAtlas}, lateral (top) and medial (bottom) views; black outlines: the 10 regions that do \emph{not} reach $p_{\mathrm{FDR}}<0.05$ (outlining the 52 that do would cover the map).
    \plSM{b}, Block magnitude $\overline{|I|}_{A,B}$, the mean of $|I^{(\mathrm{var})}_{\infty,ij}|$ over $i\in A$, $j\in B$, for the 49 ordered pairs of Yeo networks~\cite{Yeo2011_SevenNetworks} (row $A$, column $B$).
    \plSM{c}, Block flux $\tilde J_{A\to B}$ for the 21 network pairs (upper triangle; row: source, column: target).
    $^{*}$, $p_{\mathrm{FDR}}<0.05$.
    \plSM{d}, HCP~\cite{VanEssen2013_NeuroImage_HCP,Barch2013_NeuroImage_HCPTasks} ($N=968$; $\tau=3$~TR): $I_{\mathrm{tot}}(i)$ in each task against REST1, paired Wilcoxon tests, matched-pairs rank-biserial $r$ (positive: task $>$ REST1), regions grouped by Yeo network; dots: $p_{\mathrm{FDR}}\ge0.05$, correction across all $62\times7$ tests.
    Network labels: Vis, visual; SomMot, somatomotor; DAN, dorsal attention; SAL/VAN, salience/ventral attention; Limbic; Cont, control; DMN, default mode.
    Task labels as in Supplementary Fig.~\ref{SI-fig:SM_neuro_stationarity}.}
    \label{SI-fig:SM_regional}
\end{figure}

\subsubsection*{Where the violation changes between W and N3}
Fig.~2f shows that N3 lowers the node total violation $I_{\mathrm{tot}}(i)$ relative to W in every region, close to a uniform rescaling of a preserved spatial pattern.
Tested region by region, the decrease is significant in 52 of the 62 regions after correction for multiple comparisons (Supplementary Fig.~\ref{SI-fig:SM_regional}a).
Every region has $r<0$ (from $-0.89$ to $-0.34$, median $-0.56$), and no region increases.
The decrease is largest in somatomotor (median $r=-0.69$), salience/ventral-attention ($-0.67$) and visual cortex ($-0.65$), and smallest in control ($-0.42$), limbic ($-0.48$) and default-mode cortex ($-0.51$); the ten regions that do not survive the correction are all control, default-mode or limbic regions (prefrontal, precuneus, isthmus cingulate and entorhinal cortex).
The self term $I_{\mathrm{self}}(i)$ gives the same direction with fewer significant regions (23 of 62).

At the network level the magnitude of the violation follows the regions: 37 of the 49 network blocks are lower in N3 and none is higher, the strongest being those that involve somatomotor, salience/ventral-attention and visual networks ($r$ down to $-0.81$; Supplementary Fig.~\ref{SI-fig:SM_regional}b).
The directed flux changes much less.
Only 3 of the 21 network pairs differ after correction, Vis$\to$SomMot, Vis$\to$DMN and DAN$\to$Limbic, all with a larger flux in N3 (Supplementary Fig.~\ref{SI-fig:SM_regional}c); the first two agree with the visual network acting as a net source in N3 (Fig.~3d), but these differences are small in absolute terms and none survives the paired test below, so we treat them as indicative.

Deep sleep therefore lowers the violation in nearly the whole cortex, most in sensory, motor and salience cortex, while the directed flux between networks is largely preserved: the change between W and N3 is mainly one of magnitude, not of direction, in line with the unchanged directional index $\rho_{\mathrm{brk}}$ (Fig.~2c).

\subsubsection*{Rest against tasks}
With 968 subjects nearly every comparison is significant (414 of 434 region--task tests), so the effect sizes are the informative quantity (Supplementary Fig.~\ref{SI-fig:SM_regional}d).
The median regional $r$ ranges from $+0.28$ (LANGUAGE) to $+0.55$ (SOCIAL), the same order as the global total violation (Fig.~2a).
In every task the increase is largest in the control network (network median $r$ from $+0.55$ to $+0.82$), followed in most tasks by default-mode and limbic cortex, and smallest in visual cortex in six of the seven tasks ($+0.04$ to $+0.26$); the strongest single regions are rostral and caudal middle frontal and rostral anterior cingulate cortex ($r$ up to $+0.86$).
LANGUAGE is the only task in which some regions decrease: the superior and transverse temporal (auditory) cortex, down to $r=-0.90$.
The control network is therefore the part of the cortex whose violation depends most on engagement in a task, and, in the sleep data, among the least affected in N3.

\subsubsection*{Methods: regional statistics}
All quantities come from the per-subject fits of Figs.~2 and 3 (no refitting).
For each subject, $I_{\mathrm{tot}}(i)=[N^{-1}\sum_j(I^{(\mathrm{var})}_{\infty,ij})^2]^{1/2}$ and $I_{\mathrm{self}}(i)=I^{(\mathrm{var})}_{\infty,ii}$ (Methods); the block magnitude is the mean of $|I^{(\mathrm{var})}_{\infty,ij}|$ over the parcels of the two networks (49 ordered blocks, since $\mathbf I^{(\mathrm{var})}_\infty$ is not symmetric), and the block flux $\tilde J_{A\to B}$ is defined in the main-text Methods (21 pairs, antisymmetric).
W and N3 were compared with two-sided Mann--Whitney tests, as in Fig.~2, because the two stages contain different participants (inclusion requires at least 200 volumes in each stage); Benjamini--Hochberg correction was applied within each family (62 regions, 49 blocks, 21 fluxes).
As a check, the 12 participants present in both stages were compared with paired Wilcoxon tests: the direction is the same in all 62 regions ($r<0$), with 22 regions, 10 magnitude blocks and no flux pair significant after correction, as expected from the smaller sample.
HCP conditions were compared with paired Wilcoxon tests and matched-pairs rank-biserial correlations, with correction across all $62\times7$ region tests and, for the blocks, within each family across tasks.
The global medians reproduce those of Fig.~2a (W $0.488$, N3 $0.408$, REST1 $0.449$).
Per-region and per-block statistics are tabulated in the derived-data deposit (Data availability).

\FloatBarrier
\FloatBarrier
\subsection{Network-level magnitude of the IV--FDT}
\label{SI-sec:SM_page5}

\begin{figure}[htb]
\centering
    \includegraphics[width=\textwidth]{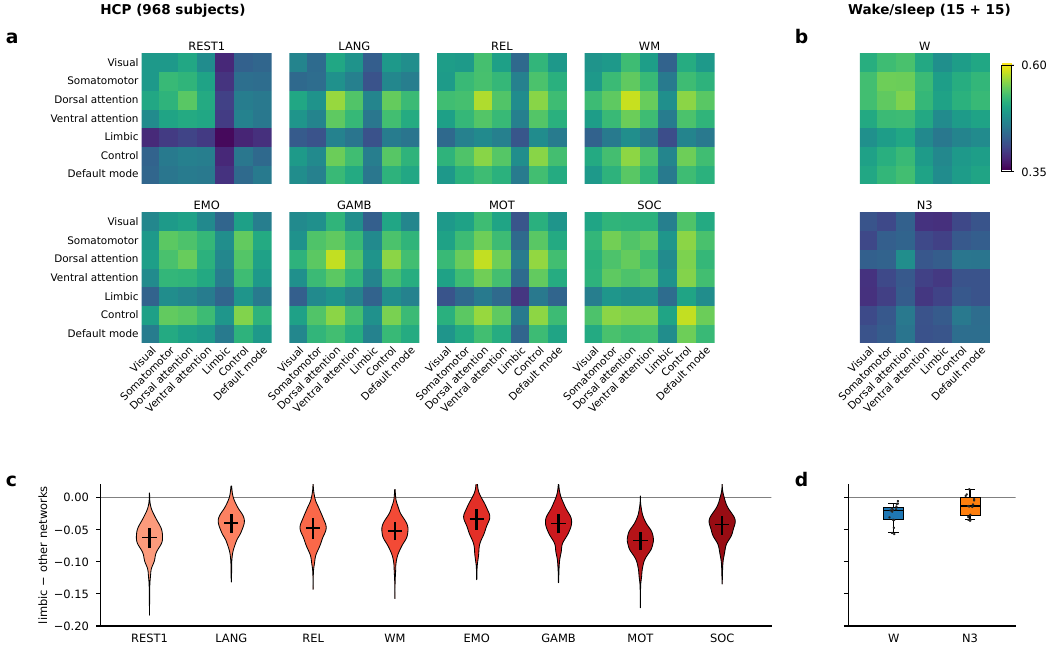}
    \caption{\textbf{Network-level magnitude of the IV--FDT.}
    Left, HCP (968 subjects); right, wake (W) and deep sleep (N3) (15 subjects each).
    \plSM{a},\plSM{b}, Magnitude of the variance-normalised IV--FDT between Yeo networks, $I^{\mathrm{mag}}_{A,B}$ (root mean square over the entries with row in network $A$ and column in network $B$), mean over subjects, common colour scale; ventral attention includes the salience network.
    \plSM{c},\plSM{d}, Per subject: limbic magnitude minus the mean of the other six networks (each network summarised by the mean of its between-network entries in its row and column); HCP: violins with interquartile range and median; W, N3: boxes (interquartile range, median, whiskers 5--95\%) and subjects.
    HCP abbreviations as in Supplementary Fig.~\ref{SI-fig:SM_neuro_stationarity}.}
    \label{SI-fig:SM_neuro_magnitude}
\end{figure}
\subsubsection*{Network-level magnitude}
Averaged within Yeo networks, the magnitude of the IV--FDT has a pattern that is largely shared across HCP conditions (Supplementary Fig.~\ref{SI-fig:SM_neuro_magnitude}a): over the 42 between-network entries, its correlation with the resting-state pattern is $0.52$--$0.83$.
This magnitude is dominated by the symmetric part of the IV--FDT, which behaves like a variance-normalised functional connectivity and, like functional connectivity, is shaped mainly by stable group and individual factors rather than by the task~\cite{Gratton2018_Neuron_StableFC}.
W has a pattern close to that of REST1 ($r=0.88$), whereas N3 has lower magnitudes overall and a different pattern ($r=0.28$), in line with the reduction of the IV--FDT magnitude in deep sleep reported in Fig.~2.

The most consistent feature of this pattern is the limbic network, whose magnitude is lower than that of the other six networks in every condition (Supplementary Fig.~\ref{SI-fig:SM_neuro_magnitude}c,d).
In HCP the median per-subject difference ranges from $-0.034$ (emotion) to $-0.068$ (motor), 95--100\% of the subjects show it, and it is significant in every condition (Wilcoxon signed-rank $p<10^{-150}$, rank-biserial correlation $\le-0.97$).
The same holds in W ($-0.021$, 15 of 15 subjects, $p=6\times10^{-5}$) and, more weakly, in N3 ($-0.014$, 11 of 15, $p=0.02$).
The eight limbic parcels (entorhinal, inferior temporal, and lateral and medial orbitofrontal cortex, both hemispheres) lie in regions known for low BOLD signal-to-noise ratio owing to magnetic-susceptibility artefacts, so this feature may reflect signal quality as much as dynamics, and we do not interpret it further.

\subsubsection*{Methods: network-level quantities}
Networks follow the Yeo 7-network assignment of the 62 DK62 parcels.
For a subject's variance-normalised IV--FDT $\mathbf I^{(\mathrm{var})}_\infty$, $I^{\mathrm{mag}}_{A,B}=\big[\langle (I^{(\mathrm{var})}_{\infty,ij})^2\rangle_{i\in A,\,j\in B}\big]^{1/2}$, over all entries of the block (for $A=B$ including the self terms $i=j$).
The networks contain 12 (V), 10 (SM), 2 (DA), 10 (VA), 8 (L), 4 (C) and 16 (D) parcels; entries involving the dorsal attention and control networks are therefore averages over few parcels.
For the limbic comparison, each network $n$ is summarised by the mean of $I^{\mathrm{mag}}_{n,m}$ and $I^{\mathrm{mag}}_{m,n}$ over $m\neq n$, and the limbic value minus the mean over the other six networks is tested across subjects with a Wilcoxon signed-rank test.

\FloatBarrier
\subsection{Influence and susceptibility, decoding of conditions, and analytic perturbability}
\label{SI-sec:SM_page6}

\begin{figure}[htb]
\centering
    \includegraphics[width=\textwidth]{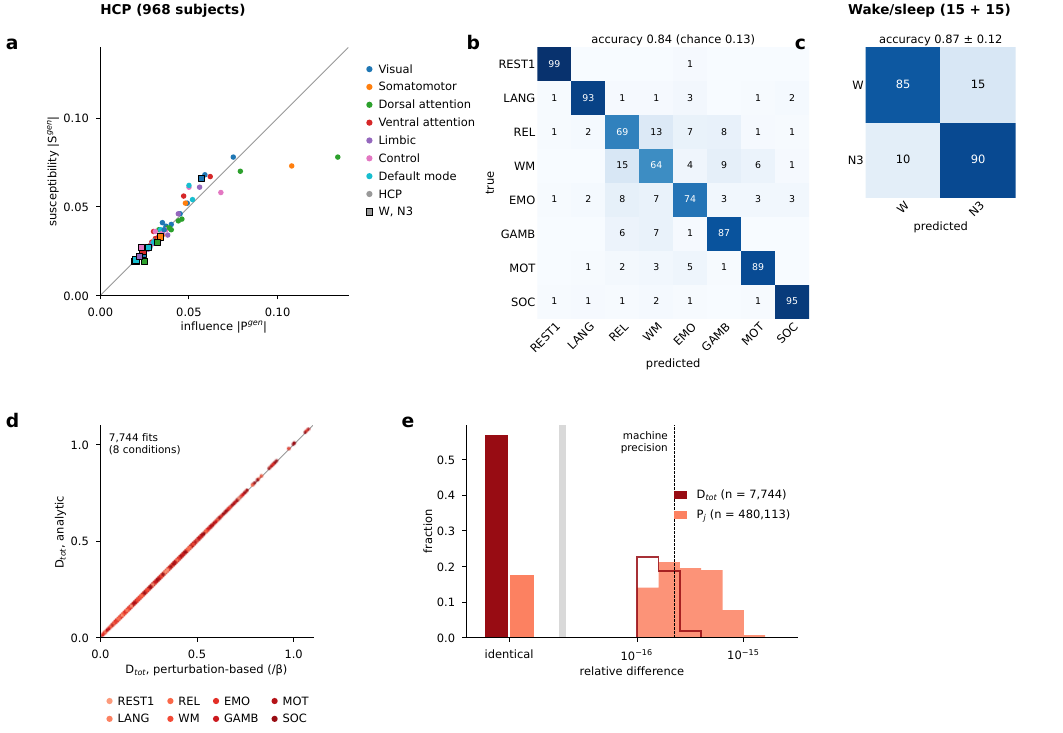}
    \caption{\textbf{Influence and susceptibility, decoding of conditions, and analytic perturbability.}
    \plSM{a}, Influence $|P^{\mathrm{gen}}|$ against susceptibility $|S^{\mathrm{gen}}|$, network medians per condition (circles: HCP, 56 network--condition cells; squares: W and N3, 14 cells; colour: network); line: identity.
    \plSM{b}, Decoding of the eight HCP conditions from network-level IV--FDT features on 194 held-out subjects (percent of each true condition; chance 12.5\%).
    \plSM{c}, Decoding of W against N3 (repeated five-fold cross-validation, mean $\pm$ s.d.\ over 100 folds).
    \plSM{d}, Perturbability $D_{\mathrm{tot}}$ computed in closed form from the fitted model against the perturbation-based construction of Deco et al.~\cite{Deco2023_PRE_FDT} divided by $\beta=2/\sigma^2$, one point per HCP subject and condition (colour: condition, as in Fig.~2); line: identity.
    \plSM{e}, Relative difference between the two constructions for $D_{\mathrm{tot}}$ and for the node values $P_j$: fraction of values that are identical in floating point and distribution of the remaining differences (dark red: $D_{\mathrm{tot}}$; light red: $P_j$); dashed line: double-precision machine epsilon ($2.2\times10^{-16}$).
    HCP abbreviations as in Supplementary Fig.~\ref{SI-fig:SM_neuro_stationarity}.}
    \label{SI-fig:SM_neuro_response}
\end{figure}
\subsubsection*{Influence and susceptibility}
The influence of a node, $P^{\mathrm{gen}}_j$, sums the response of all nodes to a perturbation of node $j$, and its susceptibility, $S^{\mathrm{gen}}_i$, sums the response of node $i$ to perturbations of all nodes (Methods).
Their magnitudes are strongly correlated across networks and conditions (Supplementary Fig.~\ref{SI-fig:SM_neuro_response}a; $r=0.88$ over the 56 HCP cells and $0.98$ over the 14 sleep cells): networks that are strongly coupled score high on both.
The clearest departures, with influence well above susceptibility, are the dorsal attention network in the social task and the somatomotor network at rest.
The magnitudes therefore do not by themselves separate drivers from receivers; the direction of the net flow between networks is given by the steady-state probability current $\tilde{\mathbf{J}}_{ss}$ (Fig.~3).

The perturbability that Deco et al.~\cite{Deco2023_PRE_FDT} obtained by numerically perturbing the model follows here in closed form from the fitted parameters (Section on the analytic reconstruction).
The two constructions agree to floating-point precision for every subject and condition (Supplementary Fig.~\ref{SI-fig:SM_neuro_response}d,e): the largest relative difference is $6\times10^{-16}$ for the global $D_{\mathrm{tot}}$ ($n=7{,}744$; 57\% of the values identical) and $2\times10^{-15}$ for the node values $P_j$ ($n=480{,}113$; 18\% identical), i.e.\ rounding error, as expected from their algebraic equivalence: perturbability maps can be obtained from spontaneous fluctuations without simulating or applying perturbations.

\subsubsection*{Decoding conditions}
As a check that the IV--FDT carries condition-specific information, we decoded the condition from 70 network-level features of each subject's IV--FDT: the seven within-network and 42 between-network magnitudes and the 21 independent between-network entries of its antisymmetric part.
In HCP, after removing each subject's mean over conditions, a logistic-regression classifier trained on 774 subjects identifies the condition of the 194 held-out subjects with accuracy $0.84$ (chance $0.125$; Supplementary Fig.~\ref{SI-fig:SM_neuro_response}b).
Rest, social and language are recognised in 93--99\% of cases, and the most frequent confusions are between working memory and the relational task (13--15\%).
W and N3 are separated with accuracy $0.87\pm0.12$ (Supplementary Fig.~\ref{SI-fig:SM_neuro_response}c; permutation $p=0.001$).
Twelve subjects were scanned in both states; folds that keep the two scans of each of them together give $0.84\pm0.17$ (permutation $p=0.001$), so the separation does not rely on subject identity.
This decoding confirms that the IV--FDT differs systematically between conditions; a systematic study of classification is beyond the scope of this work.

\subsubsection*{Methods: influence and susceptibility}
Influence and susceptibility are the column- and row-sum ratios $P^{\mathrm{gen}}_j=\sum_i I_{\infty,ij}/\sum_i\chi_{ij}$ and $S^{\mathrm{gen}}_i=\sum_j I_{\infty,ij}/\sum_j\chi_{ij}$, with $\bm\chi_\infty=\bm\Gamma^{-1}$, summarised by the median over each network's parcels and then over subjects.

\FloatBarrier
\subsection{Directed between-network flux in the other six HCP tasks}
\label{SI-sec:SM_page7}

\begin{figure}[htb]
\centering
    \includegraphics[width=\textwidth]{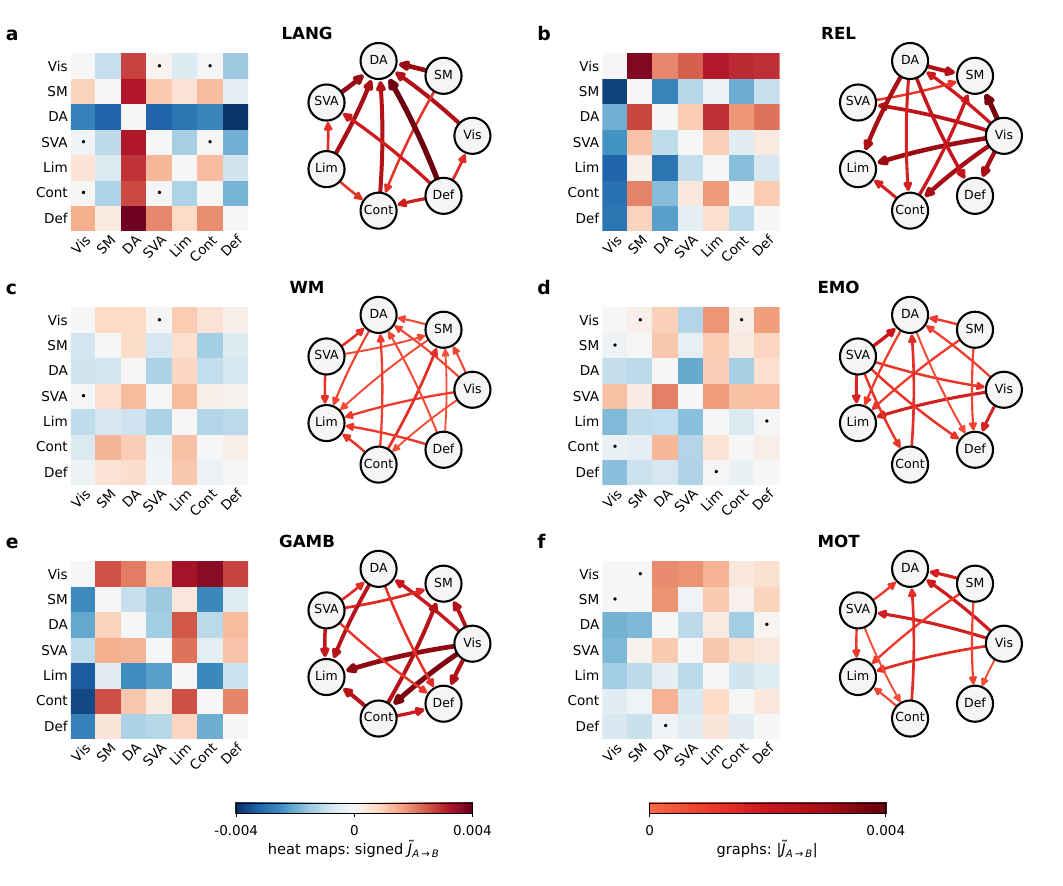}
    \caption{\textbf{Directed between-network flux in the other six HCP tasks.}
    As Fig.~3a,b, for the language (\plSM{a}), relational (\plSM{b}), working memory (\plSM{c}), emotion (\plSM{d}), gambling (\plSM{e}) and motor (\plSM{f}) tasks ($N=968$).
    Left, net directional block flux $\tilde J_{A\to B}$: the $z$-scored steady-state probability current $\tilde{\mathbf J}_{ss}$, computed per subject on the 62-parcel matrix, coarse-grained to the seven Yeo networks and aggregated as the median over subjects (row $A$, column $B$; positive: $A$ is the net driver of $B$); dots: pairs not significant in the sign-flip permutation test ($p\ge0.05$, $10^4$ permutations).
    Right, the same values as directed graphs: arrowhead gives the drive direction, edge width and colour $|\tilde J_{A\to B}|$; no significance mask; edges below 30\% of each panel's maximum are hidden, as in Fig.~3.
    All six tasks share one colour scale (bottom); in Fig.~3 the scale is shared within each dataset.
    Network labels (heatmap axes and graph nodes) as in Fig.~3.}
    \label{SI-fig:SM_neuro_J_flux_tasks}
\end{figure}
\begin{table}[b]
\centering\sffamily\scriptsize
\caption{\textbf{Strongest significant network pairs per condition.}
The five network pairs with the largest $|\tilde J_{A\to B}|$ (subject median, in units of $10^{-3}$) among those significant in the sign-flip permutation test ($p<0.05$, $10^4$ permutations; for $N=968$ the smallest attainable $p$ is $1/(10^4+1)$), with the number of significant pairs out of 21 and the range of $p$ of the five listed pairs.
Arrow: direction of the net drive.
Node labels as in Fig.~3.}
\label{SI-tab:SM_top_pairs}
\begin{tabular}{@{}llll@{}}
\hline
Condition & sig. & Five strongest significant pairs, $A\to B$ ($|\tilde J_{A\to B}|\times10^{3}$) & $p$ \\
\hline
REST1 & 21 & SM$\to$SVA (6.2), SM$\to$Vis (4.5), SM$\to$Def (4.5), SM$\to$Cont (4.4), SM$\to$DA (4.1) & $10^{-4}$ (floor) \\
Language & 18 & Def$\to$DA (3.9), SM$\to$DA (3.2), SVA$\to$DA (3.2), Lim$\to$DA (2.9), Vis$\to$DA (2.7) & $10^{-4}$ (floor) \\
Relational & 21 & Vis$\to$SM (3.7), Vis$\to$Lim (3.2), Vis$\to$Cont (3.0), DA$\to$Lim (2.9), Vis$\to$Def (2.9) & $10^{-4}$ (floor) \\
Working memory & 20 & Cont$\to$SM (1.4), SVA$\to$DA (1.3), SVA$\to$Lim (1.3), Cont$\to$Lim (1.2), Def$\to$Lim (1.1) & $10^{-4}$ (floor) \\
Emotion & 18 & SVA$\to$DA (2.0), Vis$\to$Lim (1.8), Vis$\to$Def (1.7), SVA$\to$Lim (1.7), Cont$\to$DA (1.3) & $10^{-4}$ (floor) \\
Gambling & 21 & Vis$\to$Cont (3.6), Vis$\to$Lim (3.3), Vis$\to$Def (2.7), Cont$\to$Lim (2.6), Cont$\to$SM (2.6) & $10^{-4}$ (floor) \\
Motor & 19 & Vis$\to$DA (1.9), SM$\to$DA (1.8), Vis$\to$SVA (1.8), Vis$\to$Lim (1.4), Cont$\to$DA (1.4) & $10^{-4}$ (floor) \\
Social & 19 & DA$\to$SM (8.3), DA$\to$Def (7.1), DA$\to$Lim (7.1), DA$\to$Vis (6.9), DA$\to$SVA (6.3) & $10^{-4}$ (floor) \\
W & 8 & SM$\to$DA (3.2), Cont$\to$DA (2.7), Vis$\to$DA (1.8), SVA$\to$DA (1.4), Cont$\to$Lim (1.4) & 0.0054--0.0403 \\
N3 & 8 & Vis$\to$Lim (5.6), Vis$\to$DA (5.1), Vis$\to$Def (5.0), Vis$\to$SVA (3.9), SM$\to$Lim (3.3) & 0.0069--0.0396 \\
\hline

\end{tabular}
\end{table}

\subsubsection*{Directed flux in the remaining HCP tasks}
Most of the six HCP tasks not shown in Fig.~3 have the same hub structure, with one network occupying a whole row or column of the median flux map (Supplementary Fig.~\ref{SI-fig:SM_neuro_J_flux_tasks}); the emotion map is the least concentrated.
The visual network is the main net driver in the relational, gambling and motor tasks (largest row sums of the median map, $+0.017$, $+0.015$ and $+0.006$); in the language task the dorsal attention network is the main net receiver ($-0.019$); the emotion task has a weaker salience/ventral-attention driver ($+0.008$); and in the working-memory task the limbic network is the main net receiver ($-0.006$), although this task has the weakest flux of all conditions (largest $|\tilde J_{A\to B}|=0.0014$, against $0.0036$--$0.0039$ in the language, relational and gambling tasks).
With $N=968$, 18--21 of the 21 network pairs are significant in every task.

Supplementary Table~\ref{SI-tab:SM_top_pairs} lists, for all ten conditions, the five strongest significant pairs, and shows that the hubs are carried by the strongest edges and not only by the row sums: all five leave the somatomotor network at rest (REST1) and the dorsal attention network in the social task; all five enter the dorsal attention network in the language task, and four of five in W; and four of five leave the visual network in N3 and in the relational task.
In W and N3 eight of the 21 pairs are significant, with $p=0.005$--$0.04$ for the listed pairs.

The interpretation given for the SOCIAL task in the main text applies here as well.
All six tasks alternate stimulus blocks with rest or control blocks (visual stimuli in five of them, auditory stories and arithmetic in the language task)~\cite{Barch2013_NeuroImage_HCPTasks}, and the linear Hopf model has no input term, so stimulus-locked activity is absorbed into the fitted frequencies and couplings; a visual or attention hub in a task condition is therefore more likely to reflect the task design than an intrinsic property of the network.
The task maps are reported for completeness and should be read as descriptive.

\subsubsection*{Relation to previous work}
\begin{figure}[htb]
\centering
    \includegraphics[width=\textwidth]{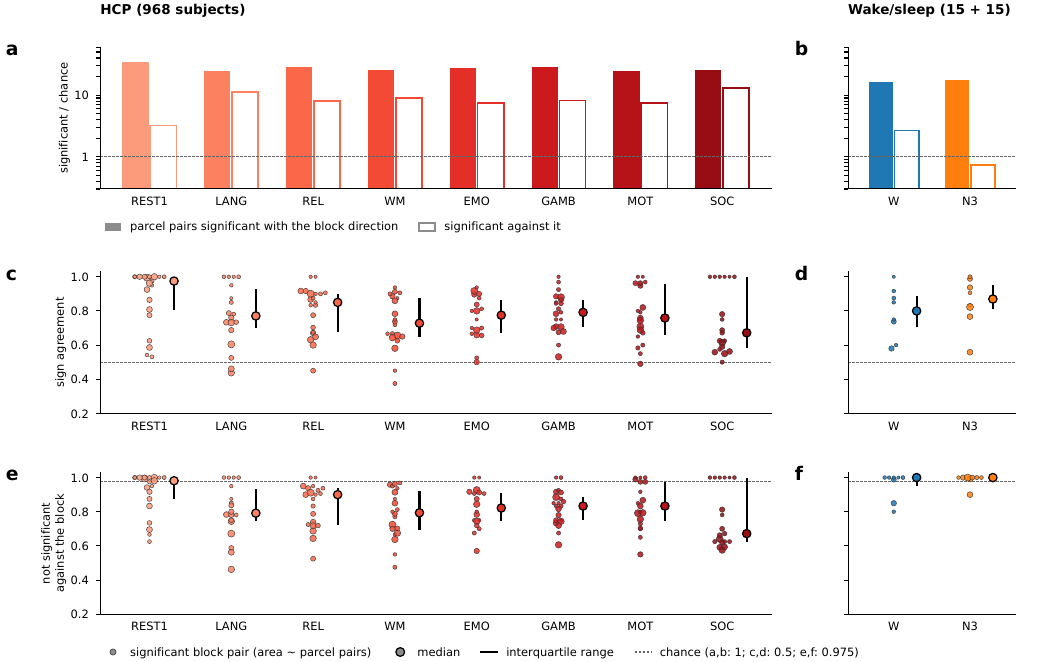}
    \caption{\textbf{Parcel-level consistency of the directed block flux.}
    For every pair of Yeo networks whose block flux $\tilde J_{A\to B}$ is significant (Fig.~3, Supplementary Fig.~\ref{SI-fig:SM_neuro_J_flux_tasks}), the same sign-flip permutation test was repeated on each of the parcel pairs that make up the block.
    Left, HCP (968 subjects); right, wake (W) and deep sleep (N3) (15 subjects each).
    \plSM{a},\plSM{b}, All parcel pairs of the significant network pairs of a condition, pooled: fraction significant ($p<0.05$, uncorrected) in the direction of the block (filled) and against it (open), divided by the chance level 0.025 (log scale; dashed line: chance).
    \plSM{c},\plSM{d}, Sign agreement of each significant network pair, the fraction of its parcel pairs whose median flux has the sign of the block (chance 0.5).
    \plSM{e},\plSM{f}, Fraction of the parcel pairs of each significant network pair that are not significant against the block (chance 0.975).
    In \plSM{c}--\plSM{f} small dots are the significant network pairs (area proportional to their number of parcel pairs), the large dot is the median and the bar the interquartile range.
    HCP abbreviations as in Supplementary Fig.~\ref{SI-fig:SM_neuro_stationarity}.}
    \label{SI-fig:SM_neuro_flux_parcels}
\end{figure}

The block flux is the steady-state probability current of a fitted linear model, not a measure of propagation delays, so a direct quantitative comparison with lag- or wave-based analyses of the BOLD signal is not possible; the direction of the dominant drives can nevertheless be compared.
At rest, infra-slow BOLD activity travels as waves along the cortical hierarchy, and waves moving from sensory and motor cortex towards the default mode network are about twice as frequent as those moving the other way~\cite{Gu2021_CerebCortex_Waves}, in line with arousal-related global waves that organise spontaneous BOLD fluctuations ~\cite{Raut2021_SciAdv_GlobalWaves}.
This bottom-up predominance agrees with the somatomotor network acting as the main net driver of the other networks in REST1 (Fig.~3a; Supplementary Table~\ref{SI-tab:SM_top_pairs}).
In slow-wave sleep, propagation between networks is reorganised and the visual network, which lags the rest of cortex during wakefulness, becomes early with respect to it ~\cite{Mitra2015_eLife_SleepPropagation}, and lower arousal shifts propagation further towards the bottom-up direction~\cite{Gu2021_CerebCortex_Waves}.
This matches the visual drive in N3 (Fig.~3d), which the decomposition traces to a steeper gradient of intrinsic frequencies (Fig.~3; Supplementary Fig.~\ref{SI-fig:SM_neuro_flux_parcels}), offering a mechanistic reading of the earlier observation in terms of the fitted model.
For task conditions, models that include an explicit stimulus input attribute most of the change from rest to a stimulus-driven state to local, input-related activity rather than to coupling (movie viewing~\cite{Gilson2018_NeuroImage_MovieEC}).
The linearised Hopf model used here has no input term, which is why we read the task hubs as partly reflecting the stimulus design.

\FloatBarrier
\subsection{Parcel-level consistency of the directed block flux}
\label{SI-sec:SM_page8}

\subsubsection*{Is the block flux carried by most parcel pairs?}
The directed flux of Fig.~3 and Supplementary Fig.~\ref{SI-fig:SM_neuro_J_flux_tasks} is tested at the level of Yeo networks, after averaging the current over the parcel pairs of each block.
A significant block can therefore reflect a current shared by most of its parcel pairs or a few strong pairs that dominate the average.
To distinguish the two, the sign-flip test was repeated for each of the 1891 parcel pairs, and for every significant block we counted how many of its parcel pairs agree with the block direction (Supplementary Fig.~\ref{SI-fig:SM_neuro_flux_parcels}).

At rest the block flux is a widespread current.
In REST1, 85\% of the parcel pairs of the significant blocks are significant in the block direction, 34 times the chance level, and 8\% against it, about three times chance (Supplementary Fig.~\ref{SI-fig:SM_neuro_flux_parcels}a); the median significant block has 97.5\% of its parcel pairs with the same sign (c), and the fraction not significant against the block sits at the chance level (e).
The blocks leaving the somatomotor network, which carry the REST1 hub, are the most homogeneous (92--100\% sign agreement).
In the tasks the block flux is a net effect of more mixed parcel-level currents: 62--72\% of the parcel pairs are significant in the block direction (25--29 times chance), but 19--32\% significantly against it (7--13 times chance), the median sign agreement is 0.67--0.85 and the fraction not significant against the block falls well below chance (e).
The social task, whose dorsal-attention hub dominates the block map, is the most heterogeneous (sign agreement 0.67, 32\% of the parcel pairs significantly opposite), so its hub summarises a majority direction rather than a uniform drive.
In four tasks one or two significant blocks have a sign agreement below one half (language and working memory 2, relational and motor 1), and such blocks should not be read as coherent network-to-network currents.

In the sleep data parcel pairs significant in the block direction are 16 (W) and 18 (N3) times more frequent than chance, whereas those significant against it are close to chance (2.7 times in W, below chance in N3; b); the median sign agreement is 0.80 (W) and 0.87 (N3), no significant block falls below one half (d), and the fraction not significant against the block is at the chance level (f).
With 15 subjects the parcel-level tests have little power after correction for the 1891 comparisons (no parcel pair survives in N3), so the uncorrected fractions carry the information here; they show that the sleep block flux, although significant for only 8 of 21 network pairs, is consistently oriented at the parcel level.

\subsubsection*{Methods: parcel-level consistency}
For each subject the $z$-scored steady-state current $\tilde{\mathbf J}_{ss}$ is computed on the 62 parcels as in the main analysis, and the sign-flip permutation test of the block flux ($10^4$ permutations of the subjects' signs, statistic: the median over subjects) is applied to each of the 1891 parcel pairs of the upper triangle (the test is antisymmetric, so each pair is tested once).
The $p$-values are corrected with the Benjamini--Hochberg procedure~\cite{BenjaminiHochberg1995_JRSSB_FDR} across the parcel pairs of each condition.
For a significant block $A\to B$, the parcel pairs $(i\in A, j\in B)$ are oriented so that the block median is positive, and we report the fraction with positive median (sign agreement) and the fractions with $p<0.05$ and positive or negative median.
Blocks contain between 8 and 192 parcel pairs, because Yeo networks contain between 2 and 16 DK62 parcels.

\FloatBarrier
\subsection{Sources of the directed flux}
\label{SI-sec:SM_flux_sources}

In every fit the bifurcation parameter $a=-0.02$ and the noise amplitude $\sigma=0.05$ are the same for all nodes (Sec.~\ref{SI-sec:SM_neuro_fitting}), and the drift has diagonal blocks $\Diag(\bm a-g\bm s)+g\mathbf C$ and off-diagonal blocks $\mp\Diag(\bm\omega)$ (Sec.~\ref{SI-sec:SM_lin_hopf}).
The current $\tilde{\mathbf J}_{ss}$ can therefore be non-zero for only two reasons: asymmetry of the effective connectivity, $C_{ij}\neq C_{ji}$, or differences between the intrinsic frequencies $\omega_i$, which make coupled oscillators exchange rotational currents.
Replacing $\mathbf C$ by $(\mathbf C+\mathbf C^\top)/2$ and every $\omega_i$ by the subject's median frequency gives $|\tilde J|\approx10^{-17}$, i.e.\ detailed balance.

To see which source shapes each panel of Fig.~3, we recomputed $\tilde{\mathbf J}_{ss}$ per subject from the fitted parameters with one source switched off --- symmetric $\mathbf C$ (only frequency differences left), or uniform $\omega$ (only connectivity asymmetry left) --- and reduced it to Yeo7 blocks and subject medians exactly as in Fig.~3 (300 randomly drawn HCP subjects per condition and all 15 W and N3 subjects; no refitting).
Supplementary Table~\ref{SI-tab:SM_flux_sources} gives the correlation of each partial pattern with the full one over the 21 network pairs.
Connectivity asymmetry shapes REST1 and W, frequency differences shape N3, and SOCIAL needs both.
The frequency part runs from faster to slower networks: the correlation between a network's out-flux in the symmetric-$\mathbf C$ version and its peak frequency is $0.80$ (REST1), $1.00$ (SOCIAL), $0.84$ (W) and $0.93$ (N3).
In N3 the network frequencies spread over $0.014$--$0.024$~Hz, with the visual network the fastest ($0.0238$~Hz) and the limbic network the slowest ($0.0139$~Hz), whereas the range is narrower at rest and in W; this part is the most stable across states (REST1--N3 $r=0.81$, W--N3 $r=0.73$).
The connectivity-asymmetry part, by contrast, correlates at $r=0.82$ between W and N3, recorded in the same study, but only at $r=0.09$ between W and REST1.

The W and N3 patterns are reliable despite $N=15$.
Splitting the subjects at random into halves of 7 and 8 (1000 splits) gives a split-half correlation of the median block patterns of $0.74$ (W) and $0.80$ (N3), i.e.\ a full-sample reliability of $0.85$ and $0.89$ (Spearman--Brown); REST1 subsampled to 15 subjects gives the same split-half correlation ($0.80$, 150 subjects drawn).
In 2000 bootstrap resamples the hub is preserved in 78\% (W, DorsAttn as sink) and 87\% (N3, Vis as driver) of the resamples, and 13 of the 21 pairs keep their sign in at least 95\% of them.
The low correlation between REST1 and W is therefore not small-sample noise; whether it reflects the brain state or the acquisitions cannot be decided from these two datasets.

\begin{table}[h]
\centering\small
\caption{\textbf{Sources of the directed block flux.}
Correlation, over the 21 network pairs, between the subject-median block flux $\tilde J_{A\to B}$ recomputed with one source switched off and the full pattern of Fig.~3.}
\label{SI-tab:SM_flux_sources}
\begin{tabular}{lccl}
\hline
Condition & symmetric $\mathbf C$ ($\omega$ only) & uniform $\omega$ ($\mathbf C$ asymmetry only) & main source\\
\hline
REST1  & 0.23 & 0.98 & $\mathbf C$ asymmetry\\
W      & 0.28 & 0.95 & $\mathbf C$ asymmetry\\
SOCIAL & 0.85 & 0.92 & both\\
N3     & 0.87 & 0.45 & frequency differences\\
\hline
\end{tabular}
\end{table}

\FloatBarrier
\section{Equity markets: data and model fitting}
\label{SI-sec:SM_mark}

\subsection{Data}
\label{SI-sec:SM_mark_data}

We analyse daily log returns of two 22-equity NYSE panels with two stocks per GICS sector~\cite{MSCI_GICS}.
The 1985 panel (AEP, AXP, BA, CMCSA, CNP, CVX, DD, DIS, F, FRT, HPQ, IBM, IP, JNJ, KO, MCD, MMM, MO, MRK, WFC, WY and XOM) covers 1985-01 to 2026-08 and is used for all main-text market results (Figs.~4 and~5).
The 2015 panel (GOOGL, META, AMZN, MCD, PG, KO, XOM, CVX, JPM, BAC, UNH, JNJ, GE, CAT, AAPL, MSFT, SHW, LIN, PLD, AMT, NEE and DUK) covers 2015-01 to 2026-08 and is used as a composition check for the two episodes it contains (Supplementary Fig.~\ref{SI-fig:SM_mark_crises_2015}).
Prices are adjusted daily closes (dividends and splits incorporated by the provider) downloaded from Yahoo Finance with the \texttt{yfinance} Python package; the cached data used here were last refreshed on 2026-08-26 (1985 panel) and 2026-08-27 (2015 panel), with observations up to 2026-08-26 for both, as read from the cache files' modification times and last trading dates (the pipeline keeps no separate download log).
Sector labels are the GICS sectors at the download date.
Recession dates are those of the NBER business-cycle chronology~\cite{NBER_BusinessCycleDates}.

\subsection{Preprocessing and parameter fitting}
\label{SI-sec:SM_mark_fitting}

Returns are filtered by a single global, one-way (causal) fourth-order Butterworth band-pass over $1/252$--$1/5$ cycles per trading day, without detrending; the filter's documented burn-in is about 756 trading days (three periods of the slowest component).
OU parameters are then estimated in 12-month windows advanced by one month (489 windows for the 1985 panel, 129 for the 2015 panel) with the conditional maximum-likelihood estimator of Sec.~\ref{SI-sec:SM_ou_estimators}, refined by gradient descent with multistart (Sec.~\ref{SI-sec:SM_ou_config}), and $\bm{\mathcal V}_\infty$ is obtained from the Lyapunov equation.
Each window value is plotted at the end date of its window.
Financial returns are heavy-tailed and volatility-clustered, so the Gaussian OU description is a coarse-grained second-order model of each window rather than a full distributional model; consecutive windows share eleven of their twelve months and are not independent.
Unlike the brain data, the market metrics ($I_{\mathrm{self}}$, $I^{\mathrm{RMS}}_{\mathrm{tot}}$, $\rho_{\mathrm{brk}}$ and the components in Supplementary Figs.~\ref{SI-fig:SM_mark_crises}--\ref{SI-fig:SM_mark_nodes}) are computed on $\mathbf{I}_\infty$ itself, without variance normalisation: all variables are daily log returns, with common units and comparable scales, and comparisons are made between windows of the same panel, so their absolute values (e.g.\ the record median $2.9\times10^{-5}$ of $I^{\mathrm{RMS}}_{\mathrm{tot}}$) are not comparable with the dimensionless brain values.

\FloatBarrier
\section{Equity markets: supplementary results}
\label{SI-sec:SM_mark_results}

\subsection{Stationarity of the market window series}
\label{SI-sec:SM_page9}

\begin{figure}[htb]
\centering
    \includegraphics[width=\textwidth]{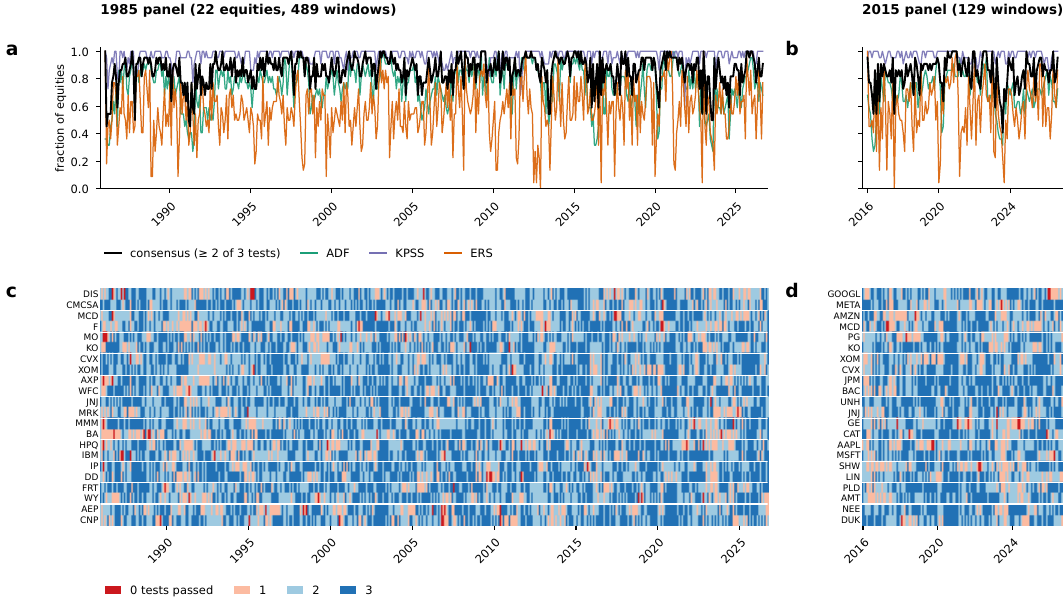}
    \caption{\textbf{Stationarity of the market window series.}
    Left, 1985 panel (22 NYSE equities, 489 windows; the panel of Figs.~4 and 5); right, 2015 panel (22 equities, 129 windows; composition check).
    Each 12-month window (1-month step) of filtered daily log-returns is tested per equity at $\alpha=0.05$; values are plotted at the window end.
    Augmented Dickey--Fuller (ADF)~\cite{DickeyFuller1979_JASA_ADF} and DF-GLS (ERS)~\cite{ElliottRothenbergStock1996_Econometrica_ERS}: null of a unit root, passed if rejected; KPSS~\cite{Kwiatkowski1992_JEconom_KPSS}: null of stationarity, passed if not rejected.
    \plSM{a},\plSM{b}, Fraction of the 22 equities that pass each test, and that are stationary by consensus (at least two of the three tests pass; black).
    \plSM{c},\plSM{d}, Number of tests passed by each equity in each window.
    Equities in GICS sector order, two per sector (white lines separate sectors): 1985 panel, communication services DIS, CMCSA; consumer discretionary MCD, F; consumer staples MO, KO; energy CVX, XOM; financials AXP, WFC; health care JNJ, MRK; industrials MMM, BA; information technology HPQ, IBM; materials IP, DD; real estate FRT, WY; utilities AEP, CNP. 2015 panel, in the same sector order: GOOGL, META; AMZN, MCD; PG, KO; XOM, CVX; JPM, BAC; UNH, JNJ; GE, CAT; AAPL, MSFT; SHW, LIN; PLD, AMT; NEE, DUK.}
    \label{SI-fig:SM_mark_stationarity}
\end{figure}
\subsubsection*{Stationarity of the market windows}
The IV--FDT quantities are defined for a stationary process, so each window must be close to stationary for its fitted $\bm{\Gamma}$ and $\mathbf{Q}$ to be meaningful.
Log-returns are the standard near-stationary transform of prices, and each window is short (about 250 trading days), so slow changes in volatility are limited to what one year contains.
We test every equity in every window, on the same filtered series that are fitted, with three tests that differ in their null hypothesis and power (Supplementary Fig.~\ref{SI-fig:SM_mark_stationarity}).
A unit-root test (ADF, ERS) asks whether the data are strong enough to reject non-stationarity; KPSS asks whether they are strong enough to reject stationarity.
Using both kinds guards against declaring a series stationary only because a test has little power.

KPSS accepts stationarity for $97\%$ of equity-windows in both panels.
The two unit-root tests reject the unit root less often: ADF in $75\%$ (1985 panel) and $71\%$ (2015 panel) of equity-windows, and ERS in $57\%$ and $59\%$ (Supplementary Fig.~\ref{SI-fig:SM_mark_stationarity}a,b).
This disagreement is expected for these series.
The returns are low-pass filtered before the fit (cutoff 5 days, Methods below), which makes consecutive values strongly correlated, and unit-root tests lose power on short, strongly autocorrelated series even when they are stationary.
ERS, designed to be more powerful than ADF for series near a unit root, is here the strictest of the three.

By the consensus rule, the median window has $86\%$ of its equities stationary in both panels (19 of 22), and no window falls below $45\%$ (1985) or $41\%$ (2015).
All three tests pass in $44\%$ and $43\%$ of equity-windows, and none passes in fewer than $1\%$ (Supplementary Fig.~\ref{SI-fig:SM_mark_stationarity}c,d).
Failures are spread over equities and time rather than concentrated in one equity or one period: every equity is stationary by consensus in $80$--$92\%$ of its windows in the 1985 panel and in $70$--$95\%$ in the 2015 panel.
The windows that contain the crises of Figs.~4 and 5 are, if anything, more stationary than the median window (median consensus $0.89$--$0.96$ in the 1985 panel), and the $10\%$ least stationary windows are spread over the whole period.
The crisis signals of the main text are therefore not produced by windows that fail the stationarity requirement.
The 2015 panel, in which 17 of the 22 equities differ, gives the same picture.

\subsubsection*{Methods: market preprocessing and stationarity tests}
Prices are daily adjusted closes from Yahoo Finance (\texttt{yfinance}); the series are log-returns, demeaned and low-pass filtered with a causal (one-way) fourth-order Butterworth filter with cutoff $1/5$\,day$^{-1}$, applied once to the full series before the 12-month windows are cut.
For each equity and window, three tests are applied at $\alpha=0.05$: the augmented Dickey--Fuller test~\cite{DickeyFuller1979_JASA_ADF} and the DF-GLS test of Elliott, Rothenberg and Stock~\cite{ElliottRothenbergStock1996_Econometrica_ERS} (null: unit root; passed if $p<0.05$) and the KPSS test~\cite{Kwiatkowski1992_JEconom_KPSS} (null: level stationarity; passed if $p>0.05$).
An equity is stationary in a window by consensus when at least two of the three tests pass.
ADF includes a constant, with the lag order chosen by AIC; KPSS tests level stationarity with an automatic bandwidth; for ERS the series is GLS-demeaned ($\bar c=-7$) and an ADF regression without deterministic terms is applied, with the lag order chosen by BIC (Schwert upper bound); its $p$-value uses the no-constant Dickey--Fuller distribution, which is the asymptotic distribution of the statistic in this constant-only case~\cite{ElliottRothenbergStock1996_Econometrica_ERS}.
KPSS $p$-values are interpolated from tabulated critical values and therefore bounded to $[0.01,0.1]$; $93\%$ of the KPSS $p$-values sit at the upper bound, so a KPSS pass is a clear acceptance rather than a borderline one.

\FloatBarrier
\subsection{Goodness of fit and held-out validation of the market window fits}
\label{SI-sec:SM_page10}

\begin{figure}[htb]
\centering
    \includegraphics[width=\textwidth]{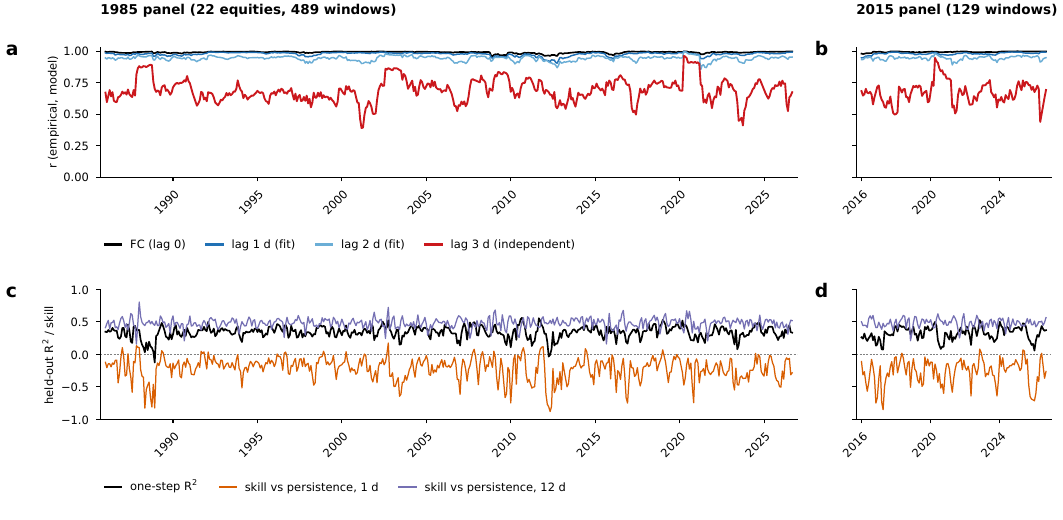}
    \caption{\textbf{Goodness of fit and held-out validation of the market window fits.}
    Left, 1985 panel (22 NYSE equities, 489 windows; the panel of Figs.~4 and 5); right, 2015 panel (22 equities, 129 windows; composition check).
    Each 12-month window (1-month step) is fitted separately; values are plotted at the window end.
    \plSM{a},\plSM{b}, Pearson $r$ between empirical and model matrices over the $22\times21=462$ off-diagonal entries: zero-lag covariance (FC) and lagged covariance at the two fitting lags (1 and 2 trading days) and at a lag the fit never used (3 days).
    \plSM{c},\plSM{d}, Held-out validation: each window is refitted on its first 80\% and scored on the last 20\% (about 50 trading days).
    Black: one-step forecast $R^2$; coloured: skill $1-\mathrm{mse}_{\mathrm{OU}}/\mathrm{mse}_{\mathrm{persistence}}$ of the $h$-step forecast against the persistence forecast at the same horizon ($h=1$ and $12$ days; positive: the model forecasts better).
    The skill against the train-mean forecast is not drawn: it coincides with $R^2$ to within the line width.
    Dashed line: zero.
    Equities and stationarity: Supplementary Fig.~\ref{SI-fig:SM_mark_stationarity}.}
    \label{SI-fig:SM_mark_validity}
\end{figure}
\subsubsection*{Goodness of fit}
The model of each window is fitted to the lagged covariances at 1 and 2 trading days (Methods below), so the correlations at these lags, and at lag 0, are in-sample.
They are close to 1 throughout: median $r=0.99$ for FC and $0.98$ and $0.95$ at the two fitting lags, in both panels (Supplementary Fig.~\ref{SI-fig:SM_mark_validity}a,b).
The independent check is the lagged covariance at 3 days, computed from the fitted parameters without refitting.
Its correlation is lower but stays well above zero in every window (median $0.68$ and $0.67$, 5th percentile $0.56$ and $0.52$, minimum $0.39$ and $0.44$), so the fitted dynamics extrapolate the spatial pattern of the covariance one step beyond the fitted lags.

The independent-lag correlation varies in time, and its largest changes are tied to single events.
It rises from $0.69$ to $0.96$ in the first window that contains March 2020 and stays at $0.90$ or higher for exactly the twelve windows that contain it (median $0.68$ in all other windows); the windows that contain Black Monday (October 1987) are similarly high (median $0.88$).
In such windows one market-wide move dominates the covariance at every lag, the covariance matrices of all lags share that common pattern, and a model that reproduces lags 1 and 2 also reproduces lag 3.
A high correlation in those windows is therefore expected and is not, by itself, evidence of a better fit.

\subsubsection*{Held-out validation}
The goodness-of-fit test above uses the same data the model was fitted on.
As a stricter test, each window is split chronologically, the preprocessing state and the OU fit are refitted on the first $80\%$ only, and the model forecasts the remaining $20\%$ (Supplementary Fig.~\ref{SI-fig:SM_mark_validity}c,d).
The one-step forecast explains a median $35\%$ (1985) and $33\%$ (2015) of the variance of the unseen data, and beats the train-mean forecast in $99.6\%$ and $100\%$ of the windows.
Against persistence (forecasting that the next value equals the current one) the result depends on the horizon.
At one day the model loses in $93\%$ and $95\%$ of the windows: after the low-pass filter the series change little from one day to the next, so persistence is a hard baseline at the shortest horizon.
At 12 days the model wins in every window (median skill $0.48$ in both panels), because by then the filtered returns have relaxed towards their mean, which the fitted mean reversion captures and persistence does not.
This growth of the skill with horizon is what a correct relaxation matrix $\bm{\Gamma}$ should produce: an overfitted $\bm{\Gamma}$ would describe noise in the training data and lose skill at long horizons instead.
The 2015 panel, in which 17 of the 22 equities differ, reproduces both checks, so the validity of the fits does not depend on the composition of the 1985 panel.

\subsubsection*{Methods: market goodness of fit and validation}
Per window, $\bm{\Gamma}$, $\mathbf{Q}$ and $\bm{\mathcal V}_\infty$ are those of Sec.~\ref{SI-sec:SM_mark_fitting}: conditional maximum likelihood as seed, refined by gradient descent on the lag-1 and lag-2 covariances with the lag-power-normalised loss ($\mathbf{Q}$ fixed, 20 starts, Sec.~\ref{SI-sec:SM_ou_config}), with $\bm{\Gamma}\bm{\mathcal V}_\infty+\bm{\mathcal V}_\infty\bm{\Gamma}^{\top}=\mathbf{Q}$; time is in trading days ($\Delta t=1$).
Goodness of fit compares, after normalising both sides by the empirical variances, the empirical covariance at lag $k$ with the model value $e^{-\bm{\Gamma}k}\bm{\mathcal V}_\infty$ ($k=0,1,2,3$ days) over off-diagonal entries.
For held-out validation, the one-step forecast is $\hat{\bm{x}}_{t+1}=\bm{\Phi}\bm{x}_t$ with $\bm{\Phi}=e^{-\bm{\Gamma}}$ (train-mean-centred), the $h$-step forecast is $\bm{\Phi}^{h}\bm{x}_t$, and $R^2=1-\sum\lVert\bm{x}-\hat{\bm{x}}\rVert^2/\sum\lVert\bm{x}-\bar{\bm{x}}\rVert^2$ over the test rows.
Skill against a baseline is $1-\mathrm{mse}_{\mathrm{OU}}/\mathrm{mse}_{\mathrm{baseline}}$; the persistence baseline at horizon $h$ forecasts $\bm{x}_{t+h}=\bm{x}_t$.
All 489 and 129 windows completed the validation chain.

\FloatBarrier
\subsection{All global IV--FDT components across the five market stress episodes}
\label{SI-sec:SM_page11}

\begin{figure}[htb]
\centering
    \includegraphics[width=\textwidth]{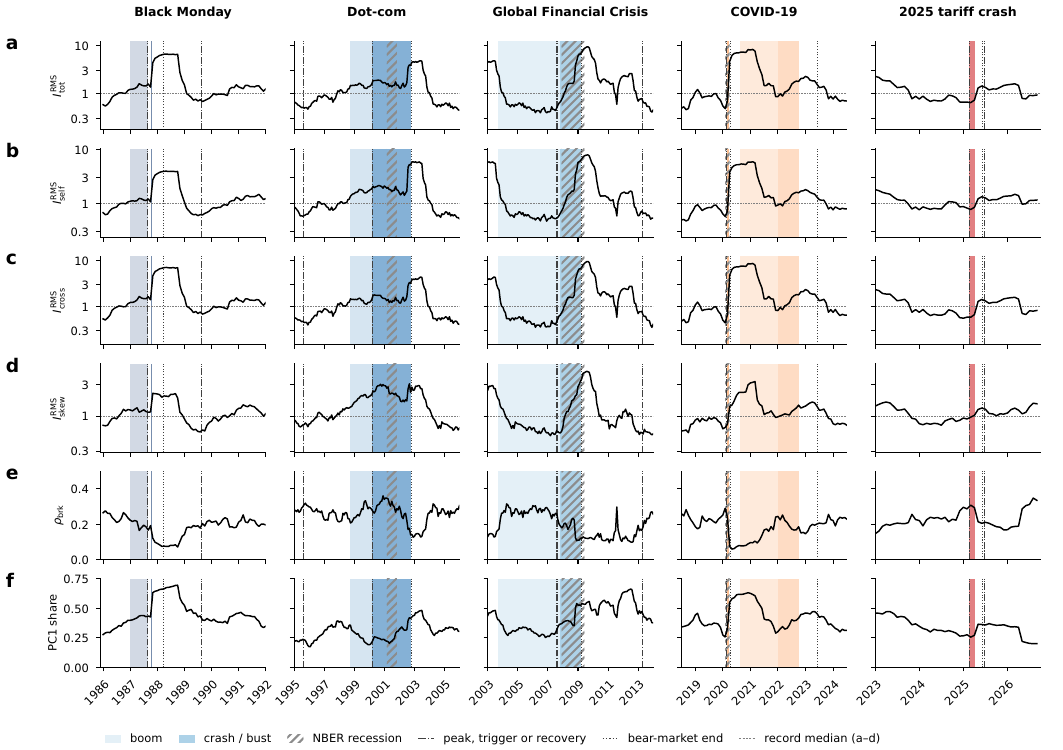}
    \caption{\textbf{All global IV--FDT components across the five market stress episodes.} 1985 panel (22 NYSE equities; 12-month windows, 1-month step; values at the window end, so a window includes an event from the moment it occurs until 12 months later).
    Columns: the five episodes in chronological order (dates and classification in Supplementary Table~\ref{SI-tab:SM_mark_crises}); the total violation of the same episodes is in Fig.~4.
    \plSM{a}, Total $I^{\mathrm{RMS}}_{\mathrm{tot}}$; \plSM{b}, diagonal $I^{\mathrm{RMS}}_{\mathrm{self}}$; \plSM{c}, off-diagonal $I^{\mathrm{RMS}}_{\mathrm{cross}}$; \plSM{d}, antisymmetric $I^{\mathrm{RMS}}_{\mathrm{skew}}$ (Methods); \plSM{a}--\plSM{d} divided by the median of each quantity over the full 1986--2026 record (dashed line at 1), log scale shared across each row.
    \plSM{e}, Fraction of broken reciprocity $\rho_{\mathrm{brk}}$ (same definition as for the brain data, Fig.~2).
    \plSM{f}, Share of the variance carried by the first principal component (PC1) of the equity correlation matrix of each window (measured series): how strongly the market moves as one.
    Shading: boom or expansion (light), crash or bust (dark; second, lighter band in COVID-19: the 2022 inflation bear market), NBER recession~\cite{NBER_BusinessCycleDates} (hatched); dash-dot lines: start, peak, trigger or full price recovery; dotted lines: end of the bear market (first close of the index $20\%$ above its trough~\cite{LundeTimmermann2004_JBES_BullBear}).
    Colours: structural (blues) and exogenous (orange, red) episodes, as in Figs.~4 and~5.}
    \label{SI-fig:SM_mark_crises}
\end{figure}
\begin{table}[t]
\centering\sffamily\scriptsize
\setlength{\tabcolsep}{3pt}
\caption{\textbf{Market stress episodes.}
Crash onset (first trading day after the index peak; Black Monday: the 14 Oct trigger day) and end (bear-market end: first close of the index $20\%$ above its trough~\cite{LundeTimmermann2004_JBES_BullBear}, from daily closes; DJIA 1987--1988 from the \texttt{stevedata} R package) define the crisis windows of the node-level analysis (Fig.~5); index: the reference index for the phase dates.
Origin: structural episodes build up within the market or the financial system, exogenous ones are triggered by an event outside it~\cite{SornetteHelmstetter2003_PhysicaA_EndoExo,JohansenSornette2010_BrusselsEconRev_Crashes}.
Only the global financial crisis involved a failure of the banking and credit system (financial crisis); the others are market crashes.
Boom and peak dates of Supplementary Fig.~\ref{SI-fig:SM_mark_crises}: Black Monday, boom 1 Jan--24 Aug 1987, DJIA peak 25 Aug 1987; dot-com, Netscape IPO 9 Aug 1995, boom 1 Oct 1998--9 Mar 2000, NASDAQ peak 10 Mar 2000; global financial crisis, housing boom mid-2003--9 Oct 2007, BNP Paribas fund freeze 9 Aug 2007; COVID-19, S\&P 500 peak 19 Feb 2020, recovery 18 Aug 2020, inflation bear market 3 Jan--12 Oct 2022; tariff crash, S\&P 500 peak 19 Feb 2025, trough 8 Apr 2025, new high 27 Jun 2025.}
\label{SI-tab:SM_mark_crises}
\begin{tabular}{@{}llllllp{55mm}@{}}
\hline
Episode & Origin & Type & Index & Crash onset & End & Mechanism \\
\hline
Black Monday 1987 & structural & market crash & DJIA & 14 Oct 1987 & 18 Mar 1988 & portfolio-insurance and program-trading cascade \\
Dot-com bust & structural & market crash & NASDAQ & 13 Mar 2000 & 1 Nov 2002 & valuation bubble built up over years \\
Global Financial Crisis & structural & financial crisis & S\&P 500 & 10 Oct 2007 & 23 Mar 2009 & leverage and credit bubble (subprime) unwinding \\
COVID-19 crash & exogenous & market crash & S\&P 500 & 20 Feb 2020 & 8 Apr 2020 & pandemic declaration \\
2025 Tariff Crash & exogenous & market crash & S\&P 500 & 20 Feb 2025 & 6 Jun 2025 & tariff announcement (policy decision) \\
\hline

\end{tabular}
\end{table}

\subsubsection*{All components across the stress episodes}
Supplementary Fig.~\ref{SI-fig:SM_mark_crises} extends Fig.~4 to all five episodes and to the parts of the violation.
Because each window keeps an event for 12 months, a sudden crash appears as a plateau of about a year with sharp edges rather than as a spike.

Four of the five episodes produce a large rise of the total violation: relative to the record median, the windows that contain the crash reach $6.6$ (Black Monday), $4.8$ (dot-com), $9.3$ (global financial crisis) and $8.2$ (COVID-19), against $1.6$ for the 2025 tariff crash (Supplementary Fig.~\ref{SI-fig:SM_mark_crises}a).
The diagonal and off-diagonal parts follow the total closely (b,c), so the rise is not confined to the fluctuation--response violation of single equities or to that of their couplings: both increase together.
In the three sharp crashes the off-diagonal part rises more (median over the crash windows $7.0$, $4.9$ and $7.5$ times its record median, against $3.9$, $4.2$ and $5.3$ for the diagonal part).
The dot-com bust is the exception: during the decline of 2000--2002 the diagonal part leads ($1.9$ against $1.5$), and both jump only when the bust ends.

The antisymmetric part, which carries the broken reciprocity between equities, rises less: its peak is $2.2$--$4.7$ times its record median in the four large episodes (d).
As a result, the fraction of broken reciprocity $\rho_{\mathrm{brk}}$ falls during the sharp crashes, from $0.21$ to $0.07$ (Black Monday), from $0.26$ to $0.11$ (global financial crisis) and from $0.23$ to $0.06$ (COVID-19, the lowest value of the record) (e; first number: median over the 12 months before the crash).
A crash moves all equities together, and a common move adds a large symmetric component to the covariance; the violation it creates is therefore mostly symmetric, and the share that is directional shrinks.
We checked this reading directly with the share of the variance carried by the first principal component (PC1) of the equity correlation matrix of each window, a standard measure of how strongly the market moves as one (f): it is the one-component form of the absorption ratio proposed as a systemic-risk indicator~\cite{Kritzman2011_JPM_AbsorptionRatio}, and it rises with market stress as the average correlation between stocks does~\cite{Preis2012_SciRep_CorrelationsStress}.
In the windows of the three sharp crashes PC1 rises from $0.42$ to $0.67$ (Black Monday), $0.28$ to $0.49$ (global financial crisis) and $0.36$ to $0.62$ (COVID-19) (medians over the 12 months before and over the crash windows), while $\rho_{\mathrm{brk}}$ falls.
Over the whole record the two are tightly anticorrelated (Spearman $-0.91$; $-0.42$ for the month-to-month changes, which removes the slow drifts shared by overlapping windows), and the same holds in the 2015 panel ($-0.85$ and $-0.53$).
PC1 from the measured series and from the fitted $\bm{\mathcal V}_\infty$ agree ($r=0.999$ across windows).

At the level of the whole market, $\rho_{\mathrm{brk}}$ is therefore largely a mirror of co-movement.
A linear fit on the PC1 share explains $84\%$ of its variance across the windows of the 1985 panel and $80\%$ in the 2015 panel ($42\%$ and $51\%$ of the month-to-month changes).
What remains is small (standard deviation $0.027$, against $0.068$ for $\rho_{\mathrm{brk}}$) and is not reproduced between the two panels (correlation $0.17$ over their common windows, against $0.82$ for $\rho_{\mathrm{brk}}$ itself), so we do not interpret it.
This does not make the global $\rho_{\mathrm{brk}}$ redundant: it is bounded, dimensionless and defined in the same way for the brain data, which PC1 of a correlation matrix is not designed to compare, and PC1 says nothing about direction.
But for a market panel the global value mainly reports how strongly the equities move together; directional information has to come from the structure of the asymmetry between equities (the steady-state currents $\tilde{\mathbf{J}}_{\mathrm{ss}}$), not from its overall share.

The dot-com bust fits the same picture from the other side.
It was a slow decline led by one sector, not a market-wide crash: PC1 rises only from $0.21$ to $0.31$ in its windows, and $\rho_{\mathrm{brk}}$ does not fall ($0.29$ before, $0.27$ during), reaching instead $0.36$, the highest value of the record, in late 2000.
With a single episode of this kind we report it as an observation, not as a property of slow crashes.

The 2025 tariff crash leaves only a small trace in every component.
It is the shallowest decline of the five and among the shortest (peak-to-trough about $19\%$ in seven weeks, below the usual $20\%$ bear-market threshold, with a new high less than three months after the trough), so a 12-month window dilutes it more than the others.

\FloatBarrier
\subsection{Global IV--FDT components across the two recent stress episodes, 2015 panel}
\label{SI-sec:SM_page12}

\begin{figure}[htb]
\centering
    \includegraphics[width=\textwidth]{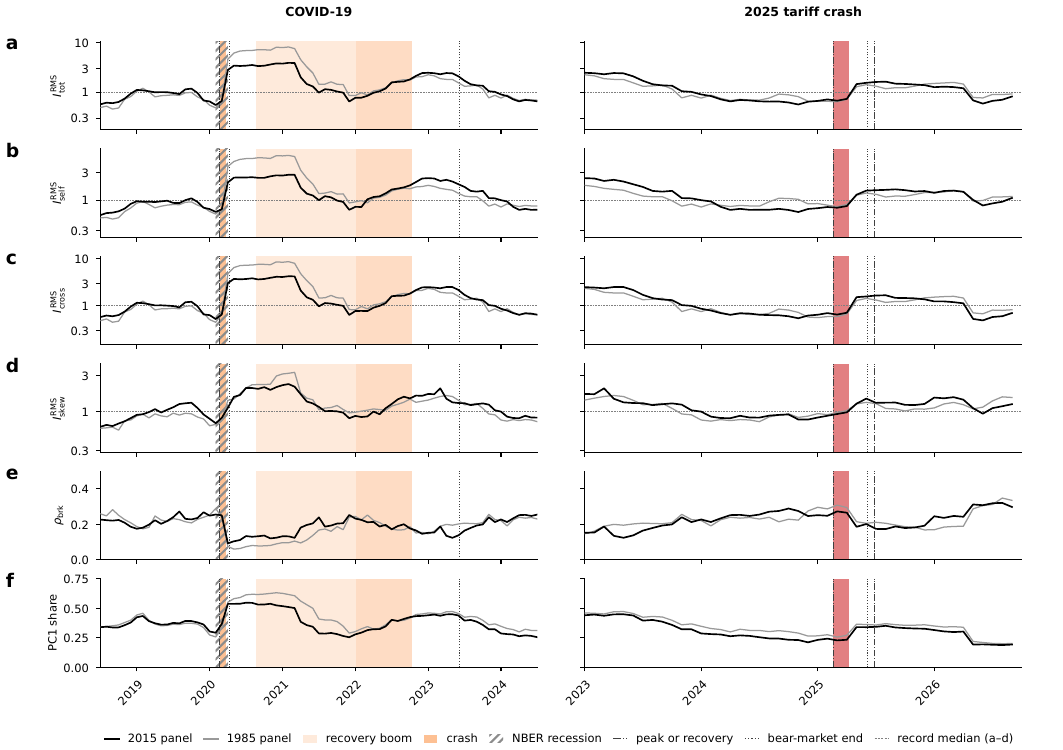}
    \caption{\textbf{Global IV--FDT components across the two recent stress episodes, 2015 panel.}
    As Supplementary Fig.~\ref{SI-fig:SM_mark_crises} for the 2015 panel (22 NYSE equities, 17 of them different from the 1985 panel; 129 windows ending 2016--2026), which covers the COVID-19 crash and the 2025 tariff crash (black); the 1985 panel is overlaid for comparison (grey).
    \plSM{a}, $I^{\mathrm{RMS}}_{\mathrm{tot}}$; \plSM{b}, $I^{\mathrm{RMS}}_{\mathrm{self}}$; \plSM{c}, $I^{\mathrm{RMS}}_{\mathrm{cross}}$; \plSM{d}, $I^{\mathrm{RMS}}_{\mathrm{skew}}$; \plSM{a}--\plSM{d} divided by the median over the full record of each panel (dashed line at 1; the two medians of $I^{\mathrm{RMS}}_{\mathrm{tot}}$ agree to within $3\%$), log scale.
    \plSM{e}, Fraction of broken reciprocity $\rho_{\mathrm{brk}}$.
    \plSM{f}, Share of the variance carried by the first principal component of the equity correlation matrix (as in Supplementary Fig.~\ref{SI-fig:SM_mark_crises}f).
    Shading and lines as in Supplementary Fig.~\ref{SI-fig:SM_mark_crises} (light band after the COVID-19 crash: recovery boom; darker: 2022 inflation bear market).
    Equities and dates: Supplementary Fig.~\ref{SI-fig:SM_mark_stationarity} and Supplementary Table~\ref{SI-tab:SM_mark_crises}.}
    \label{SI-fig:SM_mark_crises_2015}
\end{figure}
\subsubsection*{The stress episodes in the 2015 panel}
The 2015 panel tests whether the crisis signatures of the 1985 panel depend on its composition.
It keeps two equities per GICS sector but replaces 17 of the 22, mostly by companies that became large after 2000 (for example Alphabet, Meta, Amazon, Apple and Microsoft).
Its windows start in 2016, so it covers two of the five episodes.

The two panels follow the same course (Supplementary Fig.~\ref{SI-fig:SM_mark_crises_2015}).
Over their 129 common windows the correlation between the two panels is $0.95$ for $I^{\mathrm{RMS}}_{\mathrm{tot}}$, $0.90$ for $I^{\mathrm{RMS}}_{\mathrm{self}}$, $0.95$ for $I^{\mathrm{RMS}}_{\mathrm{cross}}$ and $0.93$ for $I^{\mathrm{RMS}}_{\mathrm{skew}}$ (logarithmic values), $0.82$ for $\rho_{\mathrm{brk}}$ and $0.93$ for the PC1 share.
In both, the COVID-19 crash produces a step rise of all magnitude components in the first window that contains it, a plateau of about a year, and a second, smaller rise during the 2022 inflation bear market; and in both, $\rho_{\mathrm{brk}}$ falls with the crash as the PC1 share rises (e,f), to $0.09$ in the 2015 panel (its lowest value) and $0.06$ in the 1985 panel.
The tariff crash leaves the same small trace in both (peak $1.6$ times the record median).

The panels differ in the size of the COVID-19 rise.
Their baselines are the same (median $I^{\mathrm{RMS}}_{\mathrm{tot}}=2.8\times10^{-5}$ over 2016--2026 in both), but the peak is $4.0$ times the level of the preceding 12 months in the 2015 panel against $9.6$ times in the 1985 panel; the same holds for the diagonal and off-diagonal parts (a--c).
This difference is explained by the composition of the panels, as a per-equity comparison shows.
For each equity we take the ratio of its diagonal violation $|I_{\mathrm{self}}(i)|$ in the COVID-19 windows to its median over the preceding 12 months.
The five equities present in both panels respond almost identically in each (MCD $6.2$ and $6.2$, KO $7.3$ and $7.5$, XOM $4.2$ and $5.8$, CVX $6.2$ and $7.5$, JNJ $2.0$ and $2.4$, 1985 and 2015 panel), so an equity's response does not depend on which other equities are in the panel.
The difference comes from the equities that are not shared.
The five large technology and online companies of the 2015 panel barely respond (GOOGL $1.3$, MSFT $1.3$, AAPL $1.2$, META $1.0$, AMZN $0.8$), whereas the equities with the largest responses in the 1985 panel are utilities, an aircraft maker, a card issuer and a property trust (CNP $15.8$, AEP $15.5$, BA $12.3$, AXP $10.6$, FRT $10.2$).
The median response is $5.3$ in the 1985 panel and $3.3$ in the 2015 panel.
Utilities have the largest responses in both panels (DUK $15.6$, NEE $9.4$ in the 2015 panel).
The \emph{timing and shape} of the crisis signature are therefore robust to the choice of equities, while its \emph{amplitude} reflects how strongly the sectors in the panel were hit; we therefore compare amplitudes only within a panel, as in Figs.~4 and~5.

\FloatBarrier
\subsection{Node-level crisis profiles: all tickers, all signals and robustness of the structural/exogenous split}
\label{SI-sec:SM_page13}

\begin{figure}[htb]
\centering
    \includegraphics[width=\textwidth]{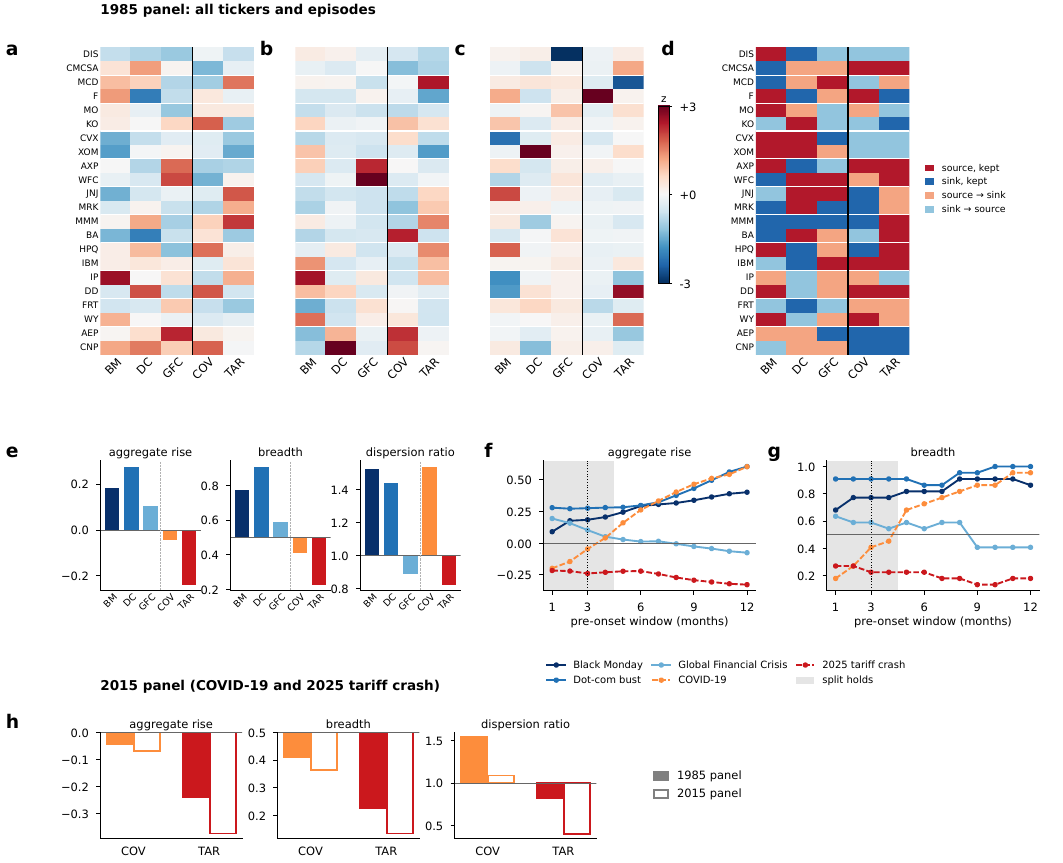}
    \caption{\textbf{Node-level crisis profiles: all tickers, all signals and robustness of the structural/exogenous split.}
    \plSM{a}--\plSM{g}, 1985 panel, with the settings of Fig.~5 (pre-onset period 3 months, baseline 24 months; episodes and dates in Supplementary Table~\ref{SI-tab:SM_mark_crises}; BM, Black Monday; DC, dot-com bust; GFC, global financial crisis; COV, COVID-19 crash; TAR, 2025 tariff crash; vertical line: structural | exogenous).
    \plSM{a}, Pre-onset rise of $I_{\mathrm{self}}(i)$, $z$-scored across the 22 tickers within each episode (Fig.~5a shows the eight highest means).
    \plSM{b}, Rise during the crisis, $z$-scored (Fig.~5b shows the eight lowest means, as resilience).
    \plSM{c}, Rise during the crisis of the perturbability of each ticker (column sum of $\boldsymbol{\chi}_\infty=\bm{\Gamma}^{-1}$, the total response of the market to a unit forcing applied at that ticker), $z$-scored.
    Colour scales clipped at $\pm3$.
    \plSM{d}, Role of each ticker from the sign of its net current $\phi_i=\sum_j \tilde J_{ss,ij}$: source ($\phi>0$) or sink, in the baseline and in the crisis period, kept or flipped.
    Tickers in GICS sector order (Supplementary Fig.~\ref{SI-fig:SM_mark_stationarity}).
    \plSM{e}, Market-level signals: relative rise of the market-mean $I_{\mathrm{self}}$ (aggregate rise) and fraction of tickers rising (breadth), as in Fig.~5c,d, and the ratio of the cross-sectional standard deviation of $I_{\mathrm{self}}$ in the pre-onset period to that in the baseline (dispersion ratio); lines: no change.
    \plSM{f},\plSM{g}, Aggregate rise and breadth against the length of the pre-onset period (baseline 24 months); shading: lengths at which every structural episode is above every exogenous one; dotted line: setting of Fig.~5.
    \plSM{h}, The three signals for the two episodes covered by the 2015 panel, 1985 panel (filled) and 2015 panel (open).}
    \label{SI-fig:SM_mark_nodes}
\end{figure}
\subsubsection*{All tickers and episodes}
Figure~5a,b ranks tickers by their mean pre-onset and crisis scores and shows the eight highest.
Supplementary Fig.~\ref{SI-fig:SM_mark_nodes}a,b gives the scores of all 22 tickers in every episode, so that the selection can be checked.
Within an episode, the tickers whose $I_{\mathrm{self}}$ rises most before the onset tend to be those that rise most during the crisis (Spearman $0.29$--$0.76$ across tickers; $p<0.05$ for the dot-com bust, the global financial crisis and the tariff crash).
Across episodes the scores are heterogeneous, as stated in the main text: only three tickers keep the sign of their pre-onset score in all five episodes (DIS, CVX, AEP) and two that of their crisis score (CMCSA, MO).

The perturbability (c) is a structural property of the fitted $\bm{\Gamma}$, the response of the whole market to a forcing applied at one ticker.
Its crisis-period rise is close to zero for most tickers and episodes, with a few large single values (for example F during COVID-19, XOM during the dot-com bust); the largest mean scores ($+1.05$ for F, $+0.91$ for XOM) are each driven by one episode, so we do not interpret them.
The directional role of the tickers (d) is not stable either: $45\%$ of ticker--episode pairs ($49$ of $110$) switch between source and sink from the baseline to the crisis period ($32$--$64\%$ per episode), and every ticker except MMM switches in at least one episode.
This is consistent with the result of Supplementary Fig.~\ref{SI-fig:SM_mark_crises} that the global asymmetry of the market is dominated by co-movement: at the level of single tickers the directional part of the violation carries no crisis signature that is reproducible across episodes.

\subsubsection*{The structural/exogenous split}
Figure~5c,d shows that, before the three structural episodes, the market-mean $I_{\mathrm{self}}$ rose and most tickers rose, whereas before the two exogenous ones it fell.
The same analysis computes a third signal, the dispersion ratio, which does not separate the two groups (e): it is highest for COVID-19 ($1.54$) and below 1 for the global financial crisis ($0.89$).
It is reported so that the separation of the other two is not read as a selection among several signals.

The split depends on the length of the pre-onset period (f,g).
The sweep over this length was run to find the periods, if any, at which the two kinds of episode can be distinguished, and the 3-month setting of Fig.~5 was chosen within the range it identified; the split is therefore an exploratory result, not an independent test.
It holds for every length from 1 to 4 months and for none from 5 to 12 months: as the period is lengthened, the aggregate rise before COVID-19 grows (from $-0.05$ at 3 months to $+0.6$ at 12 months) while that before the global financial crisis falls to about zero; breadth behaves in the same way.
A loss of contrast at long periods is expected from the construction.
The 24-month baseline ends where the pre-onset period begins, so a longer pre-onset period moves the baseline further back from the onset, where it is a poorer reference for the state just before the crash, and averages the pre-onset fits over a longer stretch in which a short build-up is diluted.
Changing the baseline instead, at 3 months, the split holds with a 12- or 24-month baseline and fails with 36 months (COVID-19 $+0.06$, global financial crisis $+0.04$), again when the reference reaches far back.
With three structural and two exogenous episodes, the split remains a descriptive observation about this panel, not a test and not an early-warning rule.

The 2015 panel covers only the two exogenous episodes, so it cannot test the split, but it reproduces their signature (h): before both, the aggregate $I_{\mathrm{self}}$ fell ($-0.07$ and $-0.37$, against $-0.05$ and $-0.24$ in the 1985 panel) and fewer than half of the tickers rose ($36\%$ and $14\%$, against $41\%$ and $23\%$).
The dispersion ratio again behaves differently in the two panels ($1.09$ and $0.41$, against $1.54$ and $0.82$).

\FloatBarrier
\section{Comparison with a model-free irreversibility index}
\label{SI-sec:SM_insideout}

\begin{figure}[htb]
\centering
    \includegraphics[width=\textwidth]{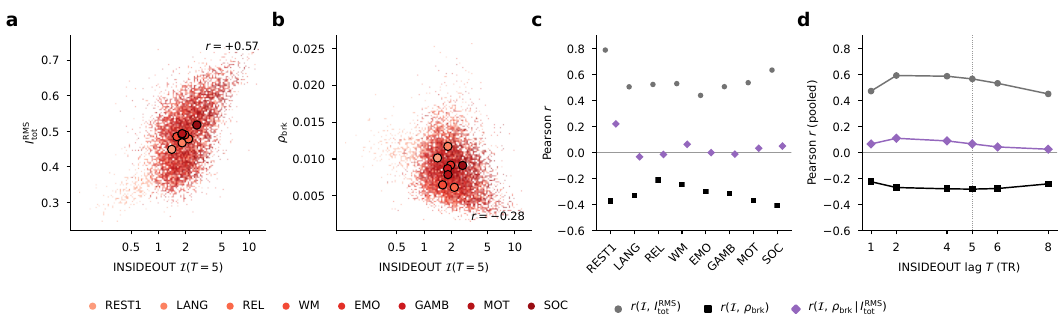}
    \caption{\textbf{The directional index against a model-free irreversibility index.}
    HCP~\cite{VanEssen2013_NeuroImage_HCP,Barch2013_NeuroImage_HCPTasks}, all eight conditions ($N=968$ subjects each, 7,744 fits).
    INSIDEOUT non-reversibility $\mathcal I(T)$~\cite{Deco2022_CommunBiol_InsideOut}, computed from the parcellated BOLD series at lag $T=5$~TR, against the total violation $I^{\mathrm{RMS}}_{\mathrm{tot}}$ (\plSM{a}) and the directional index $\rho_{\mathrm{brk}}$ (\plSM{b}) of the fitted linearised Hopf models; small dots, subjects; large circles, condition medians; $r$, pooled Pearson correlation; logarithmic horizontal axis.
    \plSM{c}, Per condition: correlation of $\mathcal I$ with $I^{\mathrm{RMS}}_{\mathrm{tot}}$ (circles) and with $\rho_{\mathrm{brk}}$ (squares), and partial correlation of $\mathcal I$ with $\rho_{\mathrm{brk}}$ at fixed $I^{\mathrm{RMS}}_{\mathrm{tot}}$ (diamonds).
    \plSM{d}, The same three correlations, pooled over conditions, against the INSIDEOUT lag $T$; dotted line, the lag selected by the autocorrelation criterion of Ref.~\cite{Deco2022_CommunBiol_InsideOut}.
    Condition abbreviations as in Supplementary Fig.~\ref{SI-fig:SM_neuro_stationarity}.}
    \label{SI-fig:SM_insideout}
\end{figure}
\subsubsection*{Comparison with a model-free irreversibility index}
A natural question is how $\rho_{\mathrm{brk}}$ relates to established, model-free measures of irreversibility of brain activity.
We compared it with the INSIDEOUT non-reversibility index $\mathcal I(T)$ of Deco \emph{et al.}~\cite{Deco2022_CommunBiol_InsideOut}, which measures how much the lagged mutual-information matrix of the BOLD series changes when time is reversed (Methods below), on all 7,744 HCP fits.
Taken at face value the two disagree: across subjects $\mathcal I$ correlates negatively with $\rho_{\mathrm{brk}}$ (pooled $r=-0.28$; between $-0.21$ and $-0.41$ in every condition; Supplementary Fig.~\ref{SI-fig:SM_insideout}b,c).

The disagreement comes from what each quantity is normalised by.
$\mathcal I$ is an absolute magnitude: reversing time transposes the lagged mutual-information matrix, so $\mathcal I$ is the norm of its antisymmetric part, which grows with the overall strength of the lagged correlations.
It therefore tracks the total violation $I^{\mathrm{RMS}}_{\mathrm{tot}}$ (pooled $r=+0.57$, $+0.44$ to $+0.79$ per condition; Supplementary Fig.~\ref{SI-fig:SM_insideout}a,c).
$\rho_{\mathrm{brk}}$ is instead a share: the antisymmetric part relative to the whole violation.
Subjects with a larger total violation have, on average, a larger symmetric part and hence a lower $\rho_{\mathrm{brk}}$ (pooled $r(\rho_{\mathrm{brk}},I^{\mathrm{RMS}}_{\mathrm{tot}}) =-0.58$), the same co-movement effect as in Supplementary Fig.~\ref{SI-fig:SM_null_model}f--h.
At fixed $I^{\mathrm{RMS}}_{\mathrm{tot}}$ the negative correlation disappears: the partial correlation of $\mathcal I$ with $\rho_{\mathrm{brk}}$ is $+0.07$ pooled, between $-0.03$ and $+0.06$ in seven conditions and $+0.22$ at rest (Supplementary Fig.~\ref{SI-fig:SM_insideout}c), and the pattern holds for every lag tested ($T=1$--$8$~TR; Supplementary Fig.~\ref{SI-fig:SM_insideout}d).

The two measures thus agree where they measure the same thing.
Like $I^{\mathrm{RMS}}_{\mathrm{tot}}$ (Fig.~2a), $\mathcal I$ is higher in every task than at rest (condition medians $1.40$ at REST1, $1.60$--$2.65$ in the tasks; Supplementary Fig.~\ref{SI-fig:SM_insideout}a), as reported with INSIDEOUT for HCP rest and tasks, and INSIDEOUT is also lower in deep sleep than in wakefulness~\cite{Deco2022_CommunBiol_InsideOut}, as is $I^{\mathrm{RMS}}_{\mathrm{tot}}$ (Fig.~2a).
$\rho_{\mathrm{brk}}$ adds what a magnitude cannot: which fraction of the departure from equilibrium is directional.
The two are complementary, and an unnormalised irreversibility index should not be read as a test of $\rho_{\mathrm{brk}}$, nor the reverse.

\subsubsection*{Methods: INSIDEOUT index}
For each subject and condition, with $\bm x(t)$ the parcellated BOLD series (62 parcels, before the detrending and band-pass filtering used for the fits), we computed the lagged correlation matrix $c_{ij}(T)=\mathrm{corr}\bigl(x_i(t),x_j(t+T)\bigr)$ of the forward series and of the time-reversed series, converted each to the Gaussian mutual information $FS_{ij}(T)=-\tfrac12\log\bigl(1-c_{ij}(T)^2\bigr)$, and took $\mathcal I(T)=\lVert FS^{\mathrm{fwd}}(T)-FS^{\mathrm{rev}}(T)\rVert_F$, following Ref.~\cite{Deco2022_CommunBiol_InsideOut}.
The lag $T=5$~TR was selected from the mean autocorrelation of the REST1 series with that paper's procedure; $T=1$, 2, 4, 6 and 8~TR were also computed.
$\rho_{\mathrm{brk}}$ and $I^{\mathrm{RMS}}_{\mathrm{tot}}$ are those of Fig.~2.
The partial correlation is the Pearson correlation between the residuals of $\mathcal I$ and of $\rho_{\mathrm{brk}}$ after linear regression on $I^{\mathrm{RMS}}_{\mathrm{tot}}$.
Spearman correlations give the same picture (pooled $-0.27$ with $\rho_{\mathrm{brk}}$, $+0.52$ with $I^{\mathrm{RMS}}_{\mathrm{tot}}$).

\FloatBarrier

\FloatBarrier

\clearpage

\end{document}